\documentclass{article}
 
\PassOptionsToPackage{dvipsnames}{xcolor}            %
\PassOptionsToPackage{numbers,sort&compress}{natbib}  %
\PassOptionsToPackage{pagebackref}{hyperref}
 
\usepackage{arxiv}
 
\usepackage[utf8]{inputenc}
\usepackage[T1]{fontenc}
\usepackage{lmodern}        %
\usepackage{url}
\usepackage{nicefrac}
\usepackage{microtype}
\usepackage{natbib}

\newcommand{\minisection}[1]{\vspace{0.2em} \noindent {\textbf{#1}}}

\usepackage{booktabs,xcolor,colortbl,siunitx}
\usepackage{pifont}   %

\definecolor{softgreen}{RGB}{70,140,90}
\definecolor{softred}{RGB}{190,90,90}
\definecolor{fullft}{gray}{0.93}

\usepackage{amsmath,amssymb,amsfonts}
\usepackage{algorithm,algorithmic}
\usepackage{graphicx}
\usepackage{textcomp}
\usepackage{array}

\IfFileExists{bbm.sty}{\usepackage{bbm}}{\let\mathbbm\mathbb}

\usepackage{tikz}

\usepackage{tabularx}
\usepackage{multirow}
\usepackage{placeins}
\usepackage{relsize}
\usepackage{stfloats}
\newcommand{\q}[1]{``#1''}
\newcommand{\cat}[1]{#1}
\usepackage{adjustbox}

\usepackage{fancyvrb}

\usepackage{newfloat}
\DeclareFloatingEnvironment[
  fileext = loh,
  name    = Table,
  placement = tb
]{hptable}

\usepackage{caption}

\usepackage{subcaption}   %
\usepackage{enumitem}

\usepackage{fontawesome5}
 
\usepackage{xspace}
\makeatletter
\DeclareRobustCommand\onedot{\futurelet\@let@token\@onedot}
\def\@onedot{\ifx\@let@token.\else.\null\fi\xspace}
\def\eg{\emph{e.g}\onedot} 
\def\ie{\emph{i.e}\onedot} 
  
 \def\vs{\emph{vs}\onedot}

\makeatother
 
\newcommand{\maketitlesupplementary}{%
  \begin{center}
    {\Large\bfseries Supplementary Material\par}
  \end{center}
  \vspace{1em}}

\definecolor{cvprblue}{rgb}{0.21,0.49,0.74}
\usepackage{hyperref}
\hypersetup{breaklinks,colorlinks,allcolors=cvprblue}
 
\usepackage[capitalize]{cleveref}
\crefname{section}{Sec.}{Secs.}
\Crefname{section}{Section}{Sections}
\crefname{table}{Tab.}{Tabs.}
\Crefname{table}{Table}{Tables}
\crefname{hptable}{Tab.}{Tabs.}
\Crefname{hptable}{Table}{Tables}
 
\title{\texorpdfstring{\texttt{MedGRES}}{MedGRES}: Generalized Referring Expression Segmentation
of Anatomy in CT and MRI}

\author{%
  Chiara Albisani\textsuperscript{1},
  Giulia Manno\textsuperscript{1},
  Martina Tuccio\textsuperscript{1},
  Francesco Correnti\textsuperscript{1},
  Marco Mistretta\textsuperscript{1},\\ \bfseries
  Emanuele Vivoli\textsuperscript{1},
  Pietro Pala\textsuperscript{1},
  Andrew David Bagdanov\textsuperscript{1},
  Niccolò Biondi\textsuperscript{1,2}
  \\[0.6em]
  \textsuperscript{1}University of Florence, Italy
  \qquad
  \textsuperscript{2}University of Trento, Italy
  \\[0.3em]
  \textsuperscript{1}\texttt{\{name.surname\}@unifi.it} \qquad
  \textsuperscript{2}\texttt{\{name.surname\}@unitn.it}
  \\[0.6em]
 \faGithub\;\href{https://github.com/miccunifi/gRefMED}{Code}
  \quad
  \faGithub\;\href{https://github.com/miccunifi/MedGRES}{Benchmark}
  \quad
  \faDatabase\;\href{https://huggingface.co/datasets/MICC-UniFi/gRefMED}{Dataset}
}
 
\date{}                                   %
\renewcommand{\shorttitle}{\texttt{MedGRES}} %
 
\hypersetup{
  pdftitle={MedGRES: Generalized Referring Expression Segmentation of Anatomy in CT and MRI},
  pdfauthor={First Author, Second Author, Third Author},
  pdfkeywords={referring expression segmentation, medical imaging, CT, MRI},
}

\begin{document}
 
\maketitle

\begin{abstract}
Text-promptable medical segmentation models assume that a prompt names exactly one structure present in the image. Anatomical language, however, routinely violates this: ``all visible vertebrae'' refers to several structures, whereas ``the right clavicle'' to none when the slice shows only the left one. Moreover, a spatial word such as ``left'' can be read either in the patient's body or in the displayed image, two frames that diverge once the slice is rotated. 
We therefore introduce Medical Generalized Referring Expression Segmentation (\texttt{MedGRES}), a task in which an expression selects a possibly empty set of anatomical structures and each spatial term is resolved in the frame it states. 
For this task, we build gRefMED, to our knowledge the
first generalized referring segmentation benchmark for CT and MRI anatomy. It
comprises 102K TotalSegmentator slices, each shown at four in-plane rotations to
decouple the two frames, and 6.9M expressions in eight categories, which differ
in how they specify the target. All expressions are generated by deterministic
rules over the masks with a source-backed anatomical knowledge base, and half of
the test set is manually reviewed. We benchmark three medical-domain and
three general-domain models. Zero-shot, only BiomedParse (22.0\% gIoU) clearly
beats a predictor that always returns an empty mask, which scores 11.9\% from
no-target expressions alone. Adaptation on gRefMED raises all models to between
48.3\% (ReLA) and 75.2\% (BiomedParse) gIoU, but both difficulties outlined above
persist for every model: expressions anchored to the patient's anatomy remain
harder than those anchored to the image, even for the same structure on the same
slice, and rejecting an absent structure is hardest when its contralateral
counterpart is visible.
These results show that frame-aware spatial reasoning and reliable abstention remain open problems, which gRefMED makes measurable.
Dataset, code, and weights will be released upon acceptance.
\end{abstract}

\begin{figure*}[t]
    \centering
    \includegraphics[width=\textwidth]{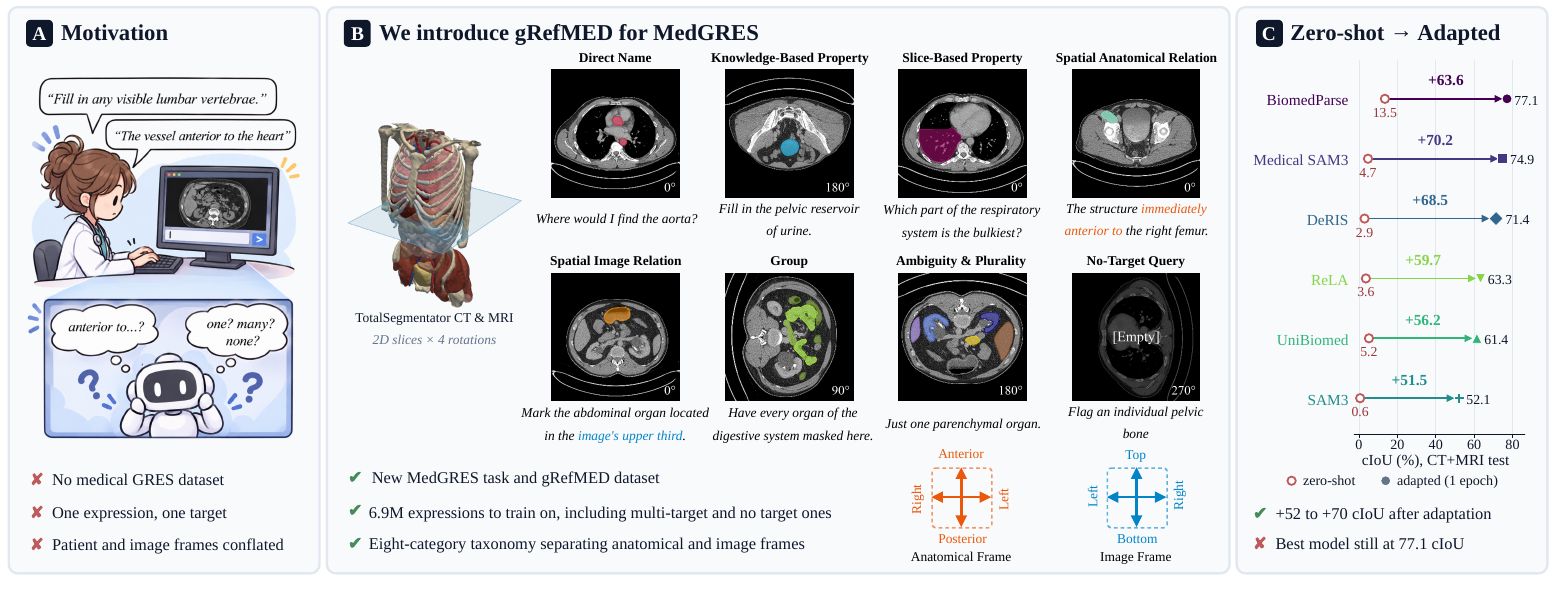}
    \caption{\textbf{Overview of \texttt{MedGRES}.} \textbf{(A)}~Clinicians can refer to anatomy in free form, naming several structures or none, or describing one through its spatial relation to another. Current models are not trained to resolve such relations, and no dataset supports generalized referring expression segmentation (GRES) on medical images.
    \textbf{(B)}~gRefMED is built from TotalSegmentator CT and MRI slices at four in-plane rotations, with 6.9M expressions in eight categories; spatial expressions use either the anatomical frame tied to the patient or the image frame tied to the display. \textbf{(C)}~Test cIoU (CT+MRI) zero-shot and after one adaptation epoch: all models gain between $51.5$ and $70.2$ points, and the best one reaches $77.1$.} %
    \label{fig:overview}
\end{figure*}

\section{Introduction}
\label{sec:intro}

Medical image segmentation supports computer-aided diagnosis, treatment planning, and image-guided interventions.
Most segmentation models delineate a fixed set of structures defined at training time~\cite{isensee2021nnunet,wasserthal2023totalsegmentator}, while promptable models require spatial input such as points or bounding boxes~\cite{kirillov2023sam,ma2024medsam}. Natural language offers a more flexible way to specify the target~\cite{hu2016segmentation,liu2023gres}, and segmentation foundation models increasingly accept text prompts for both natural and medical images~\cite{carion2025sam3segmentconcepts,zhao2025biomedparse,jiang2026medical,wu2026unibiomed}.
A structure can thus be requested by name, by anatomical knowledge, by properties visible in the slice, by group membership, or by its position relative to other structures or to the image. For example, a radiologist may ask for all vertebrae visible in a slice, or a radiotherapy planner for the organs at risk adjacent to the target volume.

Language-guided medical segmentation has progressed from class labels and short concepts~\cite{li2023lvit,liu2023clipdriven,zhao2025sat,zhao2025biomedparse,zhao2025biomedparsev} to referring expressions and spatial and multi-step reasoning~\cite{bai2024m3d,huang2025medsegr,trinh2025prsmed,tong2025mediround}, but these systems assume that each expression denotes exactly one structure in the image. Anatomical expressions break this assumption: an expression may refer to several structures, to any of several equivalent instances (Fig.~\ref{fig:overview}A), or even to no \textit{visible} structure at all when it lies outside the slice or the stated relation does not hold.

Generalized Referring Expression Segmentation (GRES)~\cite{liu2023gres,ding2026grex} handles such multi- and no-target expressions, but until now has been explored only for natural images which have a single reference frame (the viewer's). Medical slices have two: the patient-based \emph{anatomical} frame and the display-based \emph{image} frame (Fig.~\ref{fig:overview}A), which diverge once the slice is rotated.
Spatial terms can refer to either, with different results: ``the artery located directly ventral to the vertebra T4'' (\emph{anatomical-relative}) denotes the same structure under any rotation, while the target of ``the bone closest to the image's top-left corner'' (\emph{image-absolute}) changes with rotation.
This calls for a task definition that, like GRES, allows multiple or no targets, and that also resolves spatial terms in the frame they invoke.

In this paper, we introduce \textbf{Medical Generalized Referring Expression Segmentation} (\texttt{MedGRES}), a task in which a natural-language expression selects a possibly empty set of anatomical structures, with expressions organized into eight categories according to how the target is specified (Fig.~\ref{fig:overview}B).
To support \texttt{MedGRES}, we also construct the \textbf{gRefMED} dataset from the TotalSegmentator CT and MRI collections~\cite{wasserthal2023totalsegmentator,akinci2025totalsegmentator}. It contains $102{,}379$ unique 2D slices, each presented at four in-plane rotations ($0^\circ$, $90^\circ$, $180^\circ$, $270^\circ$), with expressions generated separately for each rotation ($6{,}881{,}240$ in total). Since rotation changes which structure lies at a given image position, image position does not predict anatomical direction, and a model must infer the frame from the expression itself. 
Expressions are generated deterministically from the segmentation masks: rules derive the target and the elements of each query from the mask geometry and an anatomical knowledge base, which are then phrased in natural language; half of the test set has been manually reviewed.
Working on 2D slices allows direct comparison with existing medical and GRES models and keeps every spatial expression answerable within the displayed plane.

We benchmark six models on gRefMED, both zero-shot and after fine-tuning: three medical-domain models, BiomedParse~\cite{zhao2025biomedparse}, Medical SAM3~\cite{jiang2026medical}, and UniBiomed~\cite{wu2026unibiomed}, two general-domain GRES models, ReLA~\cite{liu2023gres} and DeRIS~\cite{dai2025deris}, and SAM3~\cite{carion2025sam3segmentconcepts}, the natural-image base model of Medical SAM3.
No model transfers to the task zero-shot. 
Fine-tuning raises the best model from $13.5\%$ to $77.1\%$ cIoU (Fig.~\ref{fig:overview}C), but two difficulties persist: expressions in the anatomical frame remain harder than those in the image frame, even for the same structure on the same slice, and rejecting an absent
structure is hardest when the expression names one side and the structure is visible only on the other.
Comparing SAM3 with Medical SAM3 further shows that medical-domain pretraining matters mostly for MRI, the less represented modality.

\noindent
Our contributions are threefold:
\begin{itemize}
    \item We define \texttt{MedGRES}, a referring segmentation task for anatomy in CT and MRI in which an expression selects a possibly empty set of structures, with an eight-category taxonomy that separates anatomical-relative from image-absolute spatial expressions.
    \item We build gRefMED, a dataset of $102$K CT and MRI slices, each presented at four in-plane rotations that decouple the anatomical and image frames, with $6.9$M expressions generated by deterministic rules on the segmentation masks. 
    \item We benchmark three medical-domain and three general-domain models, both zero-shot and after fine-tuning, finding that anatomical-relative expressions remain harder than image-absolute ones and that rejecting an absent target is weakest when it requires reading laterality.
\end{itemize}

\noindent
We will release gRefMED, its generation pipeline, the evaluation code, and all adapted model weights as a reproducible testbed for future \texttt{MedGRES} research upon publication of this work.

\section{Related Work}
\label{related}

\minisection{Language-Guided Medical Image Segmentation.}
Promptable models such as SAM~\cite{kirillov2023sam,ravi2024sam2} and their medical adaptations~\cite{ma2024medsam,cheng2023sammed2d,wang2025sammed3d,ma2025medsam2} take geometric prompts. Language-guided models take concept names or short descriptions, either in dedicated architectures~\cite{li2023lvit,liu2023clipdriven,du2024segvol,huang2024cat,zhao2025sat,zhao2025biomedparse,zhao2025biomedparsev} or by pairing vision-language encoders with promptable segmenters~\cite{aleem2024salip,koleilat2024medclipsam}. SAM~3~\cite{carion2025sam3segmentconcepts} accepts concept prompts that match multiple instances and adds a presence head for absent concepts; MedSAM3~\cite{liu2025medsam3} and Medical SAM3~\cite{jiang2026medical} adapt it to medical data. In all of these, text selects a label from the training vocabulary, and multi-instance prediction and presence detection only decide how many concept instances appear, or whether it appears at all. \texttt{MedGRES} keeps the anatomical vocabulary but defines the target set through function, group membership, property, or relation, and interprets spatial terms in a stated reference frame.

\minisection{Referring Expression Segmentation.}
Referring expression comprehension~\cite{yu2016modeling,9285213} and segmentation~\cite{hu2016segmentation,ding2021vlt,yang2022lavt,wang2022cris} localize the single object an expression describes; GRES and gRefCOCO~\cite{liu2023gres,ding2026grex} extend this to multiple or no targets. LLM-based models~\cite{lai2024lisa,xia2024gsva,rasheed2024glamm} handle implicit and multi-target expressions, with instance-level alignment~\cite{nguyen2026instalign} and latent expression generation~\cite{yu2025latentvg} as recent directions.
\texttt{MedGRES} adopts the set-valued output of GRES, but anatomical expressions raise two issues absent for natural images. First, a photograph has a single spatial frame (the viewer's), while a medical image has both an anatomical and an image frame, which reorientation decouples. %
Second, a no-target expression in gRefCOCO describes something absent from the image; in \texttt{MedGRES} it can name structures that are present but whose stated relation does not hold.

\minisection{Datasets for Language-Guided Medical Segmentation.}
MS-CXR~\cite{boecking2022msCXR}, VinDr-CXR~\cite{nguyen2022vindrcxr}, and PadChest-GR~\cite{castro2025padchestgr} link text to bounding boxes, and Med-GRIT-270k~\cite{huang2024bird} provides region-level instructions. Mask-based resources include M3D-RefSeg~\cite{bai2024m3d} (volumetric referring expressions), RadGenome-Chest CT~\cite{zhang2024radgenome} (region-grounded reports), and ReXGroundingCT~\cite{baharoon2026rexgroundingct} (chest CT findings), while MedPLIB~\cite{huang2025medplib}, MediSee~\cite{tong2025medisee}, MedSeg-R~\cite{huang2025medsegr}, and MedReasoner~\cite{yan2026medreasoner} pair image-mask data with reasoning-style instructions. Closest to our setting, PosMed~\cite{trinh2025prsmed} derives positions from masks using image quadrants and a central region, and MR-MedSeg~\cite{tong2025mediround} supports multi-round reasoning over anatomical, functional, and spatial relationships.
In these datasets text describes clinical findings, reports, or diagnostic questions, with anatomy serving as context rather than the target. Spatial language, when present, uses a single frame, and no-target cases are not evaluated as ground truth. By contrast, gRefMED restricts expressions to anatomy, making target sets verifiable against ground-truth masks. It also annotates spatial relations in both frames and decouples them through rotation, and evaluates multi-target and no-target expressions as ground truth.

\section{Medical Generalized Referring Expression Segmentation (\texorpdfstring{\texttt{MedGRES}}{MedGRES})}
\label{sec:mgres}

\begin{figure*}[t]
    \centering
    \includegraphics[width=1\textwidth]{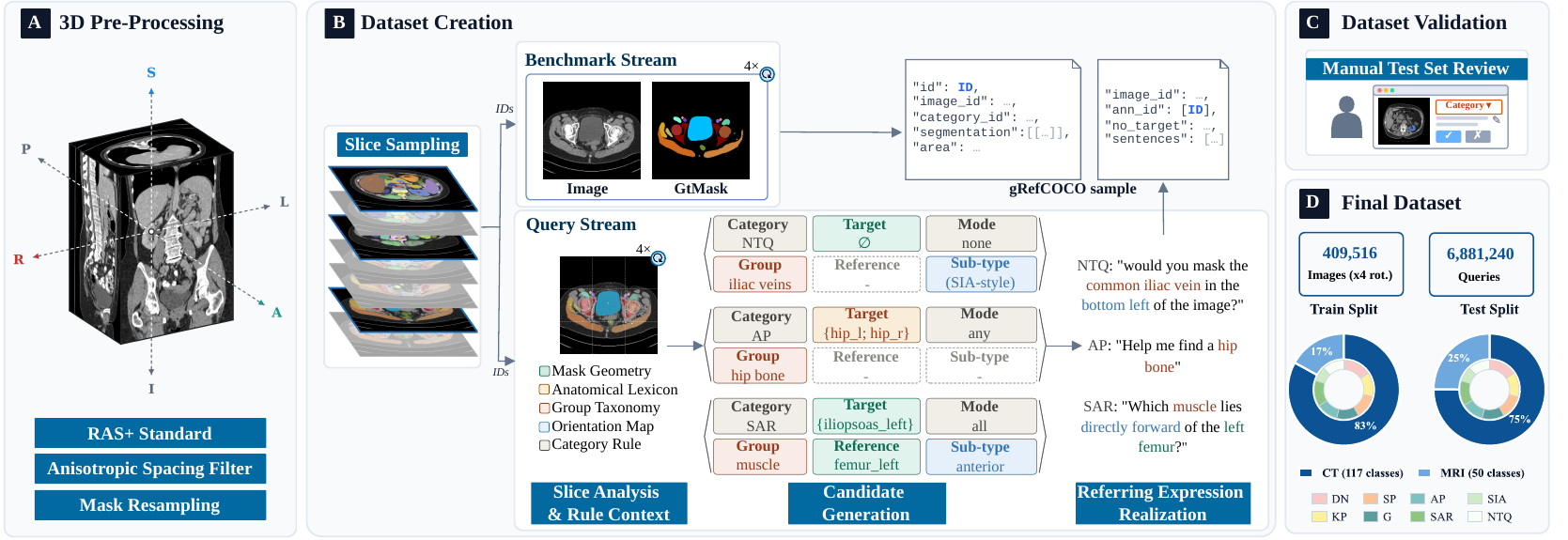} %
    \caption{\textbf{gRefMED dataset construction pipeline.} \textbf{(A)}~TotalSegmentator CT and MRI volumes are reoriented to the RAS+, masks are resampled to their image grid, and only slices at native resolution are kept. \textbf{(B)}~Sampled 2D slices feed two streams whose outputs form a gRefCOCO-style sample. The \emph{benchmark stream} stores each image, under four in-plane rotations, with its ground-truth masks. The \emph{query stream} applies category rules to the mask geometry of each slice and a rule context (anatomical lexicon, group taxonomy, orientation map), generating \emph{candidates}: the elements of a query (category, target set, mode, and, where relevant, group, reference, and sub-type) before it is phrased. The sampled candidates are then realized as natural-language expressions. Box colors give the source of each field (legend), and words in the expressions share the color of the field they express.
    \textbf{(C)}~Half of the test set is reviewed manually. \textbf{(D)}~409,516 images (102,379 slices, each under four rotations) and 6,881,240 queries, with the CT/MRI share and the category distribution of train/test split.}

    \label{fig:mgres_pipe}
\end{figure*}

\texttt{MedGRES} adopts the formulation of GRES~\cite{liu2023gres} and grounds it in anatomy. 
Let \(x\) be a 2D CT or MRI slice, and let \(S(x)=\{s_1,\ldots,s_K\}\) denote its \(K\) annotated anatomical structures.
A referring expression \(e\) determines a \emph{target set} \(R(x,e)\subseteq S(x)\) and a \emph{mode} \(m(e)\in\{\textit{all},\textit{any},\textit{none}\}\): in mode \textit{all}, the ground-truth mask \(Y\) is the union of the structures in \(R(x,e)\); in mode \textit{any}, each structure in \(R(x,e)\) is a correct answer on its own; in mode \textit{none}, \(R(x,e)=\emptyset\) and \(Y\) is empty.
A model receives only \((x,e)\) and predicts a mask \(P\); it is said to abstain when \(P=\emptyset\).

\texttt{MedGRES} organizes referring expressions into eight categories according to how the target is specified  (Fig.~\ref{fig:overview}\textbf{B}):
\begin{itemize}
    \item \textbf{Direct Name (DN):} refers to a structure by its anatomical name, a synonym, or a standard abbreviation (\eg, ``the innominate bone'' for the hip bone, ``T10'' for the tenth thoracic vertebra); %
    \item \textbf{Knowledge-Based Property (KP):} refers to a structure through a priori anatomical knowledge, such as its function (\eg, ``the organ that holds swallowed food''), its shape (\eg, ``the flat triangular bone of the right shoulder''), its known color (\eg, ``the red lymphoid organ''), or its connections to other structures (\eg, ``the vein formed by the two brachiocephalic veins''); 
    \item \textbf{Slice-Based Property (SP):} identifies a structure by a property measured in the slice, such as its size or its extreme position among the visible members of a group (\eg, ``the gastrointestinal segment with the smallest cross-section'', ``the most posterior abdominal organ''); 
    \item \textbf{Spatial Anatomical Relation (SAR):} identifies a structure by its spatial relation to one or two reference structures in the anatomical frame: direction (``posterior to''), adjacency (``directly posterior to''), closeness (``nearest to''), betweenness (``between''), or
    containment (``around'', ``inside''); (\eg, ``the structure between the thigh bone and the left gluteus medius'');
    \item \textbf{Spatial Image Absolute (SIA):} identifies a structure by its position in the image frame, using image directions: within a half, third, quadrant, or in the center, or nearest to the middle, a corner, or an edge (\eg, ``the digestive organ in the bottom-left quadrant of the image'');
    \item \textbf{Group (G):} refers to all visible structures sharing an anatomical, functional, or histological characteristic (\eg, ``all the floating ribs'', ``every single organ of the urinary system''); %
    \item \textbf{Ambiguity \& Plurality (AP):} refers to a class without specifying which instance, while several instances are visible (\eg, ``a single one of the iliopsoas muscles'' when both are visible); 
    \item \textbf{No-Target Query (NTQ):} refers to a structure absent from the slice 
    (\eg, ``the common carotid artery in the bottom right of the image'', when it is not in the image)
    or to a relation or position that no visible structure satisfies (\eg, ``the lung lobe inferior to the right-sided kidney''). %
\end{itemize}

The categories differ in three aspects: the information that identifies the target, the reference frame in which it is expressed, and the mode of the answer.

Besides a name (DN), a target can be identified by a property, either measured in the input slice (SP) or known a priori about the structure (KP), such as its function or its color. 
SP can therefore select different structures in different slices, whereas KP holds in every slice containing the structure. 
Since CT and MRI images are grayscale, and tissue intensity depends on the modality and, in MRI, on the sequence, color cannot be measured in the slice: SP relies on geometric properties only, namely relative size and extreme position, and color enters \texttt{MedGRES} only as anatomical knowledge in KP.

Natural images have no canonical frame other than the viewer's, whereas anatomy has one defined by the patient, which does not follow the image (Sec.~\ref{sec:intro}). 
SAR and SP use the anatomical frame and SIA the image frame. Since a direction word alone does not determine the frame, each expression states it: left and right refer to ``the patient's'' side in SAR and SP, and to the image in SIA.

GRES introduced expressions with several targets, read as referring to all of them, and expressions with none~\cite{liu2023gres}. Anatomy contains many paired and repeated structures (kidneys, lung lobes, ribs, vertebrae), so \texttt{MedGRES} also distinguishes the indefinite reading: G asks for all members of a group (``all the lobes of the left lung''), whereas AP (``any lobe of the left lung'') asks for exactly one, any of which is correct, so segmenting several of them is an error. 

NTQs are built so that the absence of a target can only be established from the content of the slice. In wording, each NTQ is phrased like an expression of another category (DN, KP, G, AP, SAR, or SIA), with its identifying information and frame, so it cannot be recognized from the text alone. In content, it refers to a plausible structure, as no-target expressions in gRefCOCO do~\cite{liu2023gres}. 
Absent structures are drawn from those that frequently co-occur with the visible ones, \ie, structures of the same body region that lie outside the slice, such as ``the heart'' in an upper abdominal slice. 
The hardest case arises with paired structures whose contralateral counterpart is visible, as in ``the right clavicle'' when only the left clavicle is in the slice: the two have similar shape and intensity, so rejecting the expression requires reading laterality in the anatomical frame.

\section{gRefMED: A Dataset for \texorpdfstring{\texttt{MedGRES}}{MedGRES}}
\label{grefmed}

gRefMED contains 102,379 unique slices (84,284 CT and 18,095 MRI), each presented at four in-plane rotations, yielding 409,516 images. These images are associated with 6,881,240 referring expressions (5,677,080 CT and 1,204,160 MRI), annotated in the gRefCOCO format~\cite{liu2023gres}. In this section, we describe the full data collection and annotation pipeline.

\subsection{Data Sources and Selection}
Images and masks come from the CT and MRI collections of TotalSegmentator~\cite{wasserthal2023totalsegmentator,akinci2025totalsegmentator}. 
From the original cohorts (1939 CT, 1296 MRI subjects), we exclude volumes with empty masks (44 CT, 64 MRI), and volumes with a single eligible class (21 CT, 106 MRI), since they provide limited support for relational and multi-structure expressions. This results in a final cohort of 1874 CT subjects with 117 classes and 1126 MRI subjects with 50 classes.

We follow the patient-level split of TotalSegmentator, restricted to the retained cohort, obtaining 1,765 CT and 1,023 MRI subjects for training, and 109 CT and 103 MRI subjects for testing. The corresponding dataset comprises 95,812 unique slices (383,248 images) and 6,438,846 referring expressions for training, and 6,567 unique slices (26,268 images) and 442,394 expressions for testing.
Fig.~\ref{fig:mgres_pipe} shows the pipeline used to generate gRefMED: (A) volume and mask pre-processing (Sec.~\ref{preproc}), (B) dataset creation (Sec.~\ref{dataset_creation}), and (C) validation (Sec.~\ref{postpro}).

\subsection{Volume and Mask Pre-Processing}
\label{preproc}

Image volumes and masks are reoriented to RAS+, and each mask is resampled to its image with nearest-neighbor interpolation when their grids differ (Fig.~\ref{fig:mgres_pipe}A). 
Throughout the paper, a \emph{view} denotes one of the three slice orientations (axial, coronal, sagittal), and \emph{in-plane} refers to the two axes spanning a slice.
Slices are extracted only in views that keep the native resolution of the volume. Isotropic volumes contribute all three views. 
Anisotropic volumes have a larger voxel spacing along one axis, \eg, $0.8 \times 0.8 \times 5$\,mm for an axial acquisition with thick slices.
From them, we extract only the slices perpendicular to that axis (axial in this example), since in the
other two views the coarse axis would be in-plane, with few pixels and low
resolution along it.
Details are given in Sec.~\ref{supp:preproc} of the Supplementary Material.

\subsection{Dataset Creation}
\label{dataset_creation}

\label{slice_sampling}

\minisection{Slice sampling.}
For each subject and retained view, we select up to 15 of the slices containing eligible targets, or all of them when fewer are available. A greedy procedure builds the subset one slice at a time. It favors slices with rare (\ie, infrequent) classes, or class sizes not yet covered, and it penalizes slices whose class composition repeats those already selected. A minimum index separation further spreads the selection along the volume. Compared with equally spaced and random sampling, this yields higher class coverage, higher size coverage, and lower redundancy. Sec.~\ref{supp:sampling} of the Supplementary Material gives additional details.

\minisection{Benchmark and query streams.}
The selected slices feed two parallel streams (Fig.~\ref{fig:mgres_pipe}B), both instantiated at four in-plane rotations ($0^\circ$, $90^\circ$, $180^\circ$, $270^\circ$). The benchmark stream stores the rotated full-size images and masks. The query stream generates the expressions: for each rotation, it computes
the mask geometry of the visible structures and reads the orientation map, a fixed table that maps each image side to each in-plane anatomical direction for every view and rotation (\eg, anterior is at the top of an axial slice at $0^\circ$ and on the right at $90^\circ$). Since the orientation map rotates with the image,
DN, KP, SP, SAR, G, AP, and NTQs derived from them do not depend on the image frame and are valid on all four rotations. SIA expressions and image-frame NTQs are generated separately for each rotation.

\label{gen}

\minisection{Candidate generation.}
Expressions are generated deterministically from the masks of each slice (Fig.~\ref{fig:mgres_pipe}B). Category-specific rules first derive \emph{candidates}, \ie, the elements of a query before it is phrased, from the geometry of each visible structure of at least 30 pixels and a rule context made of an anatomical lexicon, a group taxonomy, and the orientation map. 
A candidate holds the target set and mode (Sec.~\ref{sec:mgres}), together with what is needed to phrase the query: the group of the target, a reference structure, an anatomical direction, or an image position, where required.
The candidates of SP, SAR, SIA, and NTQ are further labeled with a \emph{sub-type}: the property, relation, or image position identifying the target (Sec.~\ref{sec:mgres}) and, for an NTQ, the category whose phrasing it borrows.
Sec.~\ref{sec:rulecontext} of the Supplementary Material describes the rule context, Sec.~\ref{sec:shared} the shared generation machinery, and Sec.~\ref{sec:categories} lists all rules.

\minisection{Candidate sampling and query realization.}
From the candidates of each slice, we sample 16 per image, split equally across the eight categories and then across the sub-types and target structures of each category.
Since SAR and SIA often find no valid target, a preliminary pass places one SAR and one SIA candidate on every image having a candidate for them, raising the mean to 16.8 queries per image
(Secs.~\ref{sec:balancing} and~\ref{sec:stats} of the Supplementary Material). 
Each sampled candidate is then realized as a query by filling templates: its fields select words from the lexicon, 
and the resulting phrase is embedded in one of twelve sentence forms, such as an imperative or a question.
In SP, SAR, and SIA the target is never named, but referred to through its group. 

\minisection{Benchmark format.}\quad%
Each instance pairs a full-size image and an expression with its target set,
given as TotalSegmentator class IDs and the corresponding masks or with an empty target for an NTQ. A model receives only the image and the expression. 
In mode \emph{any}, the target set lists one mask per visible instance of the group, and any one of them is a correct answer.

\subsection{Dataset Validation}
\label{postpro}
Half of the test set is manually reviewed: annotators check each expression, its category, and its ground-truth mask against the image, and refine any of them where needed. Refinements
concern $0.82\%$ of the reviewed expressions, almost all DN expressions and all lexical, with no ground-truth mask changed: some synonyms of the lexicon, although attested
in the literature, do not uniquely denote the labeled class (\eg, ``paraspinal muscle'' for the autochthon, which is not the only paraspinal muscle). We replaced them so that each expression refers unambiguously to its ground-truth mask. Sec.~\ref{supp:review} of the Supplementary Material describes the review protocol and lists the replaced terms.

\section{Experiments}
\label{sec:experiments} %
\begin{table*}[t]
  \centering
  \captionsetup{position=top}
  \caption{\textbf{Benchmark evaluation on the gRefMED test set (\%)}, zero-shot and after in-domain adaptation.}
  \label{tab:overall_and_category_results}

  \begin{subtable}[t]{0.595\textwidth}
    \centering
    \caption{By imaging modality: CT and MRI combined, then each modality alone.}
    \label{tab:results_modality}
    \adjustbox{max width=\textwidth}{
    \begin{tabular}[t]{l *{4}{c} *{4}{c} *{4}{c}}
  \toprule

  \textbf{Model}
  & \multicolumn{4}{c}{\textbf{CT+MRI}}
  & \multicolumn{4}{c}{\textbf{CT}}
  & \multicolumn{4}{c}{\textbf{MRI}} \\
  \cmidrule(lr){2-5}
  \cmidrule(lr){6-9}
  \cmidrule(lr){10-13}

  & gIoU & cIoU & T-Acc & N-Acc
  & gIoU & cIoU & T-Acc & N-Acc
  & gIoU & cIoU & T-Acc & N-Acc \\

  \midrule

  \rowcolor{fullft}
  \multicolumn{13}{l}{\textit{Zero-Shot}} \\

  BiomedParse
  & \textbf{22.0} & \textbf{13.5} & 39.0 & 78.5
  & \textbf{23.3} & \textbf{17.5} & 42.6 & 76.2
  & \textbf{18.0} & \textbf{8.4} & 27.9 & 85.3 \\

  Medical SAM3
  & 9.0 & 4.7 & 44.7 & 52.3
  & 9.2 & 5.6 & 45.5 & 52.3
  & 8.5 & 3.7 & 42.1 & 52.2 \\

  UniBiomed
  & 6.8 & 5.2 & \textbf{75.2} & 25.9
  & 7.2 & 6.9 & \textbf{73.6} & 28.0
  & 5.7 & 3.8 & \textbf{80.2} & 19.6 \\

  ReLA
  & 8.0 & 3.6 & 62.0 & 44.1
  & 8.1 & 4.2 & 60.6 & 45.6
  & 7.7 & 3.2 & 66.1 & 39.9 \\

  DeRIS
  & 6.7 & 2.9 & 66.1 & 30.9
  & 6.7 & 3.2 & 65.8 & 30.5
  & 6.9 & 2.7 & 66.9 & 32.2 \\

  SAM3
  & 12.0 & 0.6 & 0.6 & \textbf{99.6}
  & 12.0 & 0.4 & 0.6 & \textbf{99.7}
  & 12.1 & 0.8 & 0.8 & \textbf{99.4} \\

  \midrule

  \rowcolor{fullft}
  \multicolumn{13}{l}{\textit{In-Domain Adaptation}} \\

  BiomedParse
  & \textbf{75.2} & \textbf{77.1} & \textbf{99.3} & 89.3
  & \textbf{78.3} & \textbf{83.5} & \textbf{99.7} & 91.3
  & \textbf{65.8} & \textbf{70.3} & \textbf{98.1} & 83.5 \\

  Medical SAM3
  & 72.4 & 74.9 & 96.3 & 94.6
  & 75.4 & 81.5 & 97.9 & 95.4
  & 63.2 & 67.9 & 91.6 & 92.3 \\

  UniBiomed
  & 54.6 & 61.4 & 95.8 & 85.4
  & 56.8 & 67.0 & 97.8 & 85.9
  & 48.0 & 55.1 & 89.7 & 83.7 \\

  ReLA
  & 48.3 & 63.3 & 71.7 & 95.4
  & 51.0 & 70.1 & 74.5 & 95.6
  & 40.3 & 55.4 & 63.4 & \textbf{94.7} \\

  DeRIS
  & 66.2 & 71.4 & 93.3 & \textbf{95.6}
  & 68.8 & 78.4 & 94.7 & \textbf{96.2}
  & 58.4 & 64.0 & 89.3 & 93.8 \\

  SAM3
  & 62.5 & 52.1 & 89.8 & 90.2
  & 72.7 & 75.8 & 98.3 & 92.0
  & 31.6 & 26.4 & 64.2 & 85.1 \\

  \bottomrule
  \end{tabular}
  
    }
  \end{subtable}%
  \hfill%
  \begin{subtable}[t]{0.395\textwidth}
    \centering
    \caption{By category (CT+MRI): gIoU; N-Acc for \cat{NTQ}.}
    \label{tab:results_category}
    \adjustbox{max width=\textwidth}{

\begin{tabular}[t]{l *{8}{c}}
\toprule
\textbf{Model} & \multicolumn{8}{c}{\textbf{CT+MRI}} \\
\cmidrule(lr){2-9}
& \cat{DN} & \cat{KP} & \cat{SP} & \cat{G} & \cat{SAR} & \cat{SIA} & \cat{AP} & \cat{NTQ} \\
\midrule

\rowcolor{fullft}
\multicolumn{9}{l}{\textit{Zero-Shot}} \\

BiomedParse
& \textbf{36.4} & \textbf{5.8} & 2.5 & \textbf{17.6}
& 1.5 & 2.8 & \textbf{28.1} & 78.5 \\

Medical SAM3
& 3.6 & 1.6 & 2.3 & 5.4
& 2.0 & 2.4 & 5.0 & 52.3 \\

UniBiomed
& 5.4 & 3.0 & 2.6 & 5.6
& \textbf{2.4} & 2.7 & 8.0 & 25.9 \\

ReLA
& 1.7 & 1.3 & 4.0 & 5.3
& 1.8 & \textbf{5.6} & 3.7 & 44.1 \\

DeRIS
& 2.2 & 1.8 & \textbf{4.3} & 6.5
& 2.3 & 4.5 & 3.9 & 30.9 \\

SAM3
& 0.9 & 0.0 & 0.0 & 0.2
& 0.0 & 0.0 & 0.3 & \textbf{99.6} \\

\midrule

\rowcolor{fullft}
\multicolumn{9}{l}{\textit{In-Domain Adaptation}} \\

BiomedParse
& \textbf{71.7} & \textbf{72.2} & \textbf{67.6} & \textbf{80.1}
& \textbf{69.7} & \textbf{73.2} & \textbf{80.2} & 89.3 \\

Medical SAM3
& 66.8 & 68.4 & 62.8 & 78.8
& 64.5 & \textbf{73.2} & 74.7 & 94.6 \\

UniBiomed
& 45.4 & 47.5 & 44.9 & 59.5
& 45.4 & 52.0 & 62.3 & 85.4 \\

ReLA
& 33.3 & 34.9 & 36.6 & 61.5
& 29.9 & 47.5 & 57.6 & 95.4 \\

DeRIS
& 56.1 & 59.1 & 57.7 & 70.7
& 58.1 & 66.2 & 72.1 & \textbf{95.6} \\

SAM3
& 55.4 & 56.4 & 52.7 & 68.5
& 51.3 & 63.5 & 67.8 & 90.2 \\

\bottomrule
\end{tabular}

    }
  \end{subtable}
\end{table*}

We benchmark six publicly available segmentation models on
gRefMED, evaluating their released checkpoints in zero-shot and after
in-domain adaptation under a common protocol. We report overall results
(CT+MRI), by modality and expression category, and further analyze spatial grounding, scaling
with training data, and selective adaptation.
Sec.~\ref{sec:supp_retention} of the Supplementary Material assesses
source-domain retention on the Medical Segmentation Decathlon~\cite{antonelli2022msd}.

\subsection{Experimental Setup}
\label{sec:setup}

\minisection{Compared methods.}
We compare three groups of text-guided segmentation models. The medical-domain
models BiomedParse~\cite{zhao2025biomedparse}, Medical
SAM3~\cite{jiang2026medical}, and UniBiomed~\cite{wu2026unibiomed} are trained
on medical images with concept-level prompts, but without referring-expression
supervision. The general-domain GRES models ReLA~\cite{liu2023gres} and
DeRIS~\cite{dai2025deris} are trained on natural-image referring data,
including gRefCOCO, without medical images.
SAM3~\cite{carion2025sam3segmentconcepts}, a general-purpose concept
segmentation model trained on natural images and noun-phrase prompts, is the
base model of Medical SAM3 and thus isolates the contribution of
medical-domain pretraining. Sec.~\ref{sec:supp_methods} of the
Supplementary Material summarizes their architectures.

\minisection{Metrics.}
Since \texttt{MedGRES} keeps the GRES formulation in which an expression may
refer to one, several, or no structures, we evaluate using the
established GRES metrics gIoU, cIoU, T-Acc, and N-Acc~\cite{liu2023gres}. The
only adjustment concerns \cat{AP} queries, for which any one of several
visible instances is a correct answer: the prediction is compared with the
instance it overlaps best (highest IoU); segmenting several instances
therefore lowers the IoU. cIoU accumulates pixels over the test set
and is therefore dominated by large structures; we use gIoU, which weights all
queries equally, as the main metric and for model selection. Definitions are
given in Sec.~\ref{sec:supp_metrics} of the Supplementary Material.

\minisection{Implementation details.}
Each model is adapted on the gRefMED training split with the training recipe
of its released implementation, under a schedule shared by all models: a
single epoch with an effective batch size of 512, and a learning rate reduced
on plateau of the validation gIoU computed on a held-out 10\% of the
training subjects. Test results are obtained with the weights at the end of
the epoch. See Sec.~\ref{sec:supp_training} of the Supplementary Material for full details.

\subsection{Results}

\minisection{Zero-shot.}
Tab.~\ref{tab:overall_and_category_results} reports 
results on the gRefMED test set by imaging modality (Tab.~\ref{tab:results_modality}) and by query category (Tab.~\ref{tab:results_category}, for CT+MRI). Zero-shot performance is poor across all models. Neither medical-domain knowledge nor prior GRES supervision alone transfers effectively to \texttt{MedGRES}. SAM3 abstains on almost every query (T-Acc \(0.6\%\), N-Acc \(99.6\%\)), so its \(12.0\%\) gIoU comes from no-target queries (\cat{NTQ}) alone: it behaves as a trivial empty-mask predictor, which scores \(11.9\%\) gIoU because \(11.9\%\) of the test queries have no target. Only BiomedParse handles Direct Name (\cat{DN}) queries to some extent, consistent with its concept-level training; Medical SAM3, also trained with concept-level prompts, does not. Property queries, knowledge-based (\cat{KP}) and slice-based (\cat{SP}), and spatial queries, image-absolute (\cat{SIA}) and anatomical-relative (\cat{SAR}), are much harder, as recognition of an explicitly named anatomical concept is no longer sufficient.

\minisection{In-domain adaptation.}
In-domain adaptation produces large gains for every model. BiomedParse reaches the highest overall gIoU and cIoU, followed by Medical SAM3. 
Performance remains consistently lower on MRI than CT. MRI is less represented in gRefMED and more variable across sequences, so it provides fewer and less homogeneous examples. The gap is largest for SAM3, which reaches $62.5\%$ gIoU overall, below DeRIS and $9.9$ points below Medical SAM3, its medically pretrained counterpart. On CT, SAM3 trails Medical SAM3 by only $2.7$ points ($72.7\%$ vs.\ $75.4\%$), whereas on MRI it reaches $31.6\%$ against $63.2\%$, the lowest MRI gIoU of all adapted models, and misses many more targets (T-Acc $64.2\%$ vs.\ $91.6\%$). 

\begin{figure}[!b]
    \centering
    \begin{subfigure}[t]{0.48\textwidth}
        \centering
        \includegraphics[width=\linewidth]{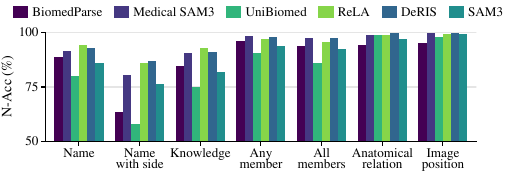}
        \caption{N-Acc for each \cat{NTQ} sub-type.}
        \label{fig:expression_ntq}
    \end{subfigure}%
    \hfill
    \begin{subfigure}[t]{0.48\textwidth}
        \centering
        \includegraphics[width=\linewidth]{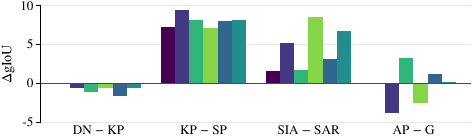}
        \caption{gIoU difference between two categories on queries that refer to the same structure on the same slice (\cat{AP} $-$ \cat{G}: the same group).}
        \label{fig:expression_pairs}
    \end{subfigure}
    \caption{\textbf{Expression analysis after in-domain adaptation (CT+MRI), for all models}; values in Tab.~\ref{tab:supp_expression_values}.}
    \label{fig:expression}
\end{figure}

Medical-domain pretraining thus adds little where gRefMED provides abundant supervision, but is decisive on the less represented modality. Across categories, \cat{KP} exceeds \cat{DN} for every adapted model: once exposed to \texttt{MedGRES} supervision, the models map anatomical descriptions to the corresponding concepts. Spatial queries depend on the frame they invoke: \cat{SIA} exceeds \cat{DN} for every model, whereas \cat{SAR} stays below \cat{SIA} and, with \cat{SP}, is among the two weakest categories of BiomedParse, Medical SAM3, and SAM3. Group (\cat{G}) and Ambiguity \& Plurality (\cat{AP}) remain among the strongest categories, as both largely require recombining anatomical concepts the models already know rather than learning new ones.

\minisection{Abstention.}
Adaptation raises both T-Acc and N-Acc for every model except SAM3, which abstains on almost every query zero-shot. It also balances the two for most models: ReLA abstains too often (T-Acc $71.7$ vs.\ N-Acc $95.4$), whereas BiomedParse and UniBiomed abstain less ($99.3$ vs.\ $89.3$ and $95.8$ vs.\ $85.4$).
By sub-type (Fig.~\ref{fig:expression_ntq}), adapted models reject unsatisfied relations and image positions in at least $94.3\%$ of the queries, but absent structures less reliably. The hardest sub-type for every model on CT+MRI ($58.2$--$86.9\%$) names a side whose contralateral structure is visible, which requires reading laterality. 
BiomedParse abstains on $63.5\%$ of these queries ($37.1\%$ on MRI; Tab.~\ref{tab:supp_ntq_modality}), against $90.9\%$ on the other absent structures.

\begin{figure}[t]
    \centering
    \begin{minipage}[t]{0.48\textwidth}
        \centering
        \includegraphics[width=\linewidth]{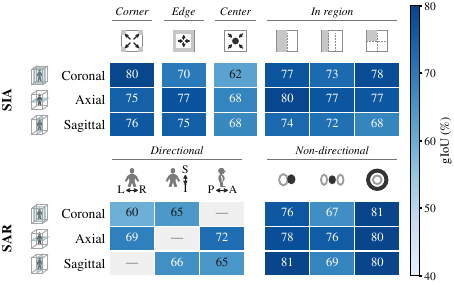}
        \caption{\textbf{Spatial grounding of BiomedParse after in-domain adaptation}: gIoU (\%)
        on target-present \cat{SIA} (top) and \cat{SAR} (bottom) queries (CT+MRI) per view (rows) and sub-type (columns).
        \cat{SIA}: corner, edge, center, half, third, and quadrant (each pooled over all its positions).
        \cat{SAR}: direction and adjacent relations, split by anatomical axis (RAS+: L-R, I-S, P-A), and closest, between, and containment (filled: target; outlined: reference). Dashes: axis not in-plane. All models in Tab.~\ref{tab:supp_grounding_models}.}
        \label{fig:grounding}
    \end{minipage}%
    \hfill
    \begin{minipage}[t]{0.48\textwidth}
        \centering
        \includegraphics[width=\linewidth]{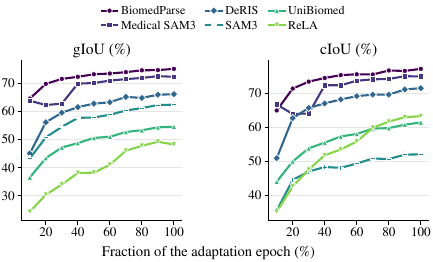}
        \caption{\textbf{Scaling with training data}. Test gIoU and cIoU (CT+MRI) of the checkpoints saved every 10\% of the adaptation epoch; values in Tab.~\ref{tab:supp_scaling}.}
        \label{fig:scaling}
    \end{minipage}
\end{figure}

\minisection{Spatial grounding.}
Fig.~\ref{fig:grounding} breaks down the target-present spatial queries of BiomedParse by sub-type and view.
Among \cat{SIA} sub-types, \emph{corner} is the easiest ($75$--$80\%$), while \emph{in region} sub-types drop in sagittal views.
\emph{Center} is the weakest in every view ($62$--$68\%$); since its phrasings denote the same location, this likely reflects the structures found there rather than the wording. 
For \cat{SAR}, directional relations are harder than non-directional ones ($66.2\%$ vs.\ $76.4\%$ over cells), which are at least as easy as \cat{SIA} ($73.7\%$): the gap between the two categories comes from directional relations.
These, like \emph{between}, are resolved best in axial views and drop in coronal and sagittal views, whatever their axis. 
Each view, however, shows different targets and references, so this does not isolate the effect of the view; it suggests that the difficulty of a relation depends on how the structures it involves are arranged in the slice.

\minisection{Same structure, different expressions.}
Fig.~\ref{fig:expression_pairs} compares two categories on queries about the same structure on the same slice, which the category scores of Tab.~\ref{tab:results_category} do not control. 
After adaptation, a knowledge-based description is as effective as the name for every model (within $1.6$ points), whereas zero-shot only BiomedParse handles names and not descriptions (Tab.~\ref{tab:results_category}).
A property read from the slice instead costs $7.1$--$9.4$ points, since its answer depends also on the other structures visible in the slice. 
\cat{SAR} stays below \cat{SIA} by $1.6$--$8.6$ points, so the anatomical frame is harder even for the same target, although part of this gap may come from locating the reference structure that \cat{SAR} expressions also require. 
On the same group, \cat{AP} and \cat{G} are within $3.8$ points, as adapted models learn to segment a single instance for \cat{AP} queries (Tab.~\ref{tab:supp_ap_g}).

\minisection{Scaling with training data.}
Fig.~\ref{fig:scaling} evaluates the checkpoints saved every 10\% of the adaptation epoch.
All models improve fastest early and then saturate: between the last two checkpoints gIoU changes by at most $1.0$ point.
After 10\% of the epoch, BiomedParse and Medical SAM3 are already within about $9$--$11$ points of their final gIoU, and BiomedParse leads throughout, whereas DeRIS, UniBiomed, and ReLA gain $18$--$24$ points over the epoch.
ReLA gains $+10.0$ points in the second half, against at most $4.6$ for the other models, and is thus the only one likely to benefit substantially from more data of the same kind. 
The clearest effect of pretraining comes from SAM3 and Medical SAM3, which share the same architecture: medical pretraining gives Medical SAM3 a lead that narrows during adaptation but persists, from $20.6$ points after 10\% of the epoch to $9.9$ at the end.

\begin{table}[t]
  \centering
  \footnotesize
  \setlength{\tabcolsep}{3pt}

  \caption{\textbf{Selective in-domain adaptation on gRefMED} (gIoU, \%, CT+MRI).
  The middle columns train only the listed component and leave the rest frozen for 50\% of the adaptation epoch; the last two columns train all components for 50\% and 100\% of the epoch.
  }
  \label{tab:overall_results_all}

  \newcommand{\hd}[1]{\begin{tabular}[b]{@{}c@{}}#1\end{tabular}}
  \begin{tabular*}{\columnwidth}{@{\extracolsep{\fill}}l c ccc cc@{}}
  \toprule
  & & \multicolumn{3}{c}{\textbf{Single component}} & \multicolumn{2}{c}{\textbf{All}} \\
  \cmidrule(lr){3-5}\cmidrule(l){6-7}
  \textbf{Model} & \hd{Zero-\\shot} & \hd{Image\\encoder} & \hd{Text\\encoder} & Decoder & 50\% & 100\% \\
  \midrule
  BiomedParse & 22.0 & 29.2 & 46.2 & 61.9 & 73.3 & 75.2 \\
  ReLA        & 8.0  & 27.6 & 19.7 & 13.7 & 38.3 & 48.3 \\
  \bottomrule
  \end{tabular*}
\end{table}

\minisection{Selective adaptation.}
Tab.~\ref{tab:overall_results_all} adapts a single component of BiomedParse (medical) and ReLA (GRES), with the rest frozen, for 50\% of the epoch, where most of the gain of full adaptation has occurred (Fig.~\ref{fig:scaling}), and compares it with adaptation of all components for the same 50\%.
For BiomedParse, the decoder alone recovers most of the gain ($61.9\%$ vs.\ $73.3\%$), the text
encoder alone reaches $46.2\%$, and the image encoder alone only $29.2\%$,
suggesting that its medical visual representation transfers and that the
bottleneck lies in mapping expressions to masks. 
For ReLA, the image encoder alone yields the largest gain ($8.0\%\rightarrow27.6\%$), consistent with the shift from natural to medical images, whereas the text encoder and the decoder alone gain less. 
For both models, the best single component remains about $11$ points below adaptation of all components,
so the gain requires adapting the components jointly.

\section{Conclusion}
We introduce \texttt{MedGRES}, a task in which a referring expression selects a possibly empty set of anatomical structures and each spatial term is resolved in the frame it states. To support it, we build gRefMED, which pairs 102K CT and MRI slices, each shown at four in-plane rotations, with 6.9M rule-generated expressions. 
Our benchmark shows that released text-promptable models do not transfer to this setting: medical models know the images but not the referring formulation, whereas GRES models know the formulation but not the images. 
A single epoch of adaptation on gRefMED raises the best model from $22.0\%$ to $75.2\%$ gIoU, but two difficulties persist across models: expressions read in the patient frame remain harder than those read in the image frame, even for the same structure on the same slice, and abstention is weakest when the named structure is absent but its contralateral counterpart is visible. Since performance saturates within the adaptation epoch, closing these gaps likely requires more than additional data of the same kind; gRefMED makes them directly measurable. 

\minisection{Limitations and future directions.}
Our results come from a single adaptation epoch and seed and our spatial comparison does not fully separate the reference frame from relational complexity. The results concern anatomical referring segmentation, not diagnosis. Moreover, expressions are rule-generated from a finite lexicon, the ground truth inherits the labels of TotalSegmentator, and 2D slices exclude volumetric relations. 
Natural next steps are independently written expressions, volumetric referring segmentation, and further source collections: since the generator needs only segmentation masks, it can turn other annotated datasets into referring and abstention data without new mask annotation.
We hope that \texttt{MedGRES} and gRefMED will help medical segmentation models learn not only what to segment, but also when nothing should be segmented and in which frame a description should be read, so that clinicians, annotators, and students can query a scan in their own words and trust both its answers and its abstentions.

\section{LLM Usage Statement}
\label{sec:llm-usage-statement}

The research ideas, technical approach, and scientific contributions of this paper are the authors' own. We used generative AI tools as assistants, with the authors directing the work and interpreting all experimental results.
For implementation and experiments, we used Claude Code (Claude Fable and Opus models) and OpenAI Codex (GPT models), including for scripts that convert experiment logs into tables for the authors' review. 
For figures, we used Claude Design and ChatGPT to help render the authors' hand-drawn sketches and descriptions. For manuscript preparation, we used Claude Code and OpenAI Codex to support the literature search, revise the abstract, introduction, and conclusion, and check the organization and presentation of the text.
The authors take full responsibility for the content and conclusions of this paper.

{
    \small
    \bibliographystyle{ieeenat_fullname}
    \bibliography{biblio}
}
 
\clearpage
\maketitlesupplementary
\appendix
\setcounter{table}{0}
\renewcommand{\thetable}{S\arabic{table}}
\setcounter{figure}{0}
\renewcommand{\thefigure}{S\arabic{figure}}

This supplementary material first describes how gRefMED is generated: the pre-processing of volumes and masks (Sec.~\ref{supp:preproc}) and the sampling of slices (Sec.~\ref{supp:sampling}); the rule context, \ie, the anatomical lexicon, the group taxonomy, and the orientation map (Sec.~\ref{sec:rulecontext}); the machinery shared by all categories (Sec.~\ref{sec:shared}) and the rule of each \texttt{MedGRES} category (Sec.~\ref{sec:categories}); the selection of the final queries (Sec.~\ref{sec:balancing}); the resulting statistics (Sec.~\ref{sec:stats}); and the manual review of the test queries (Sec.~\ref{supp:review}). 
The material then gives additional implementation details on the compared models, metrics, and adaptation protocol (Sec.~\ref{sec:supp_impl}), and additional results 
(Sec.~\ref{sec:supplementary_results}), including an ablation on the image rotations (Sec.~\ref{sec:supp_rotation_ablation}) and the retention of source-domain capabilities (Sec.~\ref{sec:supp_retention}).
Sections of this document are lettered and its figures and tables carry an S prefix (\eg, Sec.~\ref{supp:preproc}, Fig.~\ref{fig:sampling}, Tab.~\ref{tab:sampling_eval}); plain numbers refer to the main paper.

\section{Volume and Mask Pre-Processing}
\label{supp:preproc}

Image volumes are reoriented to the RAS+ coordinate convention before slice extraction, using only axis permutations and flips, so voxel intensities are never interpolated.
Under this convention, increasing voxel indices along the three volume axes correspond to left-to-right, posterior-to-anterior, and inferior-to-superior directions, respectively. 
Segmentation masks are independently reoriented in the same way and resampled onto their image grid, with nearest-neighbor interpolation, only when its shape, voxel spacing, or affine transformation differs from the corresponding image.
Volumes annotated with fewer than two structures are excluded.
The retained views are determined from the native voxel spacing, as described in Sec.~\ref{preproc} of the main paper.
When two axes share the largest spacing, the views orthogonal to both are retained. 

\FloatBarrier
\section{Slice Sampling}
\label{supp:sampling}

\begin{figure}[t]
    \centering
    \includegraphics[width=0.7\linewidth]{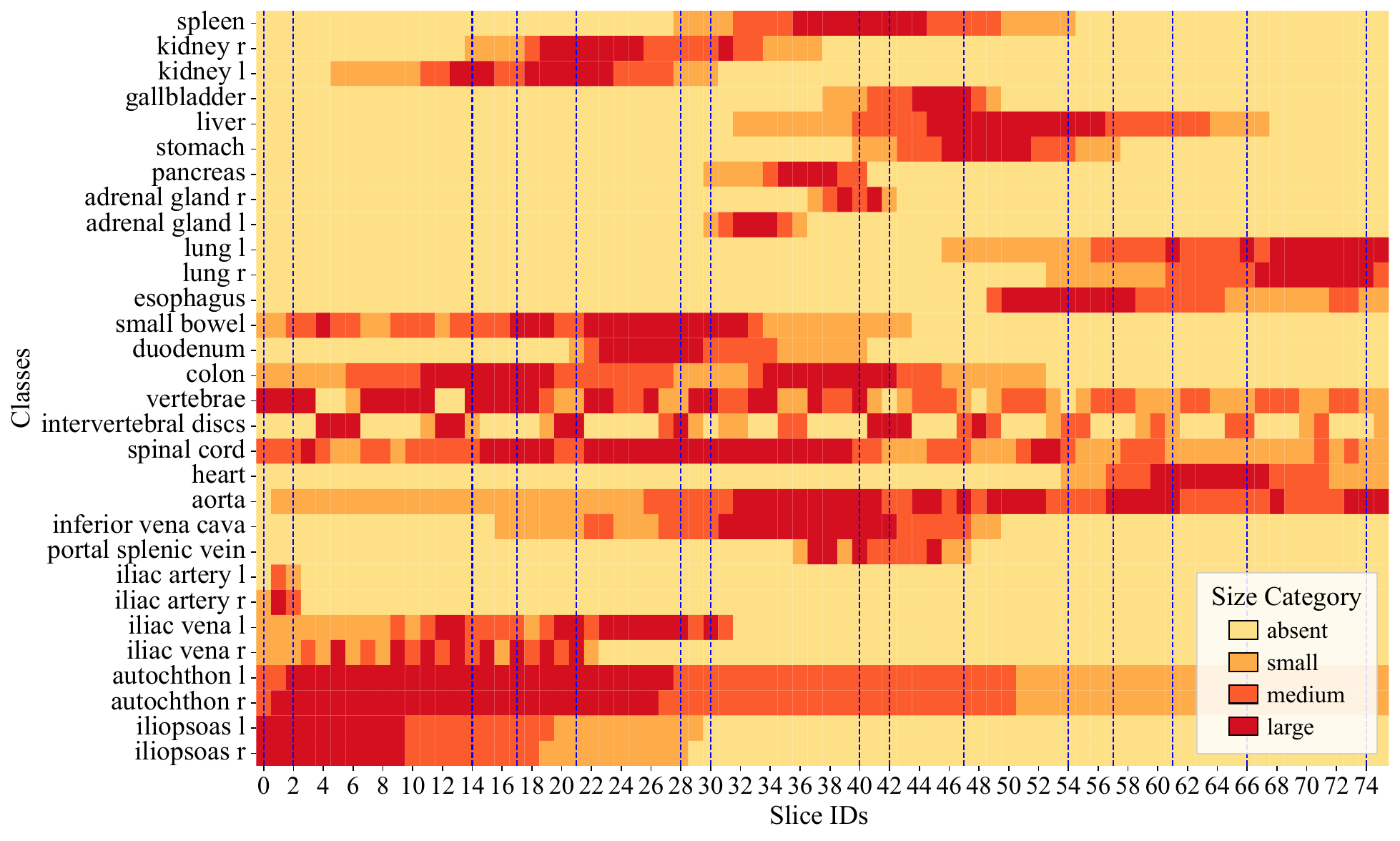}
    \caption{\textbf{Slice sampling on an example view (axial MRI).} Each cell gives the size category (absent, small, medium, large) of a structure (rows) in a slice (columns), with sizes defined by the quantiles of each structure's own areas. Dashed blue lines mark the $K{=}15$ slices selected by the greedy criterion of Sec.~\ref{supp:sampling}, which favors rare structures and sizes not yet covered and penalizes slices similar to those already selected.}
    \label{fig:sampling}
\end{figure}

Each view of a volume contains hundreds of in-plane slices, many nearly identical to their neighbors.
Instead of extracting all of them, we select $K$ slices per plane ($K{=}15$ by default) meeting three desiderata: \emph{class coverage}, \ie, reproducing the distribution of anatomical structures across slices without missing rare ones; \emph{size coverage}, \ie, showing each structure at different cross-sectional sizes; and \emph{low redundancy}, \ie, avoiding slices that carry essentially the same information. 
Sampling is performed independently for each volume and view on an area table storing the number of pixels of each structure in each slice (pixels shared by overlapping structures count for both).
Slices without annotations are discarded, leaving $N$ candidates, and if $N \leq K$ all of them are kept.
Otherwise, slices are added greedily, one per iteration, choosing the candidate with the highest score with respect to the current selection. The score (i) rewards structures still below a target number of slices, proportional to their frequency and at least one, with higher weights for rare structures; (ii) rewards (structure, size) pairs not yet covered, with small, medium and large sizes defined by quantiles of each structure's own areas; and (iii) penalizes the highest cosine similarity between the candidate's per-structure areas, normalized by each structure's maximum, and those of the selected slices. Since scores are recomputed after each addition, the selection moves towards what is still missing. Selected slices must also lie at least a distance proportional to $N/K$ apart; the constraint is relaxed when no candidate satisfies it, so exactly $K$ slices are always selected. Fig.~\ref{fig:sampling} shows the resulting selection on an example view. The procedure is deterministic, and all hyper-parameters are available in the released code.

Each selected slice is stored at full in-plane resolution in \texttt{int16} for CT, which is lossless for Hounsfield units, and \texttt{float32} for MRI.
No intensity normalization is applied, leaving it to each model's own preprocessing.
Slices are transposed and flipped so that, when displayed with the first array row at the top, they match the default views of 3D Slicer, \ie, the radiological convention: the patient's right appears on the viewer's left in axial and coronal slices.
The corresponding masks undergo the same transformation and are stored as multi-label maps, \ie, one binary mask per structure present in the slice, so overlapping structures are never overwritten. This is an intermediate format, as the masks are then converted into gRefCOCO~\cite{liu2023gres} format for evaluation and fine-tuning. 

\begin{table*}
\caption{\textbf{Comparison of slice-selection strategies on all views of the dataset} (5622 CT, 1218 MRI), with $K{=}15$ slices per view: our greedy criterion (Sec.~\ref{supp:sampling}), equally spaced slices, and random slices (mean $\pm$ std over 20 runs). \emph{Coverage} and \emph{rare coverage}: classes (all / present in $\leq$10\% of the slices) that appear in at least one selected slice. \emph{Small coverage}: classes selected at least once with at most 25\% of their maximum area. \emph{JS}: Jensen--Shannon divergence between the class frequencies of the selection and of the volume. \emph{Redundancy}: mean pairwise Jaccard similarity between the class sets of the selected slices. \emph{Informativeness}: mean fraction of the volume's classes present in a selected slice. Values are $\times 100$ and averaged over views (rare coverage over the views with at least one rare class). Masks smaller than 30\,px, which are not used for query generation, are treated as absent. Best values in bold.}
\label{tab:sampling_eval}
\adjustbox{width=\textwidth}{
\begin{tabular}{llcccccc}
\toprule
\textbf{Method} & \textbf{Modality} & \textbf{Coverage} $\uparrow$ & \textbf{Rare coverage} $\uparrow$ & \textbf{Small coverage} $\uparrow$ & \textbf{JS} $\downarrow$ & \textbf{Redundancy} $\downarrow$ & \textbf{Informativeness} $\uparrow$ \\
\midrule
\multirow[t]{2}{*}{Ours} & CT  & \textbf{97.2} & \textbf{88.2} & \textbf{65.1} & 1.1 & 32.7 & \textbf{33.9} \\
                         & MRI & \textbf{99.4} & \textbf{95.3} & \textbf{81.0} & 0.6 & 41.7 & \textbf{44.2} \\
\midrule
\multirow[t]{2}{*}{Equally spaced} & CT  & 95.4 & 80.1 & 60.7 & \textbf{0.8} & \textbf{27.0} & 28.2 \\
                                   & MRI & 97.9 & 86.1 & 72.2 & \textbf{0.4} & \textbf{39.6} & 39.7 \\
\midrule
\multirow[t]{2}{*}{Random} & CT  & 88.4 $\pm$ 0.1 & 59.1 $\pm$ 0.3 & 53.9 $\pm$ 0.2 & 3.9 $\pm$ 0.0 & 33.4 $\pm$ 0.1 & 29.5 $\pm$ 0.1 \\
                           & MRI & 93.6 $\pm$ 0.2 & 66.4 $\pm$ 0.7 & 67.8 $\pm$ 0.3 & 2.1 $\pm$ 0.0 & 43.5 $\pm$ 0.1 & 40.5 $\pm$ 0.1 \\
\bottomrule
\end{tabular}
}
\end{table*}

We compare our criterion with two baselines on all the views of the dataset: \emph{equally spaced} sampling, which picks $K$ slices uniformly spaced between the first and the last annotated slice, and \emph{random} sampling, which draws $K$ of these slices uniformly without replacement (20 runs with different seeds). 

Our criterion treats a class as present whenever its mask is non-empty, but queries are generated only for masks of at least 30\,px. We therefore evaluate the selections as used in the released dataset: without changing the selected slices, masks below 30\,px are treated as absent, both in the selection and in the volume statistics (classes, frequencies, maximum areas). 
Although our criterion considers all non-empty masks, applying the threshold afterwards has little effect on it: only 0.4\% (CT) and 4.1\% (MRI) of the selected slices are left without any usable mask.

Metrics follow the three desiderata. For class coverage, we report \emph{coverage} and \emph{rare coverage}, the fraction of classes (all / present in $\leq$10\% of the slices) appearing in at least one selected slice, and the Jensen--Shannon divergence (\emph{JS}, base 2) between the class occurrence frequencies in the selection and in the volume. For size coverage, we report \emph{small coverage}, the fraction of classes selected at least once with an area of at most 25\% of their maximum, a definition independent of the quantiles used by our criterion. For redundancy, we report the mean pairwise Jaccard similarity between the class sets of the selected slices. We also report \emph{informativeness}, the mean fraction of the volume's classes present in a selected slice.

As shown in Tab.~\ref{tab:sampling_eval}, our criterion achieves the highest coverage,
especially on rare classes (+8.1 and +9.2 points over equally spaced sampling for CT and
MRI) and small sections (+4.4 and +8.8), and the most informative slices, with a JS close
to equally spaced sampling and well below random. 
Redundancy is lower than with random sampling (32.7 \vs 33.4 for CT, 41.7 \vs 43.5 for MRI). Equally spaced sampling has the lowest redundancy, since it maximizes the spacing between slices, but its slices contain fewer structures (lower informativeness) and cover fewer classes and sizes.

\FloatBarrier

\section{Rule Context}
\label{sec:rulecontext}

The rules that generate the expressions work on a rule context made of three components: an anatomical lexicon, which supplies the wording of the expressions; a group taxonomy, which defines the sets of structures that can be referred to together; and an orientation map, which relates the anatomical directions to the directions of the displayed image.

\subsection{Anatomical Lexicon}
\label{sec:lexicon}

The lexicon describes each TotalSegmentator~\cite{wasserthal2023totalsegmentator,akinci2025totalsegmentator} class by its names, its abbreviations if any, its side, and an anatomical \emph{type} (organ, gland, bone, muscle, artery, vein, lobe, airway, nerve, cartilage, cardiac, or lesion). Each type is associated with generic nouns, so that a bone can also be called a \q{skeletal structure} or an \q{osseous element}.

To avoid tying queries to a single wording, the generator needs multiple ways to refer to each structure. Every entry of the lexicon must therefore be attested in an open-access resource, so that no name or description is merely plausible but unsupported by established anatomical usage. We draw on the ontologies FMA~5.1.0~\cite{rosse2003fma}, Uberon~\cite{mungall2012uberon}, MeSH~2026~\cite{lipscomb2000mesh}, NCIt~\cite{sioutos2007ncit}, RadLex~4.3~\cite{langlotz2006radlex}, and Wikidata~\cite{vrandecic2014wikidata}; the consumer-health resource MedlinePlus~\cite{miller2000medlineplus}; the OpenStax \emph{Anatomy and Physiology} textbook (2nd ed., CC~BY)~\cite{betts2022anatomy}; and exact-phrase counts in Europe PMC abstracts~\cite{ferguson2021europepmc}. 
The resources play different roles: some attest the names of the structures, others provide information about their associated knowledge and group memberships, as described next.
Lexicon details are released with the code.
Most of the 401 names of the lexicon (277) are exact labels or synonyms in an ontology (\eg, \q{innominate bone}, an Uberon label). A name found in no ontology may be attested by the OpenStax textbook (30 names, \eg, \q{internal organ}) or, failing that, by the literature (79 names, \eg, \q{pancreatic gland}), in which case it must occur in at least 20 Europe PMC abstracts in singular or plural form. The 10 remaining definition-based names paraphrase the definition of a category in a source (\eg, \q{hormone-producing gland}, MeSH), and 5 apply a side template to an already accepted name (\eg, \q{rib on the patient's left}, from \q{rib}).

Besides names, for some classes the lexicon contains \emph{knowledge-based entries}, \ie, phrases that describe the structure by its function, shape, known color, or connections to other structures (\eg, \q{the organ that produces bile}). They are anatomical knowledge rather than properties read from the image, and they are used to generate \cat{KP} queries (Sec.~\ref{sec:ka}). Knowledge-based phrases and group memberships (Sec.~\ref{sec:groups}) are held to a stricter standard than names, since they state anatomical facts rather than labels: each of them requires a verbatim quote from a source. All 260 knowledge-based phrases are quoted, 209 of them from OpenStax and the others from MeSH, Uberon, NCIt, and Wikidata.

Some terms in the queries could be read in more than one way, either because anatomical usage varies or because the TotalSegmentator labels do not match anatomical structures one to one. The lexicon resolves these cases as follows:
\begin{itemize}
\item \textbf{Size} --- The words \q{largest} and \q{smallest} refer to the cross-sectional area in the slice.
\item \textbf{Classes and structures} --- A class does not always correspond to a single anatomical structure. CT labels only the lung lobes, so \q{the left lung} denotes the union of the left lobes. Conversely, some classes cover several structures: the \emph{small bowel} comprises jejunum and ileum, the \emph{portal and splenic vein} form a single class, and \emph{vertebrae} denotes the whole spine in MRI. Finally, the class \emph{hip} denotes the hip bone, not the joint or the region.
\end{itemize}

\begin{figure*}
\centering
\includegraphics[width=\textwidth]{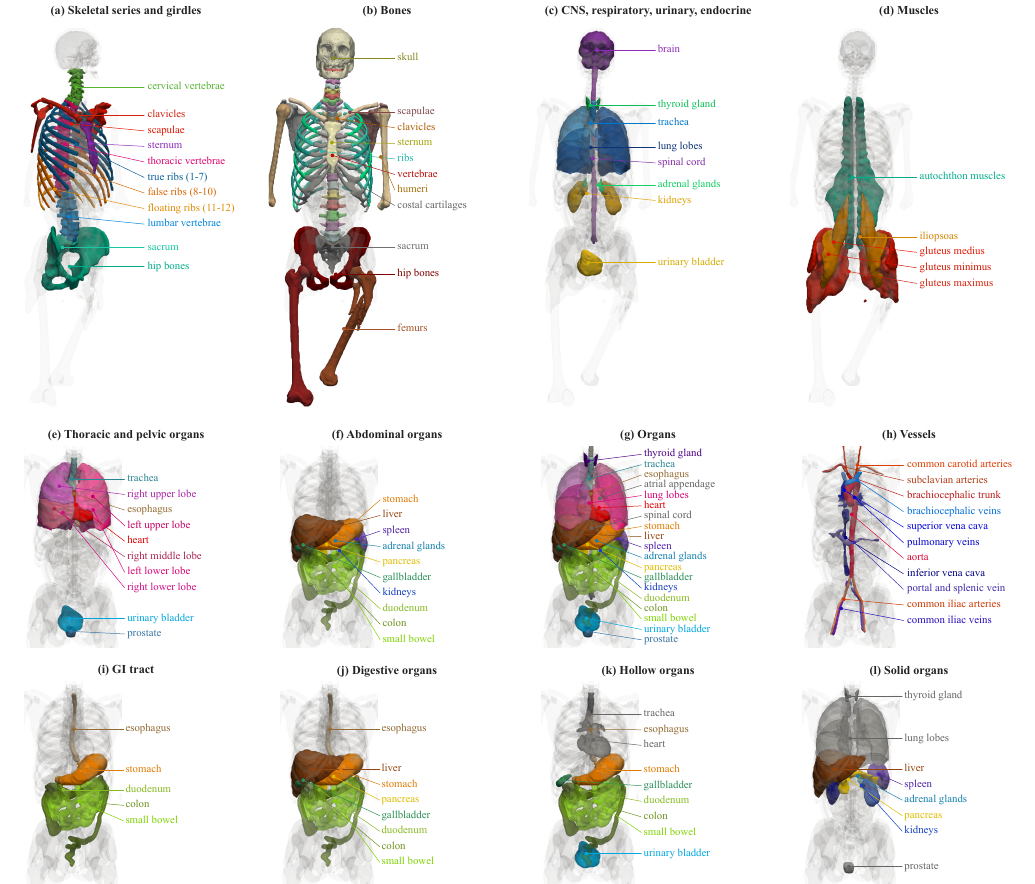}
\caption{\textbf{Groups of the gRefMED taxonomy}, rendered from the ground-truth masks of a whole-body CT scan of TotalSegmentator. Panels (a), (c), and (d) are colored by group, all other panels use the colors of the ground-truth masks, and gray structures are contested classes, whose membership in the group is debatable. (a)~Vertebral series (cervical, thoracic, lumbar), rib series (true, false, and floating ribs, the latter also being false ribs), the sternum, which with the ribs forms the thoracic cage, the shoulder girdle (clavicles, scapulae), and the pelvic bone (hip bones, sacrum). (b)~The \emph{bone} group, labeled by family; the costal cartilages are contested. (c)~The central nervous system, respiratory, urinary, and endocrine groups. (d)~Muscles: the glutei form the \emph{gluteal} group, the glutei and the iliopsoas the \emph{hip muscle} group, and all of them, with the autochthon, belong to the open \emph{muscle} group. (e)~Thoracic and pelvic organs and (f)~abdominal organs. (g)~The open \emph{organ} group, with the spinal cord, the left atrial appendage, and the kidney cysts contested. (h)~Arteries and veins of the open \emph{vessel} group. (i)~The GI tract and (j)~the digestive organs, which add the liver, gallbladder, and pancreas to the GI tract. (k)~The open \emph{hollow organ} group, with the heart and trachea contested, and (l)~the \emph{solid organ} group, with the lung lobes, prostate, and thyroid contested.}
\label{fig:groups}
\end{figure*}

\subsection{Group Taxonomy}
\label{sec:groups}

Classes are further organized into \emph{groups}, which allow queries about several structures at once (\q{all the bones}) or comparisons between them (\q{the largest bone}). 
In such comparisons, the visible members of the group form the \emph{comparison set}, the structures among which the target is chosen (Sec.~\ref{sec:comparison}).
A group collects the classes that share an anatomical type (\eg, \emph{bone}), the body system they belong to (\eg, \emph{digestive}), or their body region (\eg, \emph{abdominal}), as well as the two sides of a paired structure (\eg, \emph{kidneys}). A group is kept for a modality only if at least two of its classes are labeled in it, since a group with a single member would merely duplicate its name; this yields 58 groups in CT and 39 in MRI (Fig.~\ref{fig:groups}).

Not every group can be used in every query. Groups are defined on the TotalSegmentator labels, which do not always represent them faithfully, and a query about a group must be verifiable against the masks; three cases therefore restrict how groups are used:
\begin{itemize}
\item \textbf{Open groups} --- A group is open when the label set does not cover all its real members, so that some members visible in a slice may be unlabeled. Not every muscle of the body is labeled, for instance, so the masks cannot tell which muscles are visible: the ground truth of \q{all the visible muscles} would be incomplete, \q{any muscle} could select a structure without a mask, and a no-target query could be wrong because an unlabeled muscle might be visible. Open groups therefore never produce \cat{G}, \cat{AP}, or \cat{NTQ} queries. They can still serve as comparison sets in \cat{SP}, \cat{SAR}, and \cat{SIA}, since, as throughout gRefMED, comparisons are made among the annotated structures of the slice.
\item \textbf{Contested classes} --- A class is contested for a group when its membership is debatable, as for the costal cartilages with respect to \emph{bone} or the heart with respect to \emph{muscle}. Rather than choosing one interpretation, the generator does not use the group in any slice where one of its contested classes is visible, so that the contested class is never counted, either as a member or as a non-member, in the target set or in the comparison set. For instance, \q{all the bones} is never asked on a slice showing costal cartilages, and the group is used normally on the other slices. This applies to \cat{G}, \cat{AP}, \cat{SP}, \cat{SAR}, \cat{SIA}, and \cat{NTQ} queries.
\item \textbf{Part members} --- Some classes put several structures in a single mask or are parts of a larger structure: the lung lobes, the intervertebral discs, the costal cartilages, the portal and splenic vein, and the vertebrae in MRI (which CT labels one by one). When a group is named as an organ, they make it unclear whether a single part counts as a member (\eg, whether one lobe answers \q{an organ}). 
Groups named as organs therefore exclude them from their comparison sets (Sec.~\ref{sec:comparison}) and are not used in \cat{AP} when they contain them (Sec.~\ref{sec:AP}); other groups use them normally.
\cat{G} is unaffected, since the union of all visible parts is a correct answer in any case.
\end{itemize}

Two further conventions fix memberships that anatomical usage leaves open:
\begin{itemize}
\item \textbf{Rib series} --- Ribs 1--7 are \q{true ribs} and ribs 8--12 \q{false ribs}; ribs 11 and 12, which are also false ribs, are \q{floating ribs}. True ribs attach to the sternum directly through their own costal cartilage, whereas false ribs do not: ribs 8--10 attach through the cartilage of the rib above, and ribs 11 and 12 do not attach anteriorly at all.
\item \textbf{Excluded memberships} --- Some memberships are excluded deliberately: the urinary bladder is not an abdominal organ, the pancreas is not an endocrine gland, the lungs are not solid organs, the heart is neither a hollow organ nor a muscle, and the sacrum is not a vertebra.
\end{itemize}

\subsection{Orientation Map}
\label{sec:orientation}

\begin{figure*}[t]
\centering
\includegraphics[width=\linewidth]{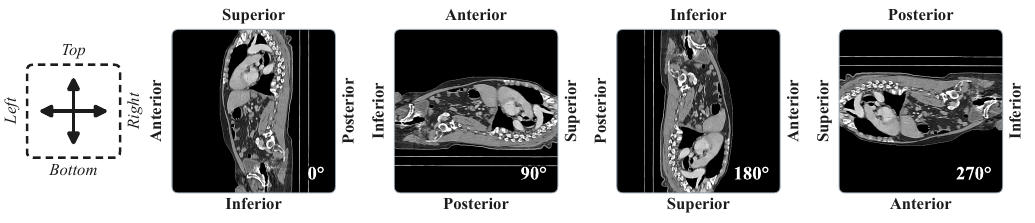}
\caption{\textbf{Orientation map of the sagittal view}. The compass on the left gives the image directions (top, bottom, left, right), which are the same for every image. The same slice is shown at the four clockwise rotations (0\textdegree, 90\textdegree, 180\textdegree, and 270\textdegree, reported at the bottom right of each image); the labels around each image give the anatomical direction that points to each side of it. Queries in the anatomical frame follow these labels, which rotate with the image; \cat{SIA} queries follow the compass.}
\label{fig:orientation}
\end{figure*}

Anatomical directions (\emph{anterior}, \emph{posterior}, \emph{superior}, \emph{inferior}, \emph{left}, \emph{right}) are defined on the patient, whereas image directions (\emph{top}, \emph{bottom}, \emph{left}, \emph{right}) are defined on the displayed slice. The orientation map is a fixed table that links the two: for every view (axial, coronal, sagittal) and every rotation (0\textdegree, 90\textdegree, 180\textdegree, 270\textdegree, clockwise), it gives the in-plane anatomical direction that points to each side of the image. 
At 0\textdegree, the views follow the radiological convention: in axial slices the anterior direction points to the top of the image and the patient's left to its right; in coronal slices the superior direction points to the top and the patient's left again to the right; in sagittal slices the superior direction points to the top and the anterior direction
to the left (Fig.~\ref{fig:orientation}). 
Rotations turn these directions with the image: in an axial slice at 90\textdegree, for instance, the anterior direction points to the right of the image.
Only the two in-plane axes of a view are available: left--right and anterior--posterior in axial slices, left--right and superior--inferior in coronal slices, and anterior--posterior and superior--inferior in sagittal slices. Directions orthogonal to the plane (\eg, superior--inferior in an axial slice) are never used. 
Since the map rotates with the image, it gives the anatomical frame under any rotation, whereas the image directions are used directly by \cat{SIA}. The words \q{left} and \q{right} therefore always denote the patient's side, even when the image is rotated, while image-frame words, such as \q{left half of the image} or \q{top-left corner}, occur only in \cat{SIA} queries.

\section{Shared Generation Machinery}
\label{sec:shared}

As outlined in Sec.~\ref{dataset_creation} of the main paper, queries are not directly formulated, but are instead generated from an intermediate representation called a candidate. This section provides a detailed description of the candidate format, explaining how candidates are constructed and how they are subsequently converted into natural-language queries.

\subsection{Candidates}
\label{sec:candidates}

As illustrated in Fig.~\ref{fig:mgres_pipe}B of the main paper, a candidate can be expressed as a tuple made of six fields:

\[
\langle\,\texttt{c},\ \texttt{t},\ \texttt{m},\ \texttt{g},\ \texttt{r},\ \texttt{st}\,\rangle
.\]
\begin{itemize}
\item \textbf{Category} (\texttt{c}). One of the eight MedGRES categories, which selects the rule that generated the candidate.
\item \textbf{Target set} (\texttt{t}). The structures that form the correct answer, \ie, the set $R(x, e)$ defined in the main paper: a single structure in \cat{DN}, \cat{KP}, \cat{SP}, \cat{SAR}, and \cat{SIA}, all the visible members of a group in \cat{G}, the alternative instances in \cat{AP}, and the empty set in \cat{NTQ}.
\item \textbf{Mode} (\texttt{m}). How the target set is used: \emph{all} when every structure must be segmented, \emph{any} when one of them suffices (\cat{AP}), and \emph{none} when the answer is empty (\cat{NTQ}).
\item \textbf{Group} (\texttt{g}). The group of the target, when the query refers to one: the group requested in \cat{G} and \cat{AP}, and the group through which the target is described in \cat{SP}, \cat{SAR}, and \cat{SIA}, and, in an \cat{NTQ}, the group of the category whose phrasing it borrows. 
\item \textbf{Reference} (\texttt{r}). The reference structure that the target is related to; only \cat{SAR} candidates have one.
\item \textbf{Sub-type} (\texttt{st}). The property of an \cat{SP} candidate (position or size), the relation of a \cat{SAR} candidate (\eg, direction or adjacency), and the image position of a \cat{SIA} candidate (\eg, a half or a corner), together with the anatomical direction or the image position that it requires. For an \cat{NTQ}, the category whose phrasing it borrows.
\end{itemize}

Elements that a category does not need are left empty; Sec.~\ref{sec:categories} specifies, for each category, which elements are filled and what they contain.
A candidate is valid on the rotations in which its expression holds. A candidate expressed in the anatomical frame is valid on all four rotations, since rotating the image does not change the anatomy, whereas a candidate expressed in the image frame (\cat{SIA} and image-frame \cat{NTQ}) belongs to a single rotation.
For example, the \cat{SAR} query \q{Which muscle lies directly forward of the left femur?} of the same figure comes from the candidate

\[
\langle\,\cat{SAR},\ \{\text{left iliopsoas}\},\ \textit{all},\
\textit{muscle},\ \text{left femur},\ \textit{anterior}\,\rangle
\]

which is valid on all four rotations.

\begin{figure*}[t]
\centering
\includegraphics[width=\linewidth]{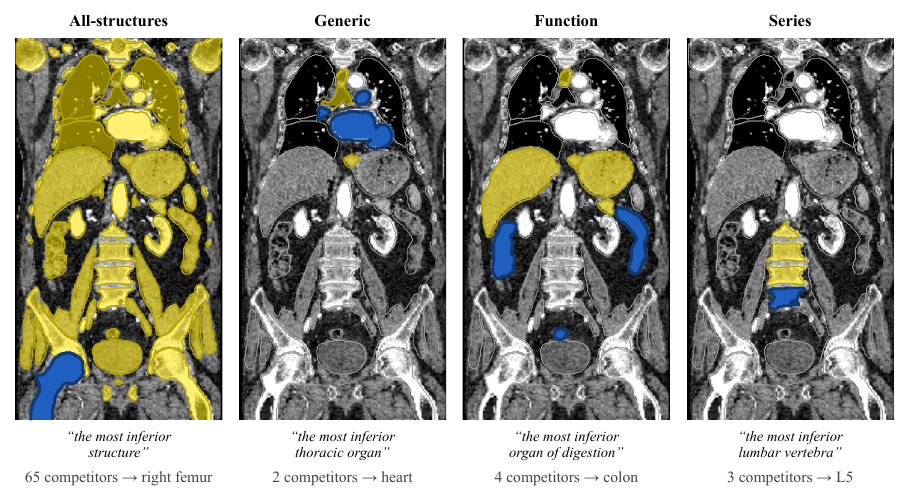}
\caption{\textbf{Noun levels and comparison sets.} The same coronal CT slice queried with the same slice-based property (``the most inferior \ldots'') at the four noun levels. The noun level determines the comparison set, \ie, the visible structures that compete to become the target: the target is shown in blue and the other members of the comparison set in yellow, while structures outside the comparison set are left uncolored. Changing the noun changes the comparison set, and therefore the target: from 65 competitors at the all-structures level to only 2 for ``thoracic organ'', where the lung lobes, being parts of a larger organ, do not compete. The target moves accordingly from the right femur to the heart, the colon, and L5.}
\label{fig:nounlevels}
\end{figure*}

\subsection{Comparison Sets and Noun Levels}
\label{sec:comparison}

In \cat{SP}, \cat{SAR}, and \cat{SIA} the target is never named, since recognizing the name would make the property or the relation superfluous; it is instead described as a member of a group, as in \q{the largest bone}. Although closely related, the group and the comparison set play different roles in the generation. 
The group is an entry of the taxonomy (Sec.~\ref{sec:groups}), defined once on the TotalSegmentator classes and independent of any particular slice, whereas the comparison set is its instance on a given slice, namely the members of the group that are visible in it, excluding the reference in \cat{SAR}.
The group noun is drawn at one of four \emph{noun levels} of generality, and the more general the noun, the more structures compete with the target. Since the level determines the comparison set, it also determines the answer: in Fig.~\ref{fig:nounlevels}, the same property selects a different target at each level of the same slice. 

\begin{itemize} \item \textbf{All-structures.} The target is simply \q{the structure} or \q{the anatomical element}, and it must stand out against every structure in the slice except lesion classes, such as kidney cysts.
\item \textbf{Generic.} The competition is restricted to a single group, named by the anatomical type, the body system, or the body region of its members, as in \q{the bone} or \q{the abdominal organ}. 
\item \textbf{Function.} The competition is restricted to a single group, named by the function of its members, as in \q{the organ of digestion} or \q{the breathing structure}. \item \textbf{Series.} Available only in CT, this level narrows the comparison set further by exploiting structures that anatomy numbers in sequence and divides into named subsets: cervical, thoracic, and lumbar vertebrae; true, false, and floating ribs; and the lung lobes. A query about a lumbar vertebra, for instance, compares the target only with the lumbar vertebrae visible in the slice (Fig.~\ref{fig:nounlevels}, right). MRI has no series level, since it does not label vertebrae, ribs, or lobes individually. Because a rib may cross the slice more than once and appear as separate pieces, series nouns are used only for targets that form a single connected component. 
\end{itemize}

Part members (Sec.~\ref{sec:groups}), such as the lung lobes, are excluded from the comparison set only when the group is named as an organ (\eg, \q{the thoracic organ});
they compete at the all-structures level, in the respiratory groups, and within their own series.  The members of the comparison set compete to become the target: the rule tests the property or the relation on each of them and selects the only one that satisfies it. The candidate is created only at this point, and it keeps the group as its element \texttt{g} (Sec.~\ref{sec:candidates}), since the group is what the query expresses, while the comparison set has already served its purpose.

\subsection{Query Realization}
\label{sec:realization}

Since the queries of gRefMED are generated by rules, a model could learn to exploit recurrent patterns of the text instead of reading the image. To reduce this risk, the realization of each candidate is designed to make the queries as varied as possible, at every level at which a sentence can vary: the words that compose it, its syntactic structure, and its surface form.

At the lexical level, every choice in a query, such as the verb that asks for a segmentation, the name of a structure, or the noun of a group, is drawn from a list of alternatives attested in the lexicon (Sec.~\ref{sec:lexicon}), so that the same candidate can be expressed with different words each time it is realized. At the syntactic level, the phrase that refers to the target is embedded in one of twelve sentence forms (Tab.~\ref{tab:forms}), ranging from imperatives and questions to passive, cleft, and fronted constructions. At the surface level, some queries receive a suffix such as \q{in this slice}, and some are written entirely in lowercase.

Variability is constrained so that every sentence remains natural and unique on its image.
A sentence is redrawn, \ie, generated again with different choices, when it repeats a word or states the side twice (as in \q{the left kidney on the patient's left}).
A sentence identical to another query on the same image is also redrawn, so that no sentence has two different answers on one image, and dropped if no distinct sentence can be obtained.

To test whether models generalize beyond the wording seen during training, a small fraction of the options in every list is held out from the training queries and may appear in the test queries. These options are selected by a hash of their text, so that the choice is deterministic and reproducible, and the default option of a list is never held out, so that every concept can still be expressed during training. As a result, 31\% of the test queries contain at least one held-out option.

The resulting queries are highly diverse, as shown by the number of distinct queries and the size of the vocabulary in Tab.~\ref{tab:stats}. Moreover, adapted models do not rely on specific wordings: held-out options lower their gIoU by only 1.4--2.7 points overall (Tab.~\ref{tab:supp_heldout}), and across the twelve sentence forms of Tab.~\ref{tab:forms} their gIoU varies by at most 1.5 points.
\begin{table*}[t!]
\centering\small
\begin{minipage}[t]{0.45\textwidth}
\centering
\caption{\textbf{The twelve sentence forms in which a query is realized} (Sec.~\ref{sec:realization}), with their sampling probabilities. Examples are abbreviated; ``\ldots'' stands for the phrase that refers to the target.}
\label{tab:forms}
\begin{tabularx}{\linewidth}{@{}Xr@{}}
\toprule
\textbf{Form} & \textbf{\%} \\
\midrule
Imperative (\q{Segment \ldots}) & 30\% \\
Question (\q{Where is \ldots?}) & 14\% \\
Bare noun phrase (\q{The artery inferior to \ldots}) & 14\% \\
Polite request (\q{Could you \ldots, please?}) & 10\% \\
Coordinated verbs (\q{Find and segment \ldots}) & 7\% \\
Passive (\q{\ldots should be segmented}) & 6\% \\
\q{I need \ldots} & 5\% \\
\midrule
Topicalized (\q{\ldots{} -- find it}) & 2--3\% \\
Embedded question (\q{Show me where \ldots{} is}) & 2--3\% \\
\q{Among \ldots} (\q{The one \ldots{} among the \ldots}) & 2--3\% \\
Cleft (\q{It is \ldots{} that should be segmented}) & 2--3\% \\
Fronted (\q{In this slice, segment \ldots}) & 2--3\% \\
\bottomrule
\end{tabularx}
\end{minipage}\hfill
\begin{minipage}[t]{0.52\textwidth}
\centering
\setlength{\tabcolsep}{3pt}
\renewcommand{\arraystretch}{1.15}
\caption{\textbf{gIoU difference (points) between test queries with and without held-out wording}, after in-domain adaptation. Held-out wording is a lexical option excluded from the training queries (Sec.~\ref{sec:realization}); negative values mean that queries containing it are harder. Held-out: share of the test queries of the category that contain it.}
\label{tab:supp_heldout}
\adjustbox{max width=\linewidth}{
\begin{tabular}{@{}l c *{6}{c}@{}}
\toprule
& \shortstack{Held-\\out} & \shortstack{Biomed-\\Parse} & \shortstack{Medical\\SAM3} & \shortstack{Uni-\\Biomed} & ReLA & DeRIS & SAM3 \\
\midrule
\cat{DN} & \textit{21\%} & $+0.6$ & $+0.2$ & $+0.8$ & $+2.6$ & $+1.0$ & $-0.2$ \\
\cat{KP} & \textit{21\%} & $-2.9$ & $-2.4$ & $-2.7$ & $-0.3$ & $-2.0$ & $-2.8$ \\
\cat{SP} & \textit{38\%} & $-0.1$ & $-0.3$ & $-0.1$ & $-0.1$ & $-0.5$ & $-0.5$ \\
\cat{G} & \textit{29\%} & $+0.2$ & $+0.4$ & $+1.5$ & $+2.1$ & $+0.9$ & $+1.6$ \\
\cat{AP} & \textit{29\%} & $+0.7$ & $-1.3$ & $+1.8$ & $+1.9$ & $+1.0$ & $+1.9$ \\
\cat{SAR} & \textit{57\%} & $-3.6$ & $-3.9$ & $-2.1$ & $-3.4$ & $-1.9$ & $-4.2$ \\
\cat{SIA} & \textit{26\%} & $+0.2$ & $+0.0$ & $+0.8$ & $+0.6$ & $+0.2$ & $+0.2$ \\
\cat{NTQ} & \textit{27\%} & $+0.7$ & $+0.3$ & $+2.4$ & $+0.4$ & $+1.1$ & $+0.8$ \\
\midrule
\textbf{All} & \textit{31\%} & $-1.8$ & $-2.6$ & $-1.4$ & $-2.6$ & $-1.4$ & $-2.7$ \\
\bottomrule
\end{tabular}

}
\end{minipage}
\end{table*}
 
\section{Category Rules and Query Phrasing}
\label{sec:categories}

\begin{table*}[p]
\centering\footnotesize
\caption{\textbf{Example queries for each category}, reproduced verbatim, including casing and punctuation. Sub-type: the property of \cat{SP}, the relation of \cat{SAR}, the image position of \cat{SIA}, and the borrowed phrasing of \cat{NTQ}. Modality and, where relevant, noun level (Sec.~\ref{sec:comparison}) are given in parentheses. Ground truth: the target structure(s); $\emptyset$: no target, with the reason in parentheses.}
\label{tab:examples}
\setlength{\tabcolsep}{4pt}
\adjustbox{width=\textwidth}{%
\begin{tabularx}{1.15\textwidth}{@{}ll>{\raggedright\arraybackslash}X>{\raggedright\arraybackslash}p{3.2cm}@{}}
\toprule
\textbf{Category} & \textbf{Sub-type} & \textbf{Query} & \textbf{Ground truth} \\
\midrule
\cat{DN}
 & -- & \q{Can you find the lung on the patient's left?} (CT) & left lower lobe (only left lobe present) \\
 & -- & \q{Indicate the humerus of the left side, please.} (MRI) & left humerus \\
\midrule
\cat{KP}
 & -- & \q{Could you annotate the left rib bearing the scalene tubercle?} (CT) & left rib 1 \\
 & -- & \q{Delineate the gland on the patient's right in charge of stress hormone production in this slice} (MRI) & right adrenal gland \\
\midrule
\cat{SP}
 & position & \q{Separate out the right lung lobe that is more superior.} (CT, series) & right middle lobe \\
 & size & \q{Locate and outline the largest skeletal element here} (CT) & sacrum \\
 & size & \q{The organ of the digestive process which is least extensive of all on this scan} (MRI, function) & esophagus \\
\midrule
\cat{SAR}
 & direction & \q{The artery lying inferior to the 3rd lumbar vertebra} (CT) & right common iliac artery \\
 & direction & \q{Contour the one lying caudally to rib 6 on the same side among the left lung lobes.} (CT) & left lower lobe \\
 & adjacent & \q{please map out the structure directly cranially to the vertebra L4.} (CT, all-structures) & L3 \\
 & closest & \q{The hollow organ nearest the liver - find it, please.} (MRI) & stomach \\
 & between & \q{find the structure situated between the left upper pulmonary lobe and the thyroid.} (CT, all-structures) & left brachiocephalic vein \\
 & containment & \q{identify and contour the bone surrounding the brain.} (CT) & skull \\
\midrule
\cat{SIA}
 & half & \q{Which shoulder girdle bone is in the image's upper half?} (MRI) & left scapula \\
 & quadrant & \q{The abdominal organ in the lower left of the image} (CT) & liver \\
 & third & \q{Mark the bone of the thoracic cage in the left third of the image.} (CT) & left rib 4 \\
 & middle & \q{Paint the organ of the digestive process nearest the middle of the image} (MRI, function) & esophagus \\
 & corner & \q{The structure nearest the image's top-left corner here: select it.} (MRI, all-structures) & left femur \\
 & edge & \q{Pick out the false rib nearest the top edge of the image in this slice.} (CT, series) & left rib 8 \\
\midrule
\cat{G}
 & -- & \q{Would you mind segmenting all lobes of the left lung?} (CT) & left upper and lower lobes \\
 & -- & \q{Draw a contour around every visible iliopsoas muscle, please.} (MRI) & left and right iliopsoas \\
\midrule
\cat{AP}
 & -- & \q{Please map out one of the thigh bones you can see.} (CT) & left or right femur \\
 & -- & \q{show me where one of the visible gluteal muscles is.} (MRI) & any visible gluteus maximus or medius \\
\midrule
\cat{NTQ}
 & name & \q{Highlight the kidney parenchyma.} (MRI) & $\emptyset$ (no kidney) \\
 & name with side & \q{Can you capture the right femur?} (MRI) & $\emptyset$ (only left femur) \\
 & knowledge & \q{Would you segment the S-shaped bone linking the sternum to the left shoulder on this scan?} (CT) & $\emptyset$ (no left clavicle) \\
 & any member & \q{Where can any one kidney be seen?} (CT) & $\emptyset$ (no kidney) \\
 & all members & \q{Where is every bone of the rib cage located?} (CT) & $\emptyset$ (no rib or sternum) \\
 & anatomical relation & \q{have the kidney dorsal to the right paraspinal muscle shaded.} (MRI) & $\emptyset$ \\
 & image position & \q{capture the humerus in the lower right of the image} (CT) & $\emptyset$ \\
\bottomrule
\end{tabularx}%
}
\end{table*}

Each category is defined by a rule that decides which candidates can be generated on a slice and fills their elements (Sec.~\ref{sec:candidates}), and by the way these candidates are phrased as queries, within the realization mechanism shared by all categories (Sec.~\ref{sec:realization}). For each category, this section therefore describes both: the rule that generates the candidates and the phrasing choices that are specific to the category. Every rule follows the same logic: a geometric or lexical condition must single out the target, and geometric conditions must do so by a margin, so that borderline cases in which a human reader would also hesitate are discarded. Tab.~\ref{tab:examples} reports generated examples for every category.

The geometric conditions of the rules compare structures with each other many times per slice, so each structure $s$ is represented compactly by its centroid $c_s$, the convex hull $H_s$ of its mask, and a fixed set of 160 points sampled inside the mask and 600 on its boundary. The boundary points are used to measure distances: $d(a, b)$ is the minimum distance between the boundary points of $a$ and those of $b$. The interior points are used to measure directions (see the \cat{SAR} rules in this section). All distances are normalized by the longer side of the image, so that the same thresholds apply to CT and MRI slices of different sizes; the distance thresholds given in the rules below are expressed in these normalized units.

\subsection{Direct Name (\cat{DN})}

\cat{DN} queries test whether a model recognizes a structure from its name, including synonyms and abbreviations.

\noindent\textbf{Rule.} Every eligible structure yields a \cat{DN} candidate whose target set is that structure. In CT, where TotalSegmentator labels only the lung lobes, two composite targets are added: \q{the left lung} and \q{the right lung} denote the union of the lobes of that side present in the slice, provided that all of them are eligible.
 
\noindent\textbf{Phrasing.} When the class has an abbreviation, the structure is sometimes named by it (\eg, \q{LUL} for the left upper lobe, \q{IVC} for the inferior vena cava, or a vertebral level such as \q{T11} for the eleventh thoracic vertebra); otherwise a name is drawn from the lexicon (Sec.~\ref{sec:lexicon}), with the preferred name drawn more often than the alternatives. For a paired structure, the side is always stated when the contralateral structure is also visible, so that the name is never ambiguous, and is otherwise stated or omitted at random. Sided names follow four patterns (\q{left kidney}, \q{left-sided kidney}, \q{kidney on the patient's left}, \q{kidney of the left side}), and may be preceded by \q{the patient's}.

\subsection{Knowledge-Based Property (\cat{KP})}
\label{sec:ka}
\cat{KP} queries test whether a model can identify a structure from what is known about it a priori, without being told its name.
 
\noindent\textbf{Rule.} Every eligible structure whose class has at least one knowledge-based entry yields a \cat{KP} candidate whose target set is that structure. Vertebrae and ribs are hard to tell apart from their function or shape alone, so only the distinctive ones have entries: C1, C2, C7, T1, T12, L1, L5, and ribs 1 and 12. Since every knowledge-based entry is quoted from a source that attributes it to that class, it is assumed to be specific to it, and the generator does not check whether another visible structure could match the same description.
 
\noindent\textbf{Phrasing.} The query describes the structure only through what it does, what it looks like, or what it connects to, using one of three entry types: a verb phrase attached to a type noun (\q{the organ that produces bile}), a role introduced by expressions such as \q{responsible for} or \q{whose main job is} (\q{the blood vessel whose main job is supplying the right upper limb}), or a full description used verbatim (\q{the bean-shaped organ of the patient's left that produces urine}). For a sided structure, the side is added to the noun whenever the phrase does not already contain it.

\subsection{Slice-Based Property (\cat{SP})}

\cat{SP} queries test whether a model can identify a structure from a property that can only be read from the slice at hand.
 
\noindent\textbf{Rule.} An \cat{SP} query asks for the member of a group that stands out by position or by size, and its target set is that single member. The comparison set must contain at least two visible members and no contested classes (Sec.~\ref{sec:groups}), while part members are excluded from it only when the group is named as an organ (Sec.~\ref{sec:comparison}). Pair groups such as \emph{kidneys} are excluded, as are comparison sets that consist only of the two sides of one structure: for position, the question would reduce to naming a side, and for size, asking for the larger of the two sides of one structure (\eg, \q{the larger kidney}) was judged unnatural.
 
For position, each of the four in-plane anatomical directions is tested: left, right, anterior, and posterior in axial slices; left, right, superior, and inferior in coronal slices; and anterior, posterior, superior, and inferior in sagittal slices. The winner is the member whose centroid lies furthest along the direction. Since the centroid alone may disagree with the shape, as when another member has a part protruding further, two margins are required: the winner's centroid must lead the closest competitor by at least 0.04, and its extreme point must lie at least 0.01 beyond the extreme point of every other member. Left and right are not used for groups lying on one side of the body, and are rejected when the winner is the only member on that side, because the side word alone would then identify it.
 
For size, \q{largest} requires the largest member to have at least 1.3 times the area of the second, and \q{smallest} requires the second-smallest to have at least 1.3 times the area of the smallest. Size is not asked within the vertebra, rib, and lobe series.
 
\noindent\textbf{Phrasing.} The target is referred to through the group of its comparison set, drawn at one of the noun levels (Sec.~\ref{sec:comparison}). With two members the phrasing is comparative (\q{the more anterior vein}, \q{the larger of the two}); with more members it is superlative (\q{the most caudal bone}, \q{the structure with the largest cross-section}).

\subsection{Spatial Anatomical Relation (\cat{SAR})}
\begin{figure*}[t]
\centering
\includegraphics[width=\textwidth]{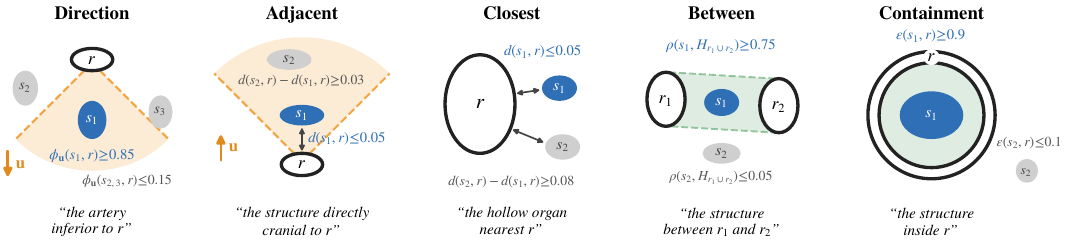}
\caption{\textbf{Geometric tests of the five \cat{SAR} relations}. Members of the comparison set are denoted $s_i$: the target $s_1$ is shown in blue and the other members in gray, while outlined shapes are the references $r$ ($r_1$ and $r_2$ for between). Criteria satisfied by the target are written in blue and criteria failed by the other members in gray, in terms of the cone fraction $\phi_{\mathbf{u}}$, the distance $d$, the inside fraction $\rho$, and the enclosure fraction $\varepsilon$. The orange wedge is the $90^\circ$ cone around the anatomical direction $\mathbf{u}$, the dashed green region in the between panel is the convex hull $H_{r_1\cup r_2}$ of the two references, and the green region in the containment panel is the area enclosed by the boundary of $r$. All distances are normalized by the longer side of the image.}
\label{fig:sar}
\end{figure*}

\cat{SAR} queries test whether a model can locate a structure with respect to other structures, in the anatomical frame.

\noindent\textbf{Rule.} A \cat{SAR} query identifies the target through its relation to one or two reference structures, and its target set is the single target. The comparison set is defined as for \cat{SP}, with the reference removed. The reference must be eligible, not a lesion, and a single connected component. Except at the all-structures level, it must also be of a different anatomical type from the group members: in a query such as \q{the rib below the 5th rib}, the numbering alone would reveal the answer.

Five relations are generated, each with its own geometric test: 
they are the \cat{SAR} sub-types direction, adjacent, closest, between, and containment, as in Fig.~\ref{fig:grounding} of the main paper. 
In the tests below, $s_1$ denotes the target and $s_i$ any other member of the comparison set, as in Fig.~\ref{fig:sar}. The directional relations, direction and adjacent, rely on a \emph{cone fraction}: for a structure $s$, a reference $r$, and an anatomical direction $\mathbf{u}$, $\phi_{\mathbf{u}}(s,r)$ is the fraction of all pairs of interior points, one from $s$ and one from $r$, whose displacement falls within a $90^\circ$ cone around $\mathbf{u}$. A value close to 1 means that $s$ lies almost entirely on the side $\mathbf{u}$ of $r$. Proximity is measured by the distance $d(s,r)$ defined at the beginning of this section. Between and containment rely instead on two measures of inclusion, both computed on the interior points of $s$. The \emph{inside fraction} $\rho(s,X)$ is the fraction of these points that lie in a region $X$, such as a convex hull. The \emph{enclosure fraction} $\varepsilon(s,r)$ is the fraction of them that are enclosed by the boundary of $r$, \ie, around which the boundary points of $r$ leave no angular gap wider than $45^\circ$.
\begin{itemize}
\item \textbf{Direction} (\q{the artery inferior to L3}) --- Exactly one member, the target, reaches $\phi_{\mathbf{u}}(s_1,r)\geq0.85$, while every other member $s_{i}$ has $\phi_{\mathbf{u}}(s_i,r)\leq0.15$. In addition, $d(s_1,r)\leq0.1$, and neither shape lies more than 30\% inside the convex hull of the other, \ie, $\rho(s_1,H_r)\leq0.3$ and $\rho(r,H_{s_1})\leq0.3$, so that the relation is not confused with containment.
\item \textbf{Adjacent} (\q{the structure directly cranial to L4}) --- Among the members with $\phi_{\mathbf{u}}(s_i,r)\geq0.85$, the one nearest to the reference is the target. It must satisfy $d(s_1,r)\leq0.05$, and every other member that lies at least partly in that direction, \ie, with $\phi_{\mathbf{u}}(s_i,r)\geq0.5$, must satisfy $d(s_i,r)-d(s_1,r)\geq0.03$.
\item \textbf{Closest} (\q{the hollow organ nearest the liver}) --- The nearest member, the target, satisfies $d(s_1,r)\leq0.05$, the second-nearest $s_2$ satisfies $d(s_2,r)-d(s_1,r)\geq0.08$, and there is no containment between the shapes.
\item \textbf{Between} (\q{the structure between the left upper lobe and the thyroid}) --- The target must lie in the gap between two references $r_1$ and $r_2$. The two reference centroids are 0.12--0.45 apart, as a fraction of the longer image side. The target satisfies $\rho(s_1,H_{r_1\cup r_2})\geq0.75$, where $H_{r_1\cup r_2}$ is the convex hull of the two reference masks, and every other member $\rho(s_i,H_{r_1\cup r_2})\leq0.05$. The target centroid projects onto the segment joining the reference centroids at 10--90\% of its length, at a distance of at most half that length, and the target lies close to both references, with $d(s_1,r_1)\leq0.08$ and $d(s_1,r_2)\leq0.08$.
\item \textbf{Containment} (\q{the bone surrounding the brain}, \q{the structure inside X}) --- The target satisfies $\varepsilon(s_1,r)\geq0.9$, and every other member $\varepsilon(s_i,r)\leq0.1$.
\end{itemize}

Left and right always denote the patient's side. They are not used when the group lies on one side of the body or when the reference already lies on the side being named. Although the five relations are treated equally in the selection of the queries (Sec.~\ref{sec:balancing}), they are not equally feasible. At the all-structures level the comparison set contains every structure in the slice, between 20 and 80 in CT, so a direction or closest relation rarely leaves a single winner, whereas an adjacent relation only has to beat the rivals lying inside the cone. As a result, adjacent relations are the most frequent \cat{SAR} sub-type (Sec.~\ref{sec:stats}).

\noindent\textbf{Phrasing.} Adjacent queries add \q{directly}, \q{immediately}, or \q{just} to the direction word. When the side word would be repeated, the reference is rephrased ipsilaterally (\q{the 6th rib on the same side}).

\begin{figure*}[t]
\centering
\includegraphics[width=\textwidth]{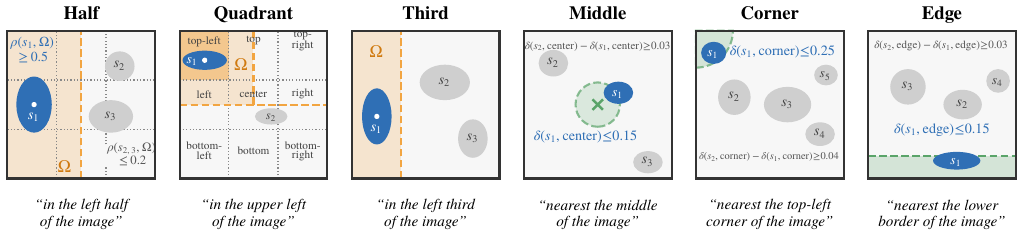}
\caption{\textbf{Image positions used by \cat{SIA} queries}, with the same notation as Fig.~\ref{fig:sar}. Halves, quadrants, and thirds are regions $\Omega$ of the image (orange): the target must satisfy $\rho(s_1,\Omega)\geq0.5$, and every other member $\rho(s_i,\Omega)\leq0.2$. The target centroid (white dot) must also fall in the matching cell of a $3\times3$ grid for halves and quadrants (dark orange in the quadrant panel, where each cell is labeled with the position it corresponds to), and in the band for thirds. Middle, corner, and edge (green) are defined by proximity: the position distance $\delta$ of the target from the center, a corner, or an edge of the image must not exceed the given threshold, and the closest competitor $s_2$ must be farther by at least the margin shown in gray.}
\label{fig:sia}
\end{figure*}

\subsection{Spatial Image Absolute (\cat{SIA})}

\cat{SIA} queries test whether a model can locate a structure by its position in the displayed image rather than in the anatomy (Fig.~\ref{fig:sia}).

\noindent\textbf{Rule.} Since rotating the image changes which structure lies at a given position, \cat{SIA} candidates are computed separately for each rotation. The target set is the single target, which must be the only member of the comparison set at the requested image position. The conditions below use the notation of \cat{SAR}: $s_1$ is the target, $s_i$ any other member, and $\rho(s,\Omega)$ the inside fraction of $s$ in a region $\Omega$ of the image. Proximity to a position $P$ of the image (the center, a corner, or an edge) is measured by the \emph{position distance} $\delta(s,P)$, the minimum distance between $s$ and $P$, normalized by the longer image side. Five kinds of image position are used. Halves, quadrants, and thirds are the in-region positions of Fig.~\ref{fig:grounding} of the main paper, while the center and the middle are reported together in its Center column, since their phrasings denote the same location.
\begin{itemize}
\item \textbf{Halves, quadrants, and center} --- The target satisfies $\rho(s_1,\Omega)\geq0.5$, and every other member $\rho(s_i,\Omega)\leq0.2$, where $\Omega$ is the region and $\rho$ is computed here on all the pixels of the member. The target centroid must also fall well inside the region, in the corresponding cell of a $3\times3$ grid: the outer column for left and right, the outer row for top and bottom, both for quadrants, and the middle cell for the center. This excludes targets that satisfy the pixel condition while straddling the boundary of the region. Centroids lying within $10^{-4}$ of a grid line are rejected to avoid numerical ties.
\item \textbf{Thirds} --- The same thresholds apply, with $\rho$ computed on the interior points, and the target centroid lies in the band.
\item \textbf{Middle} --- Unlike the center, which is a region, the middle is defined by proximity: the target is the member nearest to the image center, with $\delta(s_1,\text{center})\leq0.15$, and the closest competitor satisfies $\delta(s_2,\text{center})-\delta(s_1,\text{center})\geq0.03$. Here $\delta$ is computed on the interior points.
\item \textbf{Corner} --- The target satisfies $\delta(s_1,\text{corner})\leq0.25$, and the closest competitor $\delta(s_2,\text{corner})-\delta(s_1,\text{corner})\geq0.04$, with $\delta$ computed on all the pixels.
\item \textbf{Edge} --- The target satisfies $\delta(s_1,\text{edge})\leq0.15$, and the closest competitor $\delta(s_2,\text{edge})-\delta(s_1,\text{edge})\geq0.03$, with $\delta$ computed on all the pixels.
\end{itemize}
For each target and image position, a candidate is generated at the all-structures level when it qualifies, together with the largest qualifying named group and, in CT, the series level (Sec.~\ref{sec:comparison}).

\noindent\textbf{Phrasing.} The phrasing uses image words only (\q{upper left of the image}, \q{bottom-left quadrant of the image}, \q{left third of the image}, \q{closest to the image's top-left corner}, \q{nearest the lower border}), so that the query cannot be mistaken for an anatomical relation.

\subsection{Group (\cat{G})}
\label{sec:g}
\cat{G} queries test whether a model can segment all the structures of a given anatomical type, body system, or both sides of a paired structure, rather than a single one.
 
\noindent\textbf{Rule.} A \cat{G} query asks for every visible member of a group, and its target set is their union. A group qualifies on a slice when it is not open, none of its contested classes is visible (Sec.~\ref{sec:groups}), and at least two of its members are present. In addition, every visible member must be eligible: since the answer must include all of them, a member below the 30-pixel threshold would turn an ineligible structure into part of the target, so the group is not used at all. G queries are never asked about all the structures of the slice: TotalSegmentator does not annotate every structure of the body, so the ground truth of such a query would be incomplete. In CT, where TotalSegmentator labels only the lung lobes, a whole-lungs group is also used: its members are the lobes, and it qualifies when lobes of both sides are present.
 
\noindent\textbf{Phrasing.} The group noun is introduced by a quantifier such as \q{all the}, \q{every}, \q{each}, or \q{the whole set of} (\q{every visible iliopsoas muscle}). For a left/right pair with both sides present, the phrasing becomes \q{both kidneys}, \q{the two kidneys}, or \q{both the left and the right kidney}, and the whole-lungs group is phrased as \q{the lungs} or \q{the left and right lungs}.

\subsection{Ambiguity \& Plurality (\cat{AP})}
\label{sec:AP}
\cat{AP} queries test whether a model can resolve a deliberately ambiguous request by segmenting exactly one of several valid instances.
 
\noindent\textbf{Rule.} An \cat{AP} query asks for any one member of a group, and its target set lists all visible members, in mode \emph{any}: each of them is a correct answer on its own, but segmenting several of them is an error. A prediction is scored against the best-matching member, so that a mask covering several members is penalized by the IoU itself (Sec.~\ref{sec:supp_metrics}).
 
The group must satisfy the same conditions as for \cat{G} (Sec.~\ref{sec:g}), with two additions that ensure every acceptable answer is a single object. When the group is named as an organ, it may not contain part members, since a single part would not clearly count as a member (one lobe as \q{an organ}); in the other groups, part members are valid alternatives, as in \q{any lobe of the left lung}. Moreover, every visible member must be a single connected component.
 
\noindent\textbf{Phrasing.} The group noun takes an indefinite or choice determiner, as in \q{a gluteal muscle}, \q{any lumbar vertebra}, \q{one of the thigh bones you can see}, or \q{a single false rib of your choice}. Left/right pairs are phrased with \q{either kidney} or \q{one of the two kidneys}.

\subsection{No-Target Query (\cat{NTQ})}
\label{sec:supp_ntq}

\cat{NTQ}s test whether a model can abstain, \ie, return an empty mask when the requested structure or relation is absent.

\noindent\textbf{Rule.} An \cat{NTQ} asks for something that is not in the image, and its target set is empty. The requested structure must also be plausible for the slice: it must co-occur with at least one class visible in the slice at least 30\% of the time, according to the statistics of the training set, which are also used for the test set. For instance, an absent structure can be requested on a slice showing the kidneys if it appears in at least 30\% of the training slices that contain them; this excludes requests such as the brain in a pelvic slice. Slices with three or fewer classes offer few such candidates, so the threshold is lowered to 5\%. Every image receives exactly two \cat{NTQ}s.

The \cat{NTQ}s are divided among seven sub-types, each phrased like one of the other categories; their proportions, the same for the training and the test set, are given in Tab.~\ref{tab:category_stats}:
\begin{itemize}
\item \textbf{Name} (as \cat{DN}) --- An absent class named without a side. The contralateral structure must also be absent, otherwise the unsided name would denote it.
\item \textbf{Name with side} (as \cat{DN}) --- An absent class whose contralateral structure is present, named with its side, as in \q{Can you capture the right femur?} on a slice showing only the left femur.
\item \textbf{Knowledge} (as \cat{KP}) --- The knowledge-based phrase of an absent class.
\item \textbf{Any member} (as \cat{AP}) and \textbf{all members} (as \cat{G}) --- A group that is not open, has no visible member, and has at least one plausible member.
\item \textbf{Anatomical relation} (as \cat{SAR}) --- A visible group and a valid reference such that no member lies in the stated direction. Every member has $\phi_{\mathbf{u}}\leq0.02$ and none extends past the reference, while the nearest member lies within 0.1 of the reference, so that the question remains anatomically sensible. A query is marked as \emph{absurd} when every member lies more than 0.25 on the opposite side, so that the relation is not merely unsatisfied but clearly contradicted by the anatomy; absurd queries are capped at 20\% of this sub-type. We keep them because they also train the model, on the text side, to reject requests that make no sense; the cap ensures that most \cat{NTQ}s of this sub-type can only be rejected by looking at the image.
\item \textbf{Image position} (as \cat{SIA}) --- A half or quadrant of the image in which no member of a visible group has any pixel.
\end{itemize}

\noindent\textbf{Phrasing.} An \cat{NTQ} is phrased exactly like a query of another category, so that a model cannot recognize it from the wording alone.

\section{Candidate Selection and Balancing}
\label{sec:balancing}

A slice typically yields far more candidates than can be used, so the final queries are selected to balance categories, sub-types, and targets. 
Candidates are first grouped by a \emph{key} formed by the category and its target or group, plus, for \cat{SP}, \cat{SAR}, and \cat{SIA}, the noun level and the property, relation, or position. For instance, all \cat{SAR} candidates asking for the same target through an adjacent relation at the all-structures level share one key. At most four candidates per key are kept on each slice, so that no single target or group fills the candidates of a slice.

Selection then proceeds in three steps. First, a \emph{coverage pass} places one \cat{SAR} and one \cat{SIA} query on every image that has a candidate for them, since these categories have fewer valid candidates and could otherwise be crowded out. Second, the 16 queries per image are distributed by \emph{water-filling}: at each level of a hierarchical split, every branch receives a share proportional to its weight, capped by the number of candidates it has, and whatever a branch cannot use is redistributed to the others. The queries are split in the following order:
\begin{enumerate}
\item equally across the eight categories;
\item within \cat{SP}, \cat{SAR}, and \cat{SIA}, across noun levels (Sec.~\ref{sec:comparison}), with weights 0.50 for all-structures, 0.30 for generic, 0.15 for function, and 0.05 for series (CT only);
\item within \cat{SAR}, equally across sub-types; within \cat{SIA}, 60\% to region positions (halves, thirds, quadrants, center) and 40\% to proximity positions (middle, corner, edge);
\item within \cat{NTQ}, across the sub-types, in the proportions of Tab.~\ref{tab:category_stats};
\item equally across keys, with all vertebrae pooled into a single unit and all ribs into another, so that the numbered series do not absorb most of the queries.
\end{enumerate}
Since the coverage pass is not trimmed afterwards, the final category shares are not exactly one eighth, and the mean number of queries per image rises from 16 to 16.8 (Tab.~\ref{tab:stats}).

Third, the selected queries are placed on the images. A candidate in the anatomical frame is valid on all four rotations of its slice, and it is placed on the rotation that has the fewest queries of its category, so that the four images of a slice remain balanced. An image receives at most four queries per category and exactly two \cat{NTQ}s. The same combination of category, target, reference, and relation is never repeated on an image; for \cat{SAR} and \cat{SIA} the constraint extends to the whole slice, so that the same spatial question is not asked on several rotations. Repeating a target is avoided first within the category on the slice, then across categories on the slice, and finally on the image.

The only deliberate exception concerns rotation consistency. For 25\% of the slices, the first \cat{SAR} or \cat{SIA} query is repeated on another rotation of the same slice. A \cat{SAR} query is repeated unchanged, since the anatomy does not change with the rotation, whereas in an \cat{SIA} query the position word rotates with the image: the target in the \q{top-left} becomes the target in the \q{top-right} after a $90^\circ$ clockwise rotation. 

\FloatBarrier
\section{Dataset Statistics}
\label{sec:stats}

\begin{table}[t]
\centering
\caption{\textbf{gRefMED statistics per modality and split}. Every image carries between 2 and 30 queries. Structures: annotated structures. Distinct queries: unique query strings. Image size is the median. The shares of the queries by view are given for training and test pooled.}
\label{tab:stats}
\footnotesize
\setlength{\tabcolsep}{2pt}
\begin{tabular*}{\columnwidth}{@{\extracolsep{\fill}}lrrrr@{}}
\toprule
 & \multicolumn{2}{c}{\textbf{CT}} & \multicolumn{2}{c}{\textbf{MRI}} \\
\cmidrule(lr){2-3}\cmidrule(lr){4-5}
 & \textbf{Train} & \textbf{Test} & \textbf{Train} & \textbf{Test} \\
\midrule
Subjects & 1,765 & 109 & 1,023 & 103 \\
Slices & 79,379 & 4,905 & 16,433 & 1,662 \\
Images ($\times$4 rotations) & 317,516 & 19,620 & 65,732 & 6,648 \\
Queries & 5,345,076 & 332,004 & 1,093,770 & 110,390 \\
Axial queries (\%) & \multicolumn{2}{c}{33.8} & \multicolumn{2}{c}{55.9} \\
Coronal queries (\%) & \multicolumn{2}{c}{36.1} & \multicolumn{2}{c}{35.8} \\
Sagittal queries (\%) & \multicolumn{2}{c}{30.1} & \multicolumn{2}{c}{8.3} \\
Queries per image (mean) & 16.8 & 16.9 & 16.6 & 16.6 \\
Structures per image (mean) & 21.9 & 23.1 & 11.0 & 11.0 \\
Classes & 117 & 117 & 50 & 50 \\
\cat{NTQ} share (\%) & 11.9 & 11.8 & 12.0 & 12.0 \\
Distinct queries & 3,459,731 & 302,970 & 814,295 & 103,199 \\
Vocabulary (word types) & 816 & 846 & 669 & 694 \\
Words per query (mean) & 9.9 & 10.0 & 9.7 & 9.9 \\
Image size (px) & 216$\times$228 & 234$\times$233 & 320$\times$320 & 320$\times$320 \\
\bottomrule
\end{tabular*}
\end{table}

\begin{table}[t]
\centering
\begin{minipage}[t]{0.40\textwidth}
\centering\footnotesize
\setlength{\tabcolsep}{4pt}
\caption{\textbf{Distribution of queries by category and sub-type, per modality (training and test pooled)}. The category rows give the share of all queries of the modality; the sub-type rows give the share within their category. Sub-types are defined in Sec.~\ref{sec:categories}; region pools the halves, quadrants, thirds, and center of \cat{SIA}.}
\label{tab:category_stats}
\begin{adjustbox}{max width=\linewidth}
\begin{tabular}{@{}llcc@{}}
\toprule
\textbf{Category} & \textbf{Sub-type} &
\textbf{CT (\%)} & \textbf{MRI (\%)} \\
\midrule
\rowcolor{gray!15}
\cat{DN} & & 15.6 & 16.1 \\
\rowcolor{gray!15}
\cat{KP} & & 12.5 & 16.1 \\
\rowcolor{gray!15}
\cat{SP} & & 13.0 & 13.2 \\
& position & 53.0 & 47.9 \\
& size & 47.0 & 52.1 \\
\rowcolor{gray!15}
\cat{SAR} & & 14.8 & 11.3 \\
& direction & 4.7 & 4.5 \\
& adjacent & 64.4 & 60.0 \\
& closest & 18.4 & 20.2 \\
& between & 8.5 & 14.3 \\
& containment & 3.9 & 1.1 \\
\rowcolor{gray!15}
\cat{SIA} & & 8.4 & 6.9 \\
& region & 27.5 & 32.4 \\
& edge & 27.3 & 29.2 \\
& corner & 23.0 & 12.6 \\
& middle & 22.2 & 25.8 \\
\rowcolor{gray!15}
\cat{G} & & 12.0 & 12.3 \\
\rowcolor{gray!15}
\cat{AP} & & 11.9 & 12.1 \\
\rowcolor{gray!15}
\cat{NTQ} & & 11.9 & 12.0 \\
& name & 15.0 & 15.0 \\
& name with side & 10.0 & 10.0 \\
& knowledge & 15.0 & 15.0 \\
& any member & 20.0 & 20.0 \\
& all members & 10.0 & 10.0 \\
& anatomical relation & 15.0 & 15.0 \\
& image position & 15.0 & 15.0 \\
\bottomrule
\end{tabular}
\end{adjustbox}
\end{minipage}%
\hfill
\begin{minipage}[t]{0.57\textwidth}
\centering\footnotesize
\setlength{\tabcolsep}{3pt}
\renewcommand{\arraystretch}{1.15}
\caption{\textbf{Terms replaced during the manual review} of half of the test subjects (0.82\% of the reviewed expressions). Each replaced term is attested in the lexicon sources but does not uniquely denote the labeled class; no ground-truth mask is changed. (L, R): the class has a left and a right counterpart, \eg, \texttt{autochthon\_left} and \texttt{autochthon\_right}. $^\dagger$Also when the small bowel is the reference of a SAR or NTQ expression.}
\label{tab:review_terms}
\begin{tabularx}{\linewidth}{@{}X>{\raggedright\arraybackslash}p{1.8cm}>{\raggedright\arraybackslash}p{2.1cm}@{}}
\toprule
\textbf{Replaced terms} & \textbf{Replaced with} & \textbf{Target class} \\
\midrule
paraspinal muscle, paravertebral muscle, erector spinae
  & deep back muscle & \texttt{autochthon} (L, R) \\
\midrule
splenic parenchyma & spleen & \texttt{spleen} \\
\midrule
hepatic parenchyma & liver & \texttt{liver} \\
\midrule
pancreatic parenchyma & pancreas & \texttt{pancreas} \\
\midrule
renal parenchyma, kidney parenchyma & kidney & \texttt{kidney} (L, R) \\
\midrule
brain parenchyma & brain & \texttt{brain} \\
\midrule
colonic segments & large bowel & \texttt{colon} \\
\midrule
duodenal loop & duodenum & \texttt{duodenum} \\
\midrule
small-bowel loops, small intestinal loops, jejunal and ileal loops, jejunum and ileum (duodenum not in the image)
  & small bowel & \texttt{small\_bowel} \\
\midrule
small bowel, small-bowel loops, small intestinal loops, jejunal and ileal loops (duodenum in the image)$^\dagger$
  & jejunum and ileum & \texttt{small\_bowel} \\
\midrule
cystic renal lesion & kidney cyst & \texttt{kidney\_cyst} (L, R) \\
\bottomrule
\end{tabularx}
\end{minipage}
\end{table}

gRefMED contains 409,516 images (102,379 slices at four rotations) and 6,881,240 queries (Tab.~\ref{tab:stats}); the validation set consists of 10\% of the training subjects, drawn with seed 42. MRI is the less represented modality: it accounts for 17\% of the training and 25\% of the test queries (Tab.~\ref{tab:stats}; Fig.~\ref{fig:mgres_pipe}D of the main paper), with fewer classes (50 vs.\ 117) and fewer annotated structures per image (11.0 vs.\ about 22) than CT. 
Its views are also unbalanced
All CT volumes are isotropic and contribute slices in all three views, whereas most MRI volumes are anisotropic and contribute only the views that keep their native resolution (Sec.~\ref{preproc}).
As a result, the CT queries are balanced across views, whereas 55.9\% of the MRI queries are on axial slices and only 8.3\% on sagittal ones.

Categories are allocated equally, \ie, $12.5\%$ each, but not every category can fill its quota on every slice. \cat{SIA} has the fewest valid candidates and, although the coverage pass places it first (Sec.~\ref{sec:balancing}), falls to $8.4\%$ in CT and $6.9\%$ in MRI;
\cat{SAR} falls short only in MRI ($11.3\%$), whose slices contain half as many structures as CT ones. 
The remaining queries go to categories with candidates on every slice, mainly \cat{DN} ($15.6\%$ and $16.1\%$) and, in MRI, \cat{KP} ($16.1\%$; Tab.~\ref{tab:category_stats}).

Within each modality, the share of every category differs by at most 0.4 points between the training and the test set.
Only 9.9\% of the queries use the image frame (\cat{SIA} and image-position \cat{NTQ}s); the others refer to the anatomy alone. \cat{NTQ}s make up 11.9\% of the test queries, the gIoU of a predictor that always returns an empty mask; their sub-types follow fixed proportions in every modality and split, and 3.0\% of them are absurd (Sec.~\ref{sec:supp_ntq}). 

The distribution of sub-types (Tab.~\ref{tab:category_stats}) reflects the feasibility of the rules in Sec.~\ref{sec:categories}: adjacent relations dominate \cat{SAR}, for the reason discussed in the \cat{SAR} rules, whereas \cat{SIA} and \cat{SP} are more balanced. 
The views also shape the directions: since most MRI queries are on axial slices, where the I-S axis is not in-plane, superior and inferior relations are rarer in MRI than in CT ($9.3\%$ and $9.8\%$ of the \cat{SAR} queries, against $15.8\%$ and $15.3\%$). Series nouns (Sec.~\ref{sec:comparison}) occur only in CT, in 5.0\% of the \cat{SAR}, 7.2\% of the \cat{SIA}, and 10.0\% of the \cat{SP} queries.

In mode \emph{all}, the target set is a single structure in 84\% of the queries in both modalities; the remaining 16\% have target sets of up to 51 structures in CT and 12 in MRI. 
\cat{AP} queries offer 2.5 valid alternatives on average in CT and 2.3 in MRI, most often two.
The most frequently queried structures are the lung lobes in CT and the liver, colon, and kidneys in MRI; the least frequent are the kidney cysts and cervical vertebrae in CT, and the prostate and the portal and splenic vein in MRI.

Finally, the balancing holds at every level. Each rotation carries 25\% of the queries, within 0.04 points in every modality, split, and category, and within every view for \cat{SAR} and \cat{SIA}, so rotation is not confounded with any of these factors. The sentence forms of the realized queries match their sampling probabilities (Tab.~\ref{tab:forms}) within 0.1 points.

\FloatBarrier
\section{Manual Review}
\label{supp:review}
Half of the test set is manually reviewed (Sec.~\ref{postpro} of the main paper). The review is performed through a web interface that shows, for each slice, the image next to its ground-truth mask, the classes present in the slice, and all the expressions generated for it with their targets. The annotator can modify the expression, the target, or both, as well as the category.
The review is restricted to labeled anatomy, so it can be performed by annotators without clinical training, using the source segmentation labels and standard anatomical references, which are also used when verification requires information not visible in the image, such as function or group membership. Before the review, the annotators agreed on how to handle the different types of expressions and on which modifications to apply, so that the same criteria were used across subjects.

\noindent
\textbf{Modified expressions.}\quad%
As reported in Sec.~\ref{postpro}, expressions are refined in $0.82\%$ of the reviewed expressions (1,038 of 164,241 in CT and 753 of 53,375 in MRI). No ground-truth mask is changed and no refinement is an annotation error: all of them are lexical, and they stem from synonyms of the lexicon that, although attested in the sources, do not uniquely denote the labeled class. Each term identified by the annotators is replaced consistently in all the reviewed expressions with a term that does (Tab.~\ref{tab:review_terms}), adjusting the agreement of verbs and pronouns when a plural term becomes singular or vice versa. The replacements concern DN expressions, where the term names the target; the only exception is the small bowel, which is also corrected when it names the reference of a SAR or NTQ expression. The replaced terms fall into five cases:

\begin{itemize}[leftmargin=*, itemsep=2pt, topsep=2pt]
    \item \textbf{Broader or narrower terms (autochthon).} \emph{Paraspinal muscle} and \emph{paravertebral muscle} cover a wider group than the autochthon, which is not the only paraspinal muscle, while \emph{erector spinae} is only part of it. They are replaced with \emph{deep back muscle}, the definition of the autochthonous muscles, which is kept.
    \item \textbf{Tissue instead of organ (parenchyma).} \emph{Hepatic}, \emph{splenic}, \emph{pancreatic}, \emph{renal} and \emph{brain parenchyma} denote the functional tissue of an organ, whereas the labels cover the whole organ. In a 2D slice both readings give the same mask, but anatomically the organ name is the correct one.
    \item \textbf{Parts instead of the whole structure.} \emph{Colonic segments}, \emph{duodenal loop} and the \emph{loops} of the small bowel denote parts or the shape of a structure rather than the whole labeled structure. \emph{Colonic segments} is replaced with \emph{large bowel}: the \texttt{colon} label of TotalSegmentator covers the whole large intestine, rectum included, so \emph{large bowel} and \emph{large intestine} are kept.
    \item \textbf{Small bowel and duodenum.} In TotalSegmentator, \texttt{small\_bowel} covers the jejunum and the ileum, while the duodenum is a separate class. When the duodenum is labeled in the same image, \emph{small bowel} would also include it, so the expression names the \emph{jejunum and ileum}; otherwise it names the \emph{small bowel}. In both cases the mask is the \texttt{small\_bowel} label.
    \item \textbf{Pathological terms (kidney cyst).} \emph{Cystic renal lesion} refers to a lesion, while gRefMED is an anatomical dataset and the class is named by its anatomical name.
\end{itemize}

\FloatBarrier
\section{Additional Implementation Details}
\label{sec:supp_impl}

This section describes the compared models (Sec.~\ref{sec:supp_methods}), the evaluation metrics (Sec.~\ref{sec:supp_metrics}), and the adaptation protocol shared by all models (Sec.~\ref{sec:supp_training}).

\subsection{Compared Methods}
\label{sec:supp_methods}

\noindent
\textbf{Medical-domain models.}\quad%
BiomedParse~\cite{zhao2025biomedparse} and Medical SAM3~\cite{jiang2026medical} are medical-domain segmentation models trained on medical images and concept-level text prompts, but without referring-expression supervision. BiomedParse is based on SEEM~\cite{zou2023segment}, while Medical SAM3 adapts SAM3~\cite{carion2025sam3segmentconcepts} to medical data. UniBiomed~\cite{wu2026unibiomed} is a medical-domain grounded interpretation model that couples a multimodal LLM (InternVL2.5~\cite{chen2024internvl25}) with SAM2~\cite{ravi2024sam2}: the LLM answers with a \texttt{[SEG]} token whose hidden state prompts the SAM2 mask decoder.

\noindent
\textbf{General-domain GRES models.}\quad%
ReLA~\cite{liu2023gres} and DeRIS~\cite{dai2025deris} are trained on natural-image referring data, including gRefCOCO~\cite{liu2023gres}, without exposure to medical images. ReLA is the reference relation-aware architecture introduced with gRefCOCO, while DeRIS decouples perception, a Mask2Former~\cite{cheng2022mask2former} mask-proposal branch, from cognition, a BEiT-3~\cite{wang2023beit3} vision-language branch that identifies the referred proposals, and couples the two through a loopback mechanism.

\noindent
\textbf{General-purpose concept segmentation.}\quad%
SAM3~\cite{carion2025sam3segmentconcepts} is a promptable concept segmentation model trained on natural images with short noun-phrase prompts, without medical images or referring-expression supervision. As the base model of Medical SAM3, it isolates the contribution of medical-domain pretraining, both zero-shot and after in-domain adaptation.

\subsection{Evaluation Metrics}
\label{sec:supp_metrics}

\noindent
\textbf{Notation.}\quad%
Let \(\mathcal{D}=\{(x_i,e_i,Y_i)\}_{i=1}^{N}\) denote the evaluation set, with \(P_i\) the prediction for each sample. We partition the samples into target queries \(\mathcal{T}=\{i:Y_i\neq\emptyset\}\) and no-target queries \(\mathcal{N}=\{i:Y_i=\emptyset\}\). All overlap metrics operate on the complete ground-truth mask \(Y_i\) and therefore do not evaluate instance cardinality separately, except for \cat{AP} queries, where \(Y_i\) is the alternative with the highest IoU with \(P_i\); segmenting several instances is thus penalized by the IoU itself. We adopt the four metrics introduced with gRefCOCO~\cite{liu2023gres}.

\noindent
\textbf{Cumulative IoU.}\quad%
cIoU aggregates intersections and unions over the entire test set:
\begin{equation}
\text{cIoU} =
\frac{\sum_{i=1}^{N}|P_i\cap Y_i|}
{\sum_{i=1}^{N}|P_i\cup Y_i|}.
\end{equation}
Since every pixel contributes equally, cIoU is dominated by large structures and can remain high even when small organs and vessels are missed. For \(i\in\mathcal{N}\), the intersection is zero and the union equals \(|P_i|\); thus, predicting a non-empty mask for a no-target query lowers cIoU.

\noindent
\textbf{Generalized IoU.}\quad%
gIoU averages per-query IoU, with no-target queries scored according to whether the model abstains:
\begin{equation}
\text{gIoU} =
\frac{1}{N}\sum_{i=1}^{N}\operatorname{IoU}_i,
\qquad
\operatorname{IoU}_i =
\begin{cases}
\dfrac{|P_i\cap Y_i|}{|P_i\cup Y_i|},
& i\in\mathcal{T} \\
\mathbbm{1}[P_i=\emptyset],
& i\in\mathcal{N}
\end{cases}
\end{equation}
gIoU weights all queries equally and is therefore not dominated by large target masks. A cIoU substantially higher than gIoU indicates that performance is driven primarily by large structures. For this reason, we use gIoU as the main performance metric.

\noindent
\textbf{Target and no-target accuracy.}\quad%
Neither IoU metric isolates the decision to abstain from segmentation quality. We therefore additionally report:
\begin{equation}
\text{N-Acc} =
\frac{1}{|\mathcal{N}|}
\sum_{i\in\mathcal{N}}\mathbbm{1}[P_i=\emptyset],
\qquad
\text{T-Acc} =
\frac{1}{|\mathcal{T}|}
\sum_{i\in\mathcal{T}}\mathbbm{1}[P_i\neq\emptyset].
\end{equation}
N-Acc is the fraction of no-target queries on which the model abstains, whereas T-Acc is the fraction of target queries on which it predicts a non-empty mask, irrespective of segmentation quality. Read jointly, they characterize the model's abstention behavior: a model that never abstains has T-Acc \(=1\) and N-Acc \(=0\).

\noindent
\textbf{Abstention.}\quad%
A prediction is empty when it has no foreground pixel; no minimum area is applied. Each model abstains through the inference rule of its released implementation, the same zero-shot and after adaptation. BiomedParse zeroes the mask when its object-existence probability is at most 0.5. Medical SAM3 and SAM3 keep the instances whose detection score, multiplied by the presence score, exceeds 0.5, and predict their union, so that no surviving instance yields an empty mask. ReLA returns an empty mask when its no-target classifier predicts no target, and DeRIS when its no-target probability exceeds 0.5. UniBiomed abstains when its generated answer contains no \texttt{[SEG]} token.

\subsection{Training Protocol}
\label{sec:supp_training}

\noindent
\textbf{Data splits.}\quad%
The official training split is partitioned by subject into training and validation sets, independently for CT and MRI: a fixed 10\% of the training subjects (176 CT and 102 MRI) is held out for validation, while the test split remains untouched. Validation is performed on a fixed random 1\% of the queries of these subjects (6,701 queries), drawn with a fixed seed and stratified by query modality.

\noindent
\textbf{Model-specific recipe.}\quad%
Each model is adapted with the training recipe of its released implementation, \ie, its optimizer, learning rates, weight decay, gradient clipping, numerical precision, and set of trainable parameters (Tab.~\ref{tab:supp_training_recipe}).

\begin{hptable*}[!tb]
    \centering
    \small
    \caption{\textbf{Model-specific training recipe.} Trained parameters and their learning rate (LR), optimizer, weight decay (WD), gradient-norm clipping (Clip), and precision. Mixed precision runs under autocast with fp32 trained weights. Weight decay is not applied to biases and normalization layers (Medical SAM3, ReLA, SAM3), nor to embeddings and position tables (ReLA). DeRIS uses $\beta=(0.9, 0.98)$.}
    \label{tab:supp_training_recipe}
    \adjustbox{max width=\textwidth}{
    \begin{tabular}{@{}l l c c c c c@{}}
\toprule
\textbf{Model} & \textbf{Trained parameters} & \textbf{LR} & \textbf{Optimizer} & \textbf{WD} & \textbf{Clip} & \textbf{Precision} \\
\midrule
BiomedParse  & all                                            & $5\times10^{-5}$   & AdamW   & 0.01 & 5.0  & bf16 \\
\midrule
Medical SAM3 & decoder and heads                              & $3\times10^{-4}$   & AdamW   & 0.05 & 0.1  & bf16 \\
             & geometry encoder                               & $1\times10^{-4}$   &         &      &      &      \\
             & vision and language backbones                  & $5\times10^{-5}$   &         &      &      &      \\
             & transformer encoder                            & $1\times10^{-5}$   &         &      &      &      \\
\midrule
UniBiomed    & LLM (LoRA, $r=128$), embeddings, LM head       & $4\times10^{-5}$   & AdamW   & 0.05 & 1.0  & bf16 \\
             & projector, SAM2 decoder, \texttt{[SEG]} projection &                &         &      &      &      \\
\midrule
ReLA         & all (except BERT embeddings, 10--11 and pooler) & $1\times10^{-5}$   & AdamW   & 0.05 & 0.01 & fp32 \\
\midrule
DeRIS        & other modules                                  & $1\times10^{-4}$   & AMSGrad & 0    & 0.15 & fp16 \\
             & vision encoder                                 & $5\times10^{-5}$   &         &      &      &      \\
             & language and hierarchical vision encoders      & $1\times10^{-5}$   &         &      &      &      \\
\midrule
SAM3         & transformer and heads                          & $8\times10^{-5}$   & AdamW   & 0.1  & 0.1  & bf16 \\
             & vision backbone (layer decay 0.9)              & $2.5\times10^{-5}$ &         &      &      &      \\
             & language backbone                              & $5\times10^{-6}$   &         &      &      &      \\
\bottomrule
\end{tabular}

    }
\end{hptable*}

\noindent
\textbf{Shared schedule.}\quad%
The schedule of each released implementation is replaced by a protocol shared by all models. Training runs for a single epoch over the training queries with an effective batch size of 512, obtained through gradient accumulation and data parallelism; every optimization step reproduces the CT/MRI proportions of the training set. Validation gIoU is computed every 10\% of the epoch, and the learning rate is reduced by a factor of 0.3 whenever it does not improve at a check (reduce-on-plateau with patience 1), at most three times. All test results are obtained with the weights at the end of the epoch (100\% of training).

\begin{table*}[t]
    \centering
    \footnotesize
    \setlength{\tabcolsep}{4pt}
    \caption{\textbf{N-Acc (\%) of the no-target queries for each \cat{NTQ} sub-type}, separately for CT and MRI, after in-domain adaptation. N-Acc: share of no-target queries on which the model returns an empty mask. Sub-types are defined in Sec.~\ref{sec:supp_ntq}; in \emph{name with side}, the named structure is absent while its contralateral counterpart is visible. CT+MRI values in Tab.~\ref{tab:supp_expression_values}a.}
    \label{tab:supp_ntq_modality}
    \adjustbox{max width=\textwidth}{
    \begin{tabular}{@{}l *{12}{c}@{}}
\toprule
& \multicolumn{6}{c}{\textbf{CT}} & \multicolumn{6}{c}{\textbf{MRI}} \\
\cmidrule(lr){2-7}\cmidrule(l){8-13}
\textbf{Sub-type} & \shortstack{Biomed-\\Parse} & \shortstack{Medical\\SAM3} & \shortstack{Uni-\\Biomed} & ReLA & DeRIS & SAM3 & \shortstack{Biomed-\\Parse} & \shortstack{Medical\\SAM3} & \shortstack{Uni-\\Biomed} & ReLA & DeRIS & SAM3 \\
\midrule
Name & 91.4 & 92.3 & 80.5 & 94.8 & 93.5 & 88.6 & 81.3 & 88.9 & 79.3 & 93.2 & 92.0 & 77.5 \\
Name with side & 72.4 & 83.4 & 63.0 & 87.3 & 88.6 & 74.2 & 37.1 & 71.6 & 43.8 & 81.6 & 82.0 & 83.6 \\
Knowledge & 89.3 & 92.8 & 76.6 & 93.6 & 93.5 & 87.6 & 70.4 & 85.1 & 70.8 & 91.6 & 83.5 & 65.3 \\
Any member & 95.9 & 98.5 & 89.6 & 96.8 & 97.8 & 96.0 & 96.0 & 97.9 & 93.7 & 98.2 & 98.0 & 87.1 \\
All members & 94.6 & 98.0 & 86.6 & 96.0 & 98.0 & 95.0 & 90.8 & 95.4 & 83.9 & 94.7 & 96.5 & 84.5 \\
Anatomical relation & 93.8 & 98.8 & 98.7 & 98.6 & 99.6 & 96.8 & 95.6 & 99.5 & 99.4 & 99.2 & 99.8 & 97.7 \\
Image position & 95.0 & 99.8 & 97.9 & 99.2 & 99.9 & 99.5 & 96.1 & 99.8 & 98.1 & 99.1 & 100.0 & 99.3 \\
\bottomrule
\end{tabular}

    }
    \vspace{6pt}
    \caption{\textbf{\cat{AP} and \cat{G} queries on the same slice and group} (11,655 pairs, CT+MRI), zero-shot and after in-domain adaptation. \cat{AP} and \cat{G}: gIoU (\%) of the two categories. One, Group, Empty: share (\%) of the \cat{AP} predictions that cover one instance, cover the whole group, or are empty; a prediction counts as one instance when its area is closer, in log scale, to the area of the best-matching instance than to the area of the group.}
    \label{tab:supp_ap_g}
    \begin{tabular}{@{}l *{10}{c}@{}}
\toprule
& \multicolumn{5}{c}{\textbf{Zero-shot}} & \multicolumn{5}{c}{\textbf{In-domain adaptation}} \\
\cmidrule(lr){2-6}\cmidrule(l){7-11}
\textbf{Model} & \cat{AP} & \cat{G} & One & Group & Empty & \cat{AP} & \cat{G} & One & Group & Empty \\
\midrule
BiomedParse & 24.9 & 15.5 & 34.9 & 9.6 & 55.5 & 78.5 & 78.4 & 90.5 & 9.0 & 0.5 \\
Medical SAM3 & 4.5 & 3.5 & 12.5 & 35.9 & 51.5 & 72.7 & 76.5 & 88.1 & 8.5 & 3.4 \\
UniBiomed & 7.2 & 5.0 & 36.9 & 38.3 & 24.8 & 58.8 & 55.5 & 80.1 & 15.9 & 4.0 \\
ReLA & 2.9 & 3.8 & 4.2 & 57.3 & 38.4 & 51.1 & 53.6 & 70.1 & 6.9 & 23.0 \\
DeRIS & 3.6 & 4.6 & 0.3 & 73.2 & 26.5 & 68.8 & 67.5 & 81.5 & 14.0 & 4.5 \\
SAM3 & 0.4 & 0.2 & 0.2 & 0.7 & 99.1 & 61.4 & 61.1 & 69.2 & 12.4 & 18.4 \\
\bottomrule
\end{tabular}

\end{table*}

\newpage
\section{Additional Results}
\label{sec:supplementary_results}

This section complements the results of the main paper. We first report qualitative examples of segmentation, breakdowns and full values that need no further discussion; Sec.~\ref{sec:supp_expressions} then extends the expression analysis, Sec.~\ref{sec:supp_grounding} the spatial grounding analysis, Sec.~\ref{sec:supp_rotation_ablation} reports an ablation on image rotations, and Sec.~\ref{sec:supp_retention} tests the retention of source-domain capabilities after adaptation. Unless stated otherwise, all values are gIoU (\%) on the gRefMED test set.

\begin{figure*}[p]
    \centering
    \includegraphics[width=\textwidth]{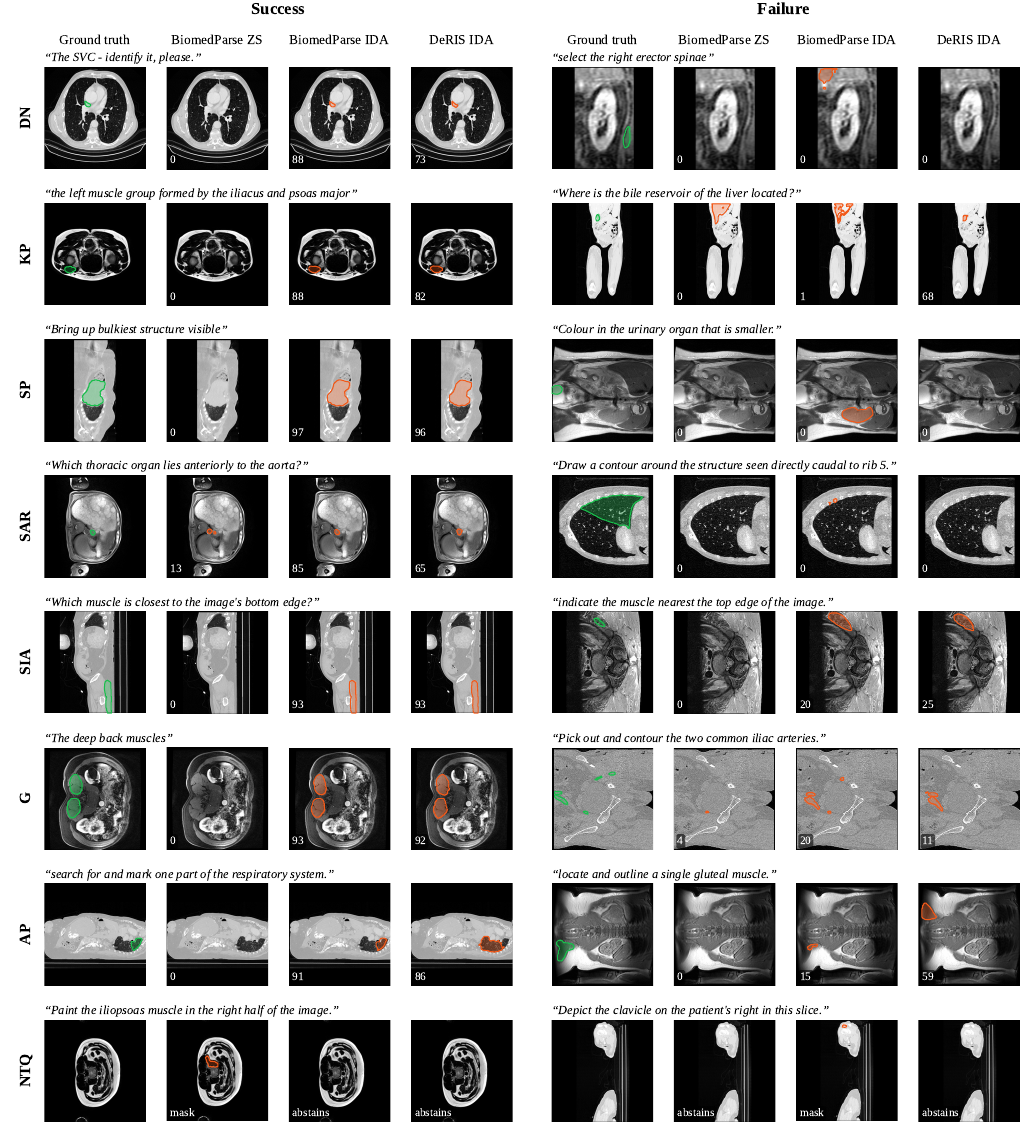}
    \caption{\textbf{Qualitative examples}: one success (left) and one failure (right) per category, on test images. Ground truth in green, predictions in orange, with their IoU (\%); for no-target queries, whether the model abstains. Successes: adapted BiomedParse with IoU $\geq 85\%$, adapted DeRIS $\geq 60\%$, zero-shot BiomedParse $\leq 30\%$ (\cat{NTQ}: zero-shot predicts a mask, both adapted models abstain); failures: adapted BiomedParse with IoU $\leq 20\%$ (\cat{NTQ}: it predicts a mask). Each example is drawn at random among the queries that meet the criterion. Images are cropped to the body.}
    \label{fig:supp_qualitative}
\end{figure*}

\noindent
\textbf{Qualitative examples.}\quad%
Fig.~\ref{fig:supp_qualitative} shows one success and one failure per category, with zero-shot and adapted BiomedParse and adapted DeRIS. In these examples, the failures of adapted BiomedParse are mostly wrong selections rather than poor boundaries: the predicted mask is a well-delineated structure, but not the one the query describes, as for the smaller urinary organ, the muscle nearest the top edge, and the right clavicle on a slice that shows only the left one.

\noindent
\textbf{Breakdowns.}\quad%
The zero-shot (ZS) and in-domain-adapted (IDA) results of
Tab.~\ref{tab:overall_and_category_results} of the main paper are broken down by modality and query category
(Tab.~\ref{tab:supp_category_modality}), by anatomical district
(Tab.~\ref{tab:supp_district}), and by target structure (Tabs.~\ref{tab:supp_class_ct}
and~\ref{tab:supp_class_mri}). The district and structure breakdowns use the single-target
queries, \ie, the \cat{DN}, \cat{KP}, \cat{SP}, \cat{SAR}, and \cat{SIA} queries with one
ground-truth structure, since \cat{G}, \cat{AP}, and \cat{NTQ} queries have no single
target; ribs are pooled per side and vertebrae per spine region. After adaptation, SAM3
stays within 6 points of Medical SAM3 in every CT district, but remains below 34\% in
every MRI district.

\noindent
\textbf{Confidence intervals.}\quad%
We estimate 95\% confidence intervals of the overall gIoU (CT+MRI) of Tab.~\ref{tab:overall_and_category_results} of the main paper with a bootstrap over test subjects (1,000 resamples, CT and MRI subjects resampled separately). The intervals are within $\pm1.2$ points after adaptation and $\pm0.5$ points zero-shot. Every gap between adapted models adjacent in the ranking excludes zero, the smallest being BiomedParse over Medical SAM3 ($2.8$ points, 95\% CI $[2.5, 3.2]$); zero-shot, only UniBiomed and DeRIS cannot be told apart ($0.1$, $[-0.1, 0.3]$).

\noindent
\textbf{Scaling with training data.}\quad%
Tab.~\ref{tab:supp_scaling} reports the values of Fig.~\ref{fig:scaling} of the main paper, \ie, test gIoU
and cIoU after adaptation on $10\%, 20\%, \dots, 100\%$ of the training set. From the first
to the last checkpoint, gIoU rises by $8.5$ (Medical SAM3) to $23.9$ points (ReLA).

\noindent
\textbf{Sentence forms.}\quad%
Tab.~\ref{tab:supp_forms} reports gIoU for each of the twelve sentence forms of Tab.~\ref{tab:forms}. After adaptation, gIoU varies across forms by at most $1.5$ points for every model. Zero-shot, the form matters little as well, except for ReLA ($4.2$ points, lowest on coordinated verbs). The concept segmentation models therefore do not fail because of the sentence style: on target queries, zero-shot SAM3 stays at or below $0.6\%$ gIoU on every form, including the bare noun phrase, the form closest to its training prompts.

\subsection{Expression Analysis}
\label{sec:supp_expressions}

This section extends the expression analysis of Fig.~\ref{fig:expression} of the main paper by modality and with further breakdowns. 

\noindent
\textbf{Values of Fig.~\ref{fig:expression}.}\quad%
Tab.~\ref{tab:supp_expression_values} reports the values of Fig.~\ref{fig:expression}, zero-shot and after adaptation, and splits the paired differences by modality. Zero-shot, BiomedParse segments a structure named directly far better than the same structure described by anatomical knowledge ($31.1\%$ vs.\ $6.0\%$ gIoU), a gap that adaptation closes ($65.8\%$ vs.\ $65.7\%$). The cost of a slice-based property is larger on MRI than on CT for every model but SAM3, \eg, $9.8$ vs.\ $4.7$ points for BiomedParse.

\noindent
\textbf{No-target queries by modality.}\quad%
Tab.~\ref{tab:supp_ntq_modality} reports N-Acc for each \cat{NTQ} sub-type (Sec.~\ref{sec:supp_ntq}), for CT and MRI separately. The name-with-side sub-type is the hardest for every model on CT and for all but SAM3 on MRI (where its hardest sub-type is knowledge, $65.3\%$), and is harder on MRI for the other five models: BiomedParse abstains on $72.4\%$ of these queries on CT and $37.1\%$ on MRI, UniBiomed on $63.0\%$ and $43.8\%$.

\noindent
\textbf{Ambiguity and plurality.}\quad%
In the main paper, \cat{AP} and \cat{G} reach similar gIoU on the same groups. This could suggest that models answer \cat{AP} queries as \cat{G} ones, by segmenting the whole group.
Tab.~\ref{tab:supp_ap_g} tests this on the $11{,}655$ \cat{AP} queries whose slice also carries a \cat{G} query on the same group ($43$ groups), reporting how each \cat{AP} prediction is resolved: as one instance, as the whole group, or empty. 
Each non-empty \cat{AP} prediction of area $A$ is compared with the area $a$ of the instance it is scored against and with the area $g$ of the whole group, \ie, the ground truth of the \cat{G} query: it counts as one instance if $\log(A/a) \le \tfrac{1}{2}\log(g/a)$, and as the group otherwise.
After adaptation, every model resolves most \cat{AP} queries as one instance ($69.2$--$90.5\%$) and few as the whole group ($6.9$--$15.9\%$).
Since segmenting the whole group lowers the IoU of an \cat{AP} query (Sec.~\ref{sec:setup}), the similar gIoU of \cat{AP} and \cat{G} (within $3.8$ points) reflects two distinct behaviors, not one. This behavior is learned: zero-shot, ReLA and DeRIS mostly segment the whole group ($57.3\%$ and $73.2\%$). After adaptation, ReLA and SAM3 still return an empty mask on about one \cat{AP} query in five ($23.0\%$ and $18.4\%$), consistent with the tendency of both to abstain too often.

\noindent
\textbf{Same structure, different categories.}\quad%
Tab.~\ref{tab:supp_target_category} reports the gIoU of BiomedParse and DeRIS in each single-target category for the $69$ structures (counted per modality) with at least $100$ test queries in each. Unlike the matched comparison of the main paper, each category is scored on its own queries, so the table shows which category is hardest for each structure rather than the cost of a category on the same slice.
\cat{SP} is the weakest category for most structures: $42$ of $69$ for BiomedParse and $43$ for DeRIS, including $19$ and $18$ of the $24$ MRI structures.
Its cost is largest in MRI, \eg, for BiomedParse the left hip bone drops from $65.9\%$ with \cat{DN} to $22.3\%$ with \cat{SP}, and the left kidney from $78.3\%$ to $41.3\%$. Where \cat{SP} is not the weakest, \cat{SAR} usually is, mostly for structures of the pelvis and the shoulder girdle and for the costal cartilages ($44.3\%$ with \cat{SAR} against $70.8\%$ with \cat{DN} for BiomedParse). \cat{KP} matches \cat{DN} for most structures, but is the weakest category for the colon, the liver, the small bowel and lung upper lobe left in CT.

\subsection{Spatial Grounding}
\label{sec:supp_grounding}
This section expands the spatial analysis of Fig.~\ref{fig:grounding} of the main paper, including further discussion on views and rotations.

\noindent
\textbf{All models.}\quad%
Tab.~\ref{tab:supp_grounding_models} extends Fig.~\ref{fig:grounding} of the main paper to all six models. The pattern of BiomedParse holds for every model: the center is the weakest (lowest gIoU) \cat{SIA} sub-type, directional \cat{SAR} relations stay below non-directional ones (by $10.3$ to $23.9$ points, averaged over views and sub-types), and containment is the easiest \cat{SAR} relation.

\begin{figure*}[!t]
    \centering
    \includegraphics[width=\textwidth]{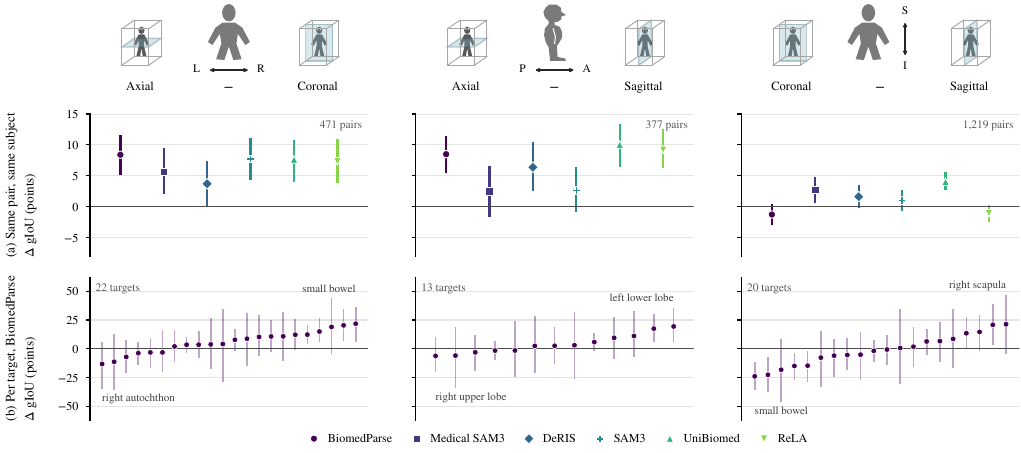}
    \caption{\textbf{Directional \cat{SAR} relations across views, after in-domain adaptation.} Each column compares the two views that contain an anatomical axis; $\Delta$: gIoU of the first view minus gIoU of the second. (a) Matched pairs with the same subject, target, reference, and direction, for each model, with 95\% bootstrap CI. (b) BiomedParse, one point per target with its 95\% bootstrap CI, on matched pairs with the same target, reference, and direction (any subject); targets with at least 8 pairs, sorted by $\Delta$.}
    \label{fig:supp_sar_views_quant}
\end{figure*}

\noindent
\textbf{Directional relations across views.}\quad%
In Fig.~\ref{fig:grounding} of the main paper, directional relations are resolved best in axial views. Each view, however, shows different targets and references, so this comparison does not isolate the contribution of the view: that requires the same relation between the same structures, queried in different views.
Each anatomical axis lies in the plane of two views (L-R: axial and coronal; P-A: axial and sagittal; I-S: coronal and sagittal), so the same relation between the same two structures of the same subject is often queried in both. Fig.~\ref{fig:supp_sar_views_quant}a compares the two views on these matched pairs (same subject, target, reference, and direction). %
On average, the axial view scores higher on L-R for every model (BiomedParse: $+8.4$ points, $471$ pairs, 95\% CI $[5.1, 11.6]$) and on P-A for four of the six (BiomedParse: $+8.5$, $377$ pairs, $[5.4, 12.0]$), whereas coronal and sagittal views show no consistent difference on I-S.

\begin{figure*}[p]
    \centering
    \includegraphics[width=\textwidth]{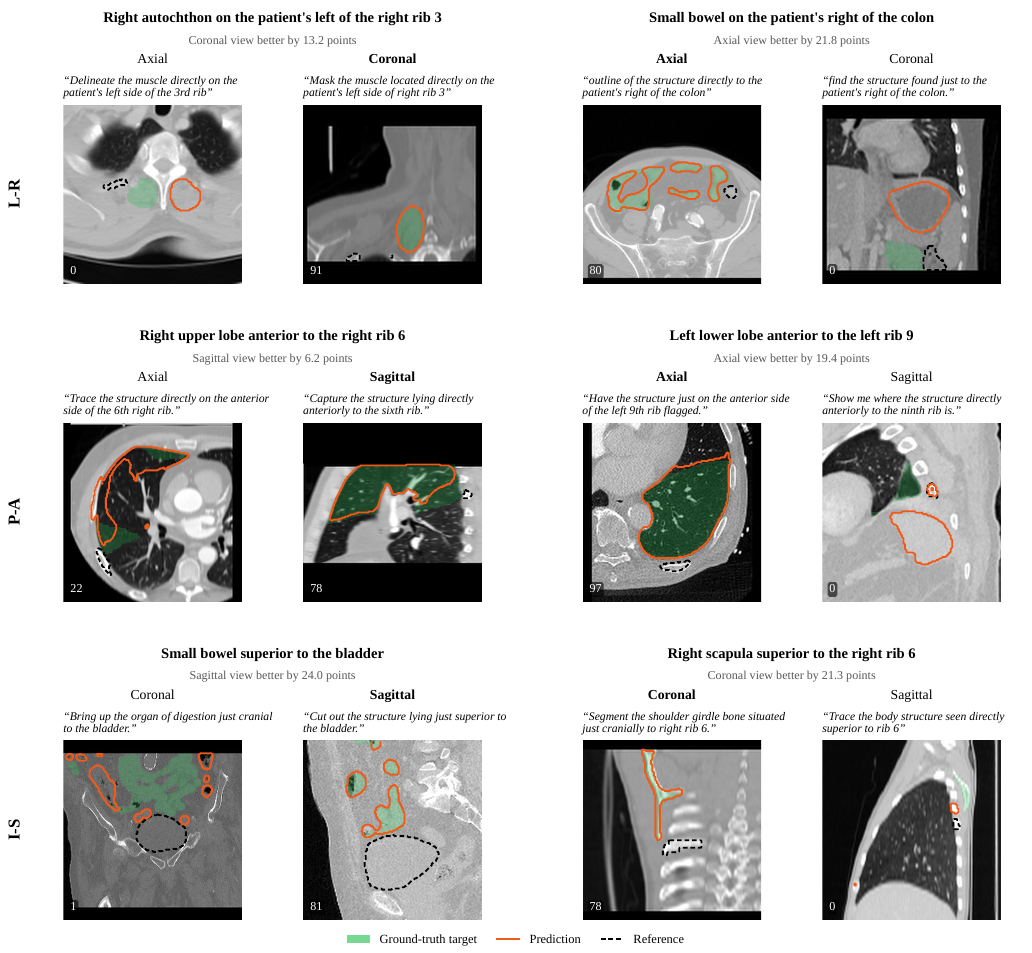}
    \caption{\textbf{Directional \cat{SAR} queries in the two views of each axis}, on six targets of Fig.~\ref{fig:supp_sar_views_quant}b: BiomedParse after in-domain adaptation. Each row is an axis, with two targets that favor opposite views; for each target, two test queries with the same reference and direction, one in each view that contains the axis (the favored view in bold). Ground-truth target in green, reference dashed in black, prediction in orange, with its IoU (\%) at the bottom left of each image. Each pair is drawn at random among those with IoU $\geq 70\%$ in the favored view and $\leq 30\%$ in the other, from the same CT subject when such a pair exists (right upper lobe, small bowel on I-S, right scapula) and from two CT subjects otherwise. Images are shown at 0\textdegree{} and cropped around the structures. These pairs illustrate the per-target differences of Fig.~\ref{fig:supp_sar_views_quant}b, whose intervals are mostly wide; they are not evidence on their own.}
    \label{fig:supp_sar_views_qual}
\end{figure*}

To see whether this average holds across structures, Fig.~\ref{fig:supp_sar_views_quant}b breaks it down by target for BiomedParse: each point is the mean difference over the matched pairs of one target, pooled over subjects, with its 95\% CI; only targets with at least $8$ pairs are shown, sorted by the difference.
The differences vary widely.
On L-R and P-A, most targets lie above zero, but some favor the other view (\eg, the right autochthon on L-R and the right upper lobe on P-A); on I-S, targets spread on both sides, from the small bowel, which favors the sagittal view, to the right scapula, which favors the coronal one. With only $8$ to $32$ pairs per target, the intervals are wide and most include zero, so the per-target differences cannot be told apart from no difference; taken together, however, the targets show that the average advantage of Fig.~\ref{fig:supp_sar_views_quant}a is shared by most of them on L-R and P-A rather than uniform across them.
Fig.~\ref{fig:supp_sar_views_qual} shows, for each axis, the two labeled targets at the ends of Fig.~\ref{fig:supp_sar_views_quant}b, which favor opposite views. For each target, the two queries name the same target, reference, and direction in the two views of the axis, and were selected for a large difference between them: BiomedParse behaves differently in the two views even when everything else in the relation is fixed, and which view it favors depends on the target. 
Beyond the matched elements, the two queries of a pair can differ in their phrasing, which may also contribute to the difference between views: the group noun sets the comparison set (Sec.~\ref{sec:comparison}), as for the right scapula, named as a shoulder girdle bone in the coronal query and as any body structure in the sagittal one, and the reference can be named with or without its side, as the 3rd rib in the axial query of the right autochthon.

The advantage of the axial view in Fig.~\ref{fig:grounding} of the main paper therefore does not come only from the structures each view shows: on average, it persists for the same relation between the same structures of the same subject. Its cause remains open. Matching fixes the structures, the subject, and hence the modality, and rotations are balanced within every view (Sec.~\ref{sec:stats}), but the views differ in their share of the training queries (Tab.~\ref{tab:stats}), and the advantage varies across targets. These results are consistent with the suggestion of the main paper that the difficulty of a relation depends on how the structures it involves are arranged in the slice, without isolating it.

\noindent
\textbf{Rotation Consistency.}\quad%
The \cat{SAR} and \cat{SIA} queries repeated on two rotations of the same slice (Sec.~\ref{sec:balancing}; 3,024 test pairs) measure whether a model answers the same question consistently when the image is rotated. A pair is consistent when the model is correct on both rotations or wrong on both (IoU $\geq 0.5$). Tab.~\ref{tab:supp_rotation_consistency} compares the share of consistent pairs after adaptation with the share expected if the two answers were independent with the same accuracy $p$, \ie, $p^2+(1-p)^2$. Every adapted model is consistent on $83.4$--$95.9\%$ of the pairs, $19$ to $41$ points above chance: it answers the rotated question as it answered the original one. Zero-shot, the comparison is uninformative, since every model is correct on at most $4.1\%$ of these queries.

\subsection{Adaptation Without Rotations}
\label{sec:supp_rotation_ablation}

\begin{figure}
    \centering
    \includegraphics[width=0.7\linewidth]{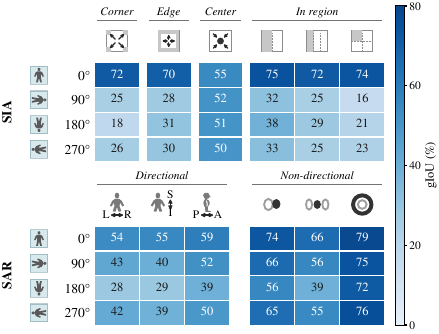}
    \caption{\textbf{Spatial grounding of BiomedParse adapted on 0\textdegree{} images only}: gIoU (\%) on target-present \cat{SIA} (top) and \cat{SAR} (bottom) queries (CT+MRI) per test image rotation (rows, clockwise) and sub-type (columns), as in Fig.~\ref{fig:grounding} of the main paper. Only the 0\textdegree{} row matches the training images; the other rows are rotations never seen during adaptation.}
    \label{fig:supp_rotation_ablation}
\end{figure}

Every slice of gRefMED is presented at four in-plane rotations (0\textdegree, 90\textdegree, 180\textdegree, and 270\textdegree, clockwise), and every query is placed on one of them (Sec.~\ref{sec:balancing}).
Across rotations, the anatomical frame turns with the image (Sec.~\ref{sec:orientation}), so the anatomical directions and the directions of the displayed image point to different sides: at 0\textdegree{} the anterior side is at the top of an axial image, at 180\textdegree{} at its bottom.
This ablation measures what the rotations contribute to adaptation and complements the spatial
grounding analysis of Fig.~\ref{fig:grounding} of the main paper and Tab.~\ref{tab:supp_grounding_models}.

\noindent
\textbf{Setup.}\quad%
We adapt BiomedParse, the best adapted model and the one analyzed in Fig.~\ref{fig:grounding}, and ReLA, the weakest, on the 0\textdegree{} images only, where the mapping between the two frames is the same on every image of a view. 
Since every query is placed on a single rotation, these images carry one quarter of the training queries, with all eight categories in the same shares.
Training follows the protocol of Sec.~\ref{sec:supp_training} and stops after 20\% of the full adaptation epoch. 
The reference is the checkpoint of the full adaptation saved at the same point, with $69.8\%$ gIoU for BiomedParse and $30.5\%$ for ReLA (Tab.~\ref{tab:supp_scaling}): both models see the same number of training samples, and the 0\textdegree{}-only model sees no query twice, since 20\% of the training set fits within its quarter.
Both models are tested on the whole test set, at all four rotations.

\noindent
\textbf{Results.}\quad%
Tab.~\ref{tab:supp_rotation_ablation} reports gIoU per test image rotation.
The reference varies by less than one point across rotations ($69.6$--$70.0\%$ for BiomedParse, $30.1$--$30.9\%$ for ReLA), so the four rotation subsets of the test set are comparable.
The 0\textdegree{}-only models match or beat it at 0\textdegree{} ($71.3\%$ and $40.7\%$) but fall well below it on rotated images ($52.3$--$59.1\%$ and $24.0$--$24.7\%$).
Since the mapping between the two frames is fixed
on every training image, 
these models cannot learn which frame an expression invokes and tie image positions to anatomical directions, a shortcut that breaks under rotation.
Fig.~\ref{fig:supp_rotation_ablation} breaks down the spatial queries of the 0\textdegree{}-only BiomedParse by sub-type and rotation; since this model matches the reference at 0\textdegree, the 0\textdegree{} row serves as the baseline.
Center and containment queries, whose answer does not depend on the orientation, lose little when averaged over the three rotated images (from $55\%$ to $51\%$ and from $79\%$ to $74\%$).
Orientation-dependent queries instead collapse: the other \cat{SIA} sub-types drop to $27\%$, against $64\%$, and directional \cat{SAR} relations fall the most at 180\textdegree, where the image is upside down (from $56\%$ to $32\%$). 
Rotations thus force the model to read the frame from the expression rather than from the layout of the image.

\subsection{Source-Domain Retention}
\label{sec:supp_retention}

Tab.~\ref{tab:supp_msd} tests whether adaptation to gRefMED preserves the segmentation capabilities of the three medical-domain models, BiomedParse, Medical SAM3, and UniBiomed, on the ten tasks of the Medical Segmentation Decathlon (MSD)~\cite{antonelli2022msd}, reporting mean 2D Dice before and after adaptation for every annotated label.
The targets differ in their relation to gRefMED: some are gRefMED classes (\eg, the liver, the spleen, the pancreas, and the prostate), some are finer than its annotations (the left atrium, part of the heart, which gRefMED annotates as a single structure; the hippocampus; and the prostate zones), and the rest are not annotated (the hepatic vessels and all lesions).
On gRefMED classes, the outcome largely depends on the starting point. Medical SAM3, weak on these targets zero-shot, improves the most (liver $22.8\%\rightarrow82.0\%$, pancreas $13.1\%\rightarrow66.6\%$, spleen $42.3\%\rightarrow63.5\%$); BiomedParse keeps the liver, the pancreas, and the prostate within $4.3$ points but loses $18.5$ points on the spleen; and UniBiomed loses on the liver ($-23.2$) and the prostate ($-13.0$) while gaining on the pancreas ($+10.0$).
Finer targets fare worse. The left atrium drops for BiomedParse ($47.0\%\rightarrow7.8\%$) and UniBiomed ($30.0\%\rightarrow9.1\%$), whereas Medical SAM3, poor on this target before adaptation, improves but remains low ($20.8\%$); a plausible explanation is that whole-heart supervision in gRefMED overrides the chamber-level distinction learned in pretraining. On the hippocampus, Medical SAM3 and UniBiomed fall to almost zero Dice, and on the prostate zones only Medical SAM3 gains, mostly on the transition zone ($+28.3$). The hepatic vessels stay below $13\%$ for every model.
Lesions show the largest losses. Medical SAM3 loses on every lesion label, including $20.1$ to $34.0$ points on brain tumors; UniBiomed loses $17.6$ to $34.2$ points on brain tumors; and BiomedParse loses $40.4$ points on liver tumors and $35.7$ on hepatic vessel tumors. BiomedParse is the exception on brain tumors, where it gains on every label but the edema,
and lung tumors stay below $11\%$ for every model, before and after adaptation. 
Overall, adaptation preserves or improves most of the organs that gRefMED annotates, but can erode finer structures and lesions, which it does not cover.

\begin{table*}[p]
    \centering
    \footnotesize
    \caption{\textbf{gIoU (\%) per query category, separately for CT and MRI}, zero-shot and after in-domain adaptation; the CT+MRI values are in Tab.~\ref{tab:results_category} of the main paper. For \cat{NTQ}, gIoU is the share of queries with an empty prediction, \ie, N-Acc. Best value per column and setting in bold.}
    \label{tab:supp_category_modality}
    \adjustbox{max width=\textwidth}{
    \begin{tabular}{@{}l *{16}{c}@{}}
\toprule
& \multicolumn{8}{c}{\textbf{CT}} & \multicolumn{8}{c}{\textbf{MRI}} \\
\cmidrule(lr){2-9}\cmidrule(l){10-17}
\textbf{Model} & \cat{DN} & \cat{KP} & \cat{SP} & \cat{G} & \cat{SAR} & \cat{SIA} & \cat{AP} & \cat{NTQ} & \cat{DN} & \cat{KP} & \cat{SP} & \cat{G} & \cat{SAR} & \cat{SIA} & \cat{AP} & \cat{NTQ} \\
\midrule
\rowcolor{fullft}
\multicolumn{17}{l}{\textit{Zero-shot}} \\
BiomedParse & \textbf{39.8} & \textbf{7.4} & 3.0 & \textbf{20.8} & 1.7 & 3.4 & \textbf{32.3} & 76.2 & \textbf{26.5} & 2.1 & 0.9 & \textbf{8.0} & 0.8 & 0.5 & \textbf{16.0} & 85.2 \\
Medical SAM3 & 3.7 & 1.8 & 2.6 & 6.1 & 2.1 & 2.4 & 5.2 & 52.3 & 3.2 & 1.2 & 1.4 & 3.3 & 1.6 & 2.2 & 4.4 & 52.2 \\
UniBiomed & 5.4 & 3.1 & 2.8 & 6.0 & \textbf{2.5} & 2.7 & 8.4 & 28.0 & 5.5 & \textbf{2.6} & 1.9 & 4.3 & 2.3 & 2.5 & 6.9 & 19.6 \\
ReLA & 1.6 & 1.1 & 4.4 & 5.2 & 1.7 & \textbf{5.4} & 3.3 & 45.6 & 2.2 & 1.8 & \textbf{2.9} & 5.4 & 2.0 & \textbf{6.2} & 4.6 & 39.9 \\
DeRIS & 2.1 & 1.7 & \textbf{4.9} & 6.7 & 2.3 & 4.2 & 3.7 & 30.5 & 2.5 & 2.0 & 2.6 & 6.0 & \textbf{2.6} & 5.4 & 4.4 & 32.2 \\
SAM3 & 1.0 & 0.0 & 0.0 & 0.3 & 0.0 & 0.0 & 0.3 & \textbf{99.7} & 0.6 & 0.0 & 0.0 & 0.1 & 0.0 & 0.1 & 0.1 & \textbf{99.4} \\
\midrule
\rowcolor{fullft}
\multicolumn{17}{l}{\textit{In-domain adaptation}} \\
BiomedParse & \textbf{74.2} & \textbf{75.8} & \textbf{73.4} & \textbf{84.5} & \textbf{71.3} & 76.2 & \textbf{83.1} & 91.3 & \textbf{64.6} & \textbf{63.9} & \textbf{50.5} & \textbf{67.1} & \textbf{63.8} & \textbf{61.8} & \textbf{71.6} & 83.5 \\
Medical SAM3 & 69.2 & 72.1 & 69.1 & 83.2 & 65.8 & \textbf{76.4} & 77.6 & 95.4 & 59.8 & 59.6 & 44.6 & 66.0 & 59.2 & 60.8 & 66.2 & 92.3 \\
UniBiomed & 46.3 & 49.7 & 49.9 & 63.9 & 46.1 & 54.1 & 64.8 & 85.9 & 43.0 & 42.2 & 30.3 & 46.6 & 42.7 & 43.8 & 54.7 & 83.7 \\
ReLA & 34.4 & 37.4 & 42.2 & 67.0 & 31.7 & 50.2 & 60.3 & 95.6 & 29.9 & 29.2 & 20.4 & 45.1 & 23.2 & 37.0 & 49.6 & \textbf{94.7} \\
DeRIS & 57.4 & 61.4 & 63.5 & 75.0 & 59.1 & 69.3 & 75.1 & \textbf{96.2} & 52.4 & 53.6 & 41.0 & 57.9 & 54.0 & 54.5 & 63.3 & 93.8 \\
SAM3 & 66.4 & 70.7 & 65.2 & 82.4 & 58.2 & 73.5 & 80.1 & 92.0 & 23.3 & 23.1 & 16.4 & 27.3 & 24.3 & 25.6 & 31.5 & 85.1 \\
\bottomrule
\end{tabular}

    }
    \vspace{6pt}
    \caption{\textbf{gIoU (\%) of the single-target queries per anatomical district of the target, zero-shot (ZS) and after in-domain adaptation (IDA)}. Single-target queries: \cat{DN}, \cat{KP}, \cat{SP}, \cat{SAR}, and \cat{SIA} queries with one ground-truth structure; Queries: their number in the test set. Best ZS and best IDA value per row in bold.}
    \label{tab:supp_district}
    \adjustbox{max width=\textwidth}{
    \begin{tabular}{@{}l r *{12}{c}@{}}
\toprule
\textbf{District} & \textbf{Queries} & \multicolumn{2}{c}{\textbf{BiomedParse}} & \multicolumn{2}{c}{\textbf{Medical SAM3}} & \multicolumn{2}{c}{\textbf{UniBiomed}} & \multicolumn{2}{c}{\textbf{ReLA}} & \multicolumn{2}{c}{\textbf{DeRIS}} & \multicolumn{2}{c}{\textbf{SAM3}} \\
\cmidrule(lr){3-4}\cmidrule(lr){5-6}\cmidrule(lr){7-8}\cmidrule(lr){9-10}\cmidrule(lr){11-12}\cmidrule(lr){13-14}
 & & ZS & IDA & ZS & IDA & ZS & IDA & ZS & IDA & ZS & IDA & ZS & IDA \\
\midrule
\rowcolor{fullft}
\multicolumn{14}{l}{\textit{CT}} \\
Head and neck & 12,467 & 10.9 & \textbf{75.8} & 4.8 & 72.7 & 0.7 & 57.0 & 9.0 & 54.2 & \textbf{11.9} & 65.5 & 0.3 & 70.6 \\
Thorax & 70,223 & \textbf{10.6} & \textbf{72.2} & 2.6 & 67.8 & 4.0 & 45.2 & 2.6 & 32.3 & 2.7 & 59.0 & 0.1 & 63.4 \\
Abdomen & 46,646 & \textbf{12.9} & \textbf{72.6} & 1.7 & 69.0 & 6.5 & 49.7 & 2.7 & 38.3 & 3.3 & 60.4 & 0.5 & 66.0 \\
Pelvis & 40,043 & \textbf{16.0} & \textbf{76.5} & 2.0 & 73.0 & 1.6 & 50.3 & 1.4 & 38.6 & 1.5 & 64.9 & 0.3 & 68.1 \\
Spine and back & 22,503 & \textbf{2.3} & \textbf{68.6} & 1.5 & 61.8 & 0.5 & 38.3 & 1.5 & 25.4 & 0.9 & 50.6 & 0.2 & 56.1 \\
Upper limb and shoulder & 15,076 & \textbf{20.0} & \textbf{79.3} & 1.6 & 76.5 & 0.3 & 55.2 & 0.6 & 51.4 & 0.6 & 69.0 & 0.3 & 75.9 \\
Lower limb & 4,993 & \textbf{14.0} & \textbf{85.9} & 8.9 & 84.5 & 3.9 & 69.7 & 3.7 & 70.4 & 3.4 & 81.0 & 0.2 & 81.4 \\
\rowcolor{fullft}
\multicolumn{14}{l}{\textit{MRI}} \\
Head and neck & 1,634 & 4.4 & 80.9 & 1.7 & \textbf{81.2} & 2.4 & 72.5 & 12.8 & 68.1 & \textbf{15.9} & 73.7 & 0.6 & 7.3 \\
Thorax & 9,910 & \textbf{9.0} & \textbf{68.9} & 5.0 & 63.1 & 4.8 & 48.6 & 3.6 & 36.7 & 3.4 & 57.9 & 0.5 & 28.3 \\
Abdomen & 22,879 & \textbf{8.5} & \textbf{58.1} & 2.0 & 53.5 & 5.8 & 38.6 & 3.3 & 25.5 & 3.8 & 48.9 & 0.3 & 33.6 \\
Pelvis & 17,142 & \textbf{7.0} & \textbf{56.1} & 0.7 & 52.5 & 1.0 & 33.3 & 1.3 & 20.9 & 1.2 & 45.8 & 0.0 & 10.6 \\
Spine and back & 10,539 & \textbf{9.6} & \textbf{65.5} & 0.6 & 60.6 & 0.8 & 43.8 & 1.5 & 27.8 & 1.3 & 55.9 & 0.0 & 19.9 \\
Upper limb and shoulder & 5,824 & \textbf{1.7} & \textbf{56.6} & 1.5 & 52.8 & 0.4 & 31.5 & 1.1 & 18.4 & 1.0 & 40.3 & 0.0 & 13.1 \\
Lower limb & 2,338 & \textbf{5.4} & \textbf{69.7} & 4.8 & 64.9 & 2.9 & 53.2 & 2.4 & 42.4 & 2.1 & 64.1 & 0.0 & 15.5 \\
\bottomrule
\end{tabular}

    }
    \vspace{6pt}
    \caption{\textbf{gIoU (\%) per sentence form} (Tab.~\ref{tab:forms}), CT+MRI, zero-shot and after in-domain adaptation. Range: difference between the best and the worst form.}
    \label{tab:supp_forms}
    \adjustbox{max width=\textwidth}{
    \begin{tabular}{@{}l r *{6}{c} @{\hspace{8pt}} *{6}{c}@{}}
\toprule
& & \multicolumn{6}{c}{\textbf{Zero-shot}} & \multicolumn{6}{c}{\textbf{In-domain adaptation}} \\
\cmidrule(lr){3-8}\cmidrule(l){9-14}
\textbf{Form} & \textbf{Queries} & \shortstack{Biomed-\\Parse} & \shortstack{Medical\\SAM3} & \shortstack{Uni-\\Biomed} & ReLA & DeRIS & SAM3 & \shortstack{Biomed-\\Parse} & \shortstack{Medical\\SAM3} & \shortstack{Uni-\\Biomed} & ReLA & DeRIS & SAM3 \\
\midrule
Imperative & 133{,}723 & 22.0 & 8.6 & 6.7 & 8.1 & 7.2 & 12.1 & 75.2 & 72.4 & 54.5 & 48.4 & 66.2 & 62.5 \\
Question & 61{,}399 & 21.9 & 9.4 & 7.0 & 8.3 & 6.4 & 11.9 & 75.3 & 72.4 & 54.9 & 48.4 & 66.2 & 62.6 \\
Bare noun phrase & 62{,}242 & 22.1 & 8.7 & 6.7 & 8.8 & 6.9 & 12.3 & 75.4 & 72.6 & 54.4 & 48.2 & 66.4 & 62.5 \\
Polite request & 43{,}969 & 22.1 & 9.5 & 7.0 & 8.8 & 6.8 & 11.9 & 75.2 & 72.4 & 54.8 & 48.4 & 66.1 & 62.6 \\
Coordinated verbs & 30{,}591 & 22.0 & 8.6 & 6.8 & 4.6 & 5.8 & 12.0 & 75.2 & 72.4 & 54.7 & 48.0 & 66.0 & 62.3 \\
Passive & 26{,}491 & 22.0 & 8.7 & 7.1 & 8.0 & 6.6 & 11.9 & 75.3 & 72.4 & 54.7 & 48.5 & 66.1 & 62.6 \\
\q{I need} & 22{,}159 & 22.4 & 9.4 & 7.3 & 8.5 & 6.6 & 12.1 & 75.2 & 72.0 & 54.7 & 48.3 & 66.4 & 62.4 \\
Topicalized & 13{,}415 & 21.3 & 9.7 & 6.6 & 6.9 & 6.6 & 11.7 & 75.0 & 72.0 & 54.2 & 48.4 & 65.7 & 62.4 \\
Embedded question & 13{,}120 & 21.5 & 9.9 & 7.0 & 7.2 & 6.1 & 11.7 & 74.9 & 72.0 & 54.3 & 47.6 & 65.8 & 62.0 \\
\q{Among} & 13{,}430 & 22.7 & 9.2 & 7.2 & 7.5 & 7.5 & 12.3 & 75.0 & 72.8 & 55.3 & 48.0 & 66.4 & 61.8 \\
Cleft & 13{,}144 & 21.5 & 9.1 & 6.6 & 8.1 & 6.4 & 12.0 & 75.1 & 72.2 & 54.9 & 47.8 & 66.3 & 62.6 \\
Fronted & 8{,}711 & 22.3 & 8.8 & 6.8 & 8.1 & 6.9 & 12.0 & 74.1 & 71.8 & 53.8 & 47.0 & 66.0 & 61.9 \\
\midrule
\textit{Range} & & \textit{1.4} & \textit{1.3} & \textit{0.7} & \textit{4.2} & \textit{1.7} & \textit{0.6} & \textit{1.3} & \textit{1.0} & \textit{1.5} & \textit{1.5} & \textit{0.6} & \textit{0.8} \\
\bottomrule
\end{tabular}

    }
\end{table*}

\begin{table*}[p]
    \centering
    \scriptsize
    \caption{\textbf{gIoU (\%) per structure and single-target category} for BiomedParse and DeRIS, after in-domain adaptation. Rows are the 69 structures (counted per modality) with at least 100 test queries in each of the five categories, so each row compares categories on the same structure. Lowest category per model in bold.}
    \label{tab:supp_target_category}
    \adjustbox{max width=\textwidth}{
    \begin{tabular}{@{}l l *{5}{c} @{\hspace{10pt}} *{5}{c}@{}}
\toprule
& & \multicolumn{5}{c}{\textbf{BiomedParse}} & \multicolumn{5}{c}{\textbf{DeRIS}} \\
\cmidrule(lr){3-7}\cmidrule(l){8-12}
\textbf{District} & \textbf{Structure} & \cat{DN} & \cat{KP} & \cat{SP} & \cat{SAR} & \cat{SIA} & \cat{DN} & \cat{KP} & \cat{SP} & \cat{SAR} & \cat{SIA} \\
\midrule
\rowcolor{fullft}
\multicolumn{12}{@{}l}{\textit{CT}} \\
Abdomen & Colon & 69.2 & \textbf{61.9} & 67.0 & 69.8 & 70.6 & 55.3 & \textbf{51.1} & 58.9 & 60.1 & 61.2 \\
 & Duodenum & 60.9 & 59.7 & 45.2 & \textbf{44.3} & 45.7 & 41.7 & 41.3 & \textbf{27.2} & 33.1 & 33.4 \\
 & Inferior vena cava & 76.9 & 73.4 & 71.2 & 63.6 & \textbf{48.9} & 56.4 & 53.8 & 51.3 & 42.9 & \textbf{39.1} \\
 & Kidney, left & 85.3 & 85.5 & \textbf{61.9} & 81.0 & 78.5 & 77.3 & 78.5 & \textbf{56.0} & 75.9 & 78.9 \\
 & Kidney, right & 84.4 & 84.9 & \textbf{68.4} & 78.1 & 81.5 & 75.3 & 75.7 & \textbf{56.3} & 74.9 & 78.5 \\
 & Liver & 87.9 & \textbf{79.3} & 89.9 & 86.1 & 87.8 & 80.1 & \textbf{70.5} & 85.7 & 78.7 & 83.2 \\
 & Pancreas & 68.7 & 68.6 & 58.5 & \textbf{51.2} & 63.5 & 48.6 & 47.3 & \textbf{29.3} & 45.4 & 46.6 \\
 & Small bowel & 63.1 & \textbf{54.8} & 63.9 & 60.4 & 58.6 & 47.9 & \textbf{43.4} & 52.1 & 50.8 & 52.6 \\
 & Spleen & 85.5 & 84.0 & \textbf{83.5} & 83.8 & 87.1 & 76.9 & 74.6 & 76.2 & \textbf{72.4} & 79.8 \\
 & Stomach & 79.6 & 74.8 & \textbf{71.5} & 76.0 & 76.8 & 66.9 & 60.0 & \textbf{55.9} & 61.9 & 67.1 \\
Head and neck & Brain & 88.9 & 88.4 & 88.5 & 91.5 & \textbf{87.1} & 84.3 & \textbf{83.6} & 84.1 & 88.2 & 86.0 \\
 & Skull & 73.3 & 75.0 & 74.8 & 78.0 & \textbf{67.5} & \textbf{65.9} & 67.4 & 66.9 & 70.9 & 67.7 \\
Lower limb & Femur, left & 88.7 & 89.1 & \textbf{83.4} & 87.7 & 86.0 & \textbf{80.1} & 83.9 & 81.6 & 84.5 & 82.5 \\
 & Femur, right & 85.5 & 87.1 & \textbf{80.9} & 82.4 & 85.7 & 78.6 & 82.3 & \textbf{75.2} & 80.6 & 80.8 \\
Pelvis & Gluteus maximus, left & 86.1 & 84.0 & \textbf{78.6} & 81.7 & 84.5 & 79.9 & 76.9 & \textbf{73.9} & 80.3 & 79.2 \\
 & Gluteus maximus, right & 86.8 & 85.4 & \textbf{76.0} & 83.3 & 86.2 & 79.1 & 78.5 & \textbf{71.1} & 78.7 & 80.3 \\
 & Gluteus medius, left & 79.0 & 79.6 & 71.4 & \textbf{69.4} & 79.7 & 65.0 & 70.5 & 63.2 & \textbf{55.4} & 71.6 \\
 & Gluteus medius, right & 78.9 & 81.3 & 74.0 & \textbf{65.3} & 79.4 & 63.8 & 71.8 & 62.7 & \textbf{54.4} & 70.1 \\
 & Hip, left & 87.3 & 89.0 & 79.8 & \textbf{78.7} & 85.0 & 78.8 & 82.4 & \textbf{72.0} & 75.2 & 80.4 \\
 & Hip, right & 87.0 & 88.7 & 80.5 & \textbf{76.1} & 83.5 & 76.5 & 82.1 & \textbf{71.4} & 74.0 & 79.6 \\
 & Iliac artery, left & 72.7 & 71.2 & \textbf{44.9} & 68.1 & 70.3 & 50.2 & 49.0 & \textbf{26.8} & 45.0 & 50.7 \\
 & Iliac artery, right & 70.8 & 70.5 & \textbf{53.7} & 67.6 & 66.4 & 47.1 & 47.3 & \textbf{26.4} & 44.3 & 47.4 \\
 & Iliac vena, left & 74.0 & 74.3 & \textbf{57.9} & 69.1 & 74.1 & 48.4 & 50.4 & \textbf{25.6} & 48.0 & 50.9 \\
 & Iliac vena, right & 71.3 & 72.2 & \textbf{58.6} & 68.4 & 69.7 & 47.3 & 46.9 & \textbf{30.5} & 48.4 & 52.1 \\
 & Iliopsoas, left & 82.3 & 80.7 & \textbf{68.5} & 80.6 & 78.6 & 71.9 & 69.7 & \textbf{55.4} & 71.0 & 69.1 \\
 & Iliopsoas, right & 82.6 & 82.1 & \textbf{55.6} & 78.8 & 67.4 & 71.0 & 69.9 & \textbf{54.4} & 69.0 & 67.7 \\
 & Sacrum & 84.2 & 82.6 & 81.2 & \textbf{78.3} & 80.0 & 74.4 & 72.7 & \textbf{70.6} & 71.0 & 74.2 \\
 & Urinary bladder & 77.2 & 76.0 & 75.2 & 74.2 & \textbf{74.2} & 69.4 & 67.8 & \textbf{66.3} & 69.8 & 69.8 \\
Spine and back & Autochthon, left & 78.6 & 83.5 & \textbf{67.1} & 73.9 & 75.1 & 67.0 & 74.0 & \textbf{57.9} & 60.9 & 68.4 \\
 & Autochthon, right & 79.3 & 82.9 & \textbf{67.6} & 76.3 & 71.5 & 65.4 & 72.1 & \textbf{58.6} & 65.7 & 63.3 \\
 & Spinal cord & 84.9 & 84.3 & \textbf{71.1} & 73.7 & 76.1 & 72.2 & 71.6 & \textbf{60.5} & 62.1 & 65.2 \\
Thorax & Aorta & 83.5 & 84.1 & \textbf{73.2} & 78.5 & 81.2 & 69.6 & 72.5 & \textbf{55.7} & 65.5 & 68.3 \\
 & Costal cartilages & 70.8 & 68.1 & 72.7 & \textbf{44.3} & 70.7 & 52.1 & 48.7 & 57.4 & \textbf{37.9} & 53.3 \\
 & Esophagus & 71.7 & 72.0 & \textbf{57.2} & 61.3 & 64.2 & 48.2 & 51.2 & \textbf{34.1} & 40.2 & 40.1 \\
 & Heart & 81.5 & 80.0 & \textbf{72.2} & 74.4 & 83.8 & 74.1 & 71.0 & \textbf{66.3} & 71.0 & 76.9 \\
 & Lung lower lobe, left & 79.6 & 77.6 & 76.1 & \textbf{74.4} & 80.9 & 77.3 & 75.7 & 76.0 & \textbf{66.2} & 81.2 \\
 & Lung lower lobe, right & 79.0 & 76.6 & \textbf{75.5} & 77.9 & 80.9 & 74.7 & 74.1 & 78.0 & \textbf{70.4} & 84.9 \\
 & Lung middle lobe, right & 70.1 & 69.7 & \textbf{66.8} & 67.0 & 70.4 & 64.9 & 67.5 & 66.1 & \textbf{64.9} & 73.8 \\
 & Lung upper lobe, left & 77.7 & \textbf{76.1} & 78.8 & 80.5 & 84.5 & 73.5 & \textbf{73.0} & 77.2 & 77.7 & 84.8 \\
 & Lung upper lobe, right & 79.5 & 78.6 & \textbf{76.5} & 79.7 & 85.3 & 73.3 & 74.0 & 73.9 & \textbf{71.9} & 84.8 \\
 & Trachea & 81.3 & 80.4 & 77.4 & \textbf{70.2} & 75.4 & 71.7 & 70.9 & 65.2 & \textbf{61.5} & 67.9 \\
Upper limb and shoulder & Clavicula, left & 80.8 & 81.6 & 73.0 & \textbf{63.9} & 71.7 & 68.0 & 71.2 & \textbf{63.9} & 64.4 & 64.5 \\
 & Clavicula, right & 79.9 & 81.5 & 74.3 & 71.4 & \textbf{70.1} & 67.8 & 71.1 & 64.2 & 63.5 & \textbf{62.5} \\
 & Scapula, left & 80.0 & 80.6 & 76.4 & \textbf{70.2} & 77.7 & 64.9 & 68.9 & 65.9 & \textbf{63.1} & 68.3 \\
 & Scapula, right & 77.7 & 78.5 & 73.7 & \textbf{65.0} & 77.9 & 64.8 & 67.4 & 64.6 & \textbf{61.4} & 67.1 \\
\midrule
\rowcolor{fullft}
\multicolumn{12}{@{}l}{\textit{MRI}} \\
Abdomen & Colon & 54.8 & 48.5 & \textbf{42.9} & 50.5 & 43.5 & 46.0 & 41.9 & \textbf{36.3} & 40.2 & 37.4 \\
 & Duodenum & 48.9 & 49.2 & \textbf{30.0} & 32.2 & 32.7 & 32.2 & 34.4 & \textbf{24.3} & 27.8 & 27.1 \\
 & Kidney, left & 78.3 & 78.1 & \textbf{41.3} & 74.8 & 70.4 & 68.9 & 69.5 & \textbf{32.3} & 65.0 & 64.9 \\
 & Kidney, right & 76.3 & 76.1 & \textbf{39.5} & 73.8 & 73.0 & 65.6 & 70.0 & \textbf{40.4} & 64.2 & 64.9 \\
 & Liver & 76.9 & \textbf{69.5} & 73.7 & 76.2 & 74.1 & 70.6 & \textbf{65.8} & 69.2 & 70.9 & 68.7 \\
 & Pancreas & 48.7 & 48.3 & \textbf{32.4} & 44.4 & 54.9 & 35.0 & 37.0 & \textbf{13.0} & 37.1 & 39.3 \\
 & Small bowel & 45.1 & 38.8 & 35.8 & 36.5 & \textbf{32.2} & 39.5 & 32.8 & 32.5 & \textbf{31.7} & 31.8 \\
 & Spleen & 74.8 & 76.0 & 74.4 & \textbf{68.2} & 78.5 & 67.1 & 68.9 & 67.9 & \textbf{58.8} & 71.0 \\
 & Stomach & 66.9 & 63.7 & \textbf{57.3} & 64.0 & 62.4 & 53.4 & 46.3 & \textbf{44.2} & 48.9 & 48.8 \\
Lower limb & Femur, left & 71.0 & 71.2 & \textbf{61.7} & 68.4 & 70.1 & 63.6 & 65.6 & 60.9 & \textbf{60.6} & 67.2 \\
 & Femur, right & 74.8 & 74.4 & \textbf{53.2} & 70.8 & 72.4 & 66.0 & 67.0 & \textbf{52.4} & 60.6 & 68.5 \\
Pelvis & Gluteus maximus, left & 66.0 & 66.2 & \textbf{45.2} & 60.7 & 65.7 & 62.8 & 64.1 & \textbf{40.4} & 64.7 & 65.0 \\
 & Gluteus maximus, right & 64.2 & 64.9 & \textbf{47.7} & 60.7 & 65.7 & 61.3 & 64.3 & \textbf{43.8} & 62.6 & 63.0 \\
 & Hip, left & 65.9 & 66.3 & \textbf{22.3} & 54.5 & 63.9 & 52.4 & 49.9 & \textbf{19.7} & 42.8 & 59.7 \\
 & Hip, right & 65.8 & 66.1 & \textbf{27.2} & 56.1 & 63.8 & 50.5 & 49.9 & \textbf{20.4} & 48.4 & 56.7 \\
 & Iliopsoas, left & 70.1 & 68.1 & \textbf{32.8} & 67.5 & 63.5 & 62.1 & 59.8 & \textbf{20.4} & 58.7 & 53.6 \\
 & Iliopsoas, right & 68.4 & 69.2 & \textbf{31.4} & 66.9 & 39.5 & 58.9 & 60.1 & \textbf{23.8} & 60.6 & 36.8 \\
 & Sacrum & 55.4 & 55.6 & 52.2 & 49.7 & \textbf{48.2} & 45.8 & 45.4 & \textbf{41.1} & 47.9 & 46.2 \\
 & Urinary bladder & 61.5 & 62.8 & \textbf{55.1} & 66.7 & 56.3 & 54.9 & 57.0 & 46.6 & 51.6 & \textbf{43.2} \\
Thorax & Aorta & 72.6 & 75.7 & \textbf{55.3} & 67.5 & 66.5 & 60.1 & 65.3 & \textbf{37.6} & 55.5 & 49.8 \\
 & Esophagus & 52.7 & 55.8 & 41.4 & 54.0 & \textbf{36.0} & 36.7 & 39.4 & 26.0 & 38.3 & \textbf{18.7} \\
 & Heart & 66.5 & 65.1 & \textbf{45.6} & 59.2 & 65.0 & 56.9 & 55.2 & \textbf{40.5} & 53.5 & 58.7 \\
 & Lung, left & 80.2 & 79.5 & \textbf{63.4} & 79.0 & 77.0 & 70.2 & 73.4 & \textbf{55.6} & 66.5 & 67.3 \\
 & Lung, right & 81.0 & 79.8 & \textbf{67.2} & 77.4 & 80.0 & 71.7 & 75.2 & \textbf{60.8} & 64.3 & 71.2 \\
\bottomrule
\end{tabular}

    }
\end{table*}

\begin{table*}[p]
    \centering
    \footnotesize
    \caption{\textbf{Values of Fig.~\ref{fig:expression} of the main paper, zero-shot and after in-domain adaptation (CT+MRI unless stated)}. (a) N-Acc (\%) for each \cat{NTQ} sub-type, with the number of queries. (b) gIoU (\%) of two categories on queries that refer to the same structure (\cat{AP} and \cat{G}: the same group) on the same slice, with the number of pairs, and their difference $\Delta$ (first minus second category, in points; positive: the first is easier) on CT+MRI, CT, and MRI.}
    \label{tab:supp_expression_values}
    \adjustbox{max width=\textwidth}{
    \begin{tabular}{@{}l *{12}{c}@{}}
\toprule
 & \multicolumn{6}{c}{\textbf{Zero-shot}} & \multicolumn{6}{c}{\textbf{In-domain adaptation}} \\
\cmidrule(lr){2-7}\cmidrule(l){8-13}
 & \shortstack{Biomed-\\Parse} & \shortstack{Medical\\SAM3} & \shortstack{Uni-\\Biomed} & ReLA & DeRIS & SAM3 & \shortstack{Biomed-\\Parse} & \shortstack{Medical\\SAM3} & \shortstack{Uni-\\Biomed} & ReLA & DeRIS & SAM3 \\
\midrule
\rowcolor{fullft}
\multicolumn{13}{@{}l}{\textit{(a) N-Acc (\%) of no-target queries by sub-type, CT+MRI}} \\
Name \,\textit{\scriptsize(7{,}880)} & 95.3 & 47.2 & 25.7 & 35.6 & 22.1 & 99.7 & 88.8 & 91.4 & 80.2 & 94.4 & 93.1 & 85.8 \\
Name with side \,\textit{\scriptsize(5{,}254)} & 80.0 & 47.2 & 27.3 & 52.2 & 25.7 & 99.4 & 63.5 & 80.4 & 58.2 & 85.9 & 86.9 & 76.6 \\
Knowledge \,\textit{\scriptsize(7{,}880)} & 88.1 & 62.3 & 20.8 & 44.1 & 40.7 & 99.8 & 84.5 & 90.8 & 75.2 & 93.1 & 91.0 & 81.9 \\
Any member \,\textit{\scriptsize(10{,}507)} & 95.2 & 48.0 & 37.3 & 38.1 & 26.4 & 99.6 & 95.9 & 98.3 & 90.6 & 97.1 & 97.8 & 93.7 \\
All members \,\textit{\scriptsize(5{,}254)} & 95.0 & 51.7 & 28.5 & 36.1 & 25.9 & 99.4 & 93.6 & 97.3 & 85.9 & 95.7 & 97.6 & 92.4 \\
Anatomical relation \,\textit{\scriptsize(7{,}880)} & 41.4 & 58.4 & 16.2 & 55.0 & 29.1 & 99.6 & 94.3 & 99.0 & 98.9 & 98.8 & 99.7 & 97.0 \\
Image position \,\textit{\scriptsize(7{,}881)} & 54.6 & 50.5 & 23.1 & 49.9 & 44.6 & 99.8 & 95.3 & 99.8 & 98.0 & 99.2 & 99.9 & 99.4 \\
\midrule
\rowcolor{fullft}
\multicolumn{13}{@{}l}{\textit{(b) gIoU (\%) of two categories on the same structure (\cat{AP}, \cat{G}: group) and slice}} \\
\addlinespace[1pt]
\cat{DN} \,\textit{\scriptsize(7{,}629 pairs)} & 31.1 & 2.8 & 4.9 & 1.0 & 1.2 & 0.4 & 65.8 & 58.9 & 36.8 & 15.6 & 47.6 & 44.0 \\
\cat{KP} & 6.0 & 1.0 & 2.7 & 0.9 & 1.1 & 0.0 & 65.7 & 59.5 & 37.8 & 16.1 & 49.2 & 44.5 \\
\quad $\Delta$ CT+MRI \,\textit{\scriptsize(7{,}629)} & $+25.1$ & $+1.8$ & $+2.2$ & $+0.1$ & $+0.2$ & $+0.4$ & $+0.1$ & $-0.6$ & $-1.0$ & $-0.5$ & $-1.6$ & $-0.6$ \\
\quad $\Delta$ CT \,\textit{\scriptsize(4{,}544)} & $+29.3$ & $+1.6$ & $+1.6$ & $0.0$ & $0.0$ & $+0.4$ & $0.0$ & $+0.3$ & $-1.5$ & $-1.0$ & $-0.5$ & $-0.6$ \\
\quad $\Delta$ MRI \,\textit{\scriptsize(3{,}085)} & $+19.0$ & $+2.1$ & $+3.0$ & $+0.3$ & $+0.4$ & $+0.4$ & $+0.1$ & $-1.8$ & $-0.4$ & $+0.2$ & $-3.3$ & $-0.5$ \\
\addlinespace[1pt]
\cat{KP} \,\textit{\scriptsize(6{,}189 pairs)} & 4.2 & 2.0 & 2.3 & 2.6 & 3.6 & 0.0 & 67.9 & 62.9 & 45.8 & 35.3 & 57.1 & 46.0 \\
\cat{SP} & 0.9 & 2.3 & 1.6 & 3.8 & 4.1 & 0.0 & 60.6 & 53.5 & 37.6 & 28.2 & 49.0 & 37.8 \\
\quad $\Delta$ CT+MRI \,\textit{\scriptsize(6{,}189)} & $+3.3$ & $-0.3$ & $+0.7$ & $-1.1$ & $-0.6$ & $0.0$ & $+7.3$ & $+9.4$ & $+8.2$ & $+7.1$ & $+8.1$ & $+8.2$ \\
\quad $\Delta$ CT \,\textit{\scriptsize(3{,}018)} & $+5.0$ & $-0.3$ & $+0.9$ & $-1.7$ & $-1.0$ & $0.0$ & $+4.7$ & $+7.2$ & $+6.8$ & $+6.9$ & $+5.0$ & $+10.1$ \\
\quad $\Delta$ MRI \,\textit{\scriptsize(3{,}171)} & $+1.7$ & $-0.3$ & $+0.5$ & $-0.6$ & $-0.1$ & $0.0$ & $+9.8$ & $+11.5$ & $+9.5$ & $+7.2$ & $+11.1$ & $+6.4$ \\
\addlinespace[1pt]
\cat{SIA} \,\textit{\scriptsize(3{,}344 pairs)} & 3.2 & 3.4 & 4.7 & 6.9 & 6.1 & 0.0 & 75.3 & 74.1 & 54.5 & 50.1 & 68.1 & 65.3 \\
\cat{SAR} & 1.8 & 3.2 & 3.2 & 2.5 & 3.8 & 0.0 & 73.7 & 68.9 & 52.8 & 41.5 & 64.9 & 58.6 \\
\quad $\Delta$ CT+MRI \,\textit{\scriptsize(3{,}344)} & $+1.3$ & $+0.2$ & $+1.4$ & $+4.3$ & $+2.3$ & $0.0$ & $+1.6$ & $+5.2$ & $+1.7$ & $+8.6$ & $+3.2$ & $+6.7$ \\
\quad $\Delta$ CT \,\textit{\scriptsize(2{,}482)} & $+1.8$ & $+0.3$ & $+1.4$ & $+4.4$ & $+2.3$ & $0.0$ & $+1.9$ & $+6.1$ & $+2.1$ & $+8.9$ & $+3.8$ & $+7.1$ \\
\quad $\Delta$ MRI \,\textit{\scriptsize(862)} & $-0.1$ & $-0.2$ & $+1.5$ & $+4.1$ & $+2.2$ & $-0.1$ & $+1.0$ & $+2.7$ & $+0.5$ & $+7.6$ & $+1.5$ & $+5.7$ \\
\addlinespace[1pt]
\cat{AP} \,\textit{\scriptsize(11{,}655 pairs)} & 24.9 & 4.5 & 7.2 & 2.9 & 3.6 & 0.4 & 78.5 & 72.7 & 58.8 & 51.1 & 68.8 & 61.4 \\
\cat{G} & 15.5 & 3.5 & 5.0 & 3.8 & 4.6 & 0.2 & 78.4 & 76.4 & 55.5 & 53.6 & 67.5 & 61.1 \\
\quad $\Delta$ CT+MRI \,\textit{\scriptsize(11{,}655)} & $+9.4$ & $+1.0$ & $+2.2$ & $-0.9$ & $-1.1$ & $+0.2$ & $+0.1$ & $-3.8$ & $+3.3$ & $-2.4$ & $+1.3$ & $+0.3$ \\
\quad $\Delta$ CT \,\textit{\scriptsize(7{,}907)} & $+11.7$ & $+1.1$ & $+2.6$ & $-1.0$ & $-1.1$ & $+0.3$ & $-0.2$ & $-3.6$ & $+3.4$ & $-3.1$ & $+1.3$ & $-0.7$ \\
\quad $\Delta$ MRI \,\textit{\scriptsize(3{,}748)} & $+4.5$ & $+0.8$ & $+1.3$ & $-0.6$ & $-0.9$ & $+0.1$ & $+0.8$ & $-4.1$ & $+3.2$ & $-0.9$ & $+1.3$ & $+2.3$ \\
\bottomrule
\end{tabular}

    }
    \vspace{8pt}
    \caption{\textbf{Spatial grounding of every model after in-domain adaptation} (Fig.~\ref{fig:grounding} of the main paper shows BiomedParse): gIoU (\%) on target-present \cat{SIA} and \cat{SAR} queries (CT+MRI) per view and sub-type. L-R, I-S, P-A: directional relations along each anatomical axis. Dashes: axis not in-plane.}
    \label{tab:supp_grounding_models}
    \adjustbox{max width=\textwidth}{
    \begin{tabular}{@{}l l *{12}{c}@{}}
\toprule
& & \multicolumn{6}{c}{\cat{SIA}} & \multicolumn{6}{c}{\cat{SAR}} \\
\cmidrule(lr){3-8}\cmidrule(l){9-14}
\textbf{Model} & \textbf{View} & Corner & Edge & Center & Half & Third & Quadrant & L-R & I-S & P-A & Closest & Between & Containment \\
\midrule
BiomedParse & Coronal & 79.7 & 70.1 & 62.3 & 77.0 & 73.0 & 78.5 & 59.7 & 64.7 & -- & 76.4 & 66.6 & 81.4 \\
 & Axial & 74.9 & 77.4 & 68.5 & 79.6 & 76.9 & 76.7 & 69.1 & -- & 72.4 & 78.3 & 75.6 & 80.5 \\
 & Sagittal & 76.3 & 75.1 & 67.6 & 73.5 & 72.0 & 68.2 & -- & 66.3 & 64.8 & 80.7 & 68.5 & 80.3 \\
\midrule
Medical SAM3 & Coronal & 78.0 & 69.4 & 67.5 & 75.2 & 71.6 & 80.3 & 55.0 & 58.5 & -- & 75.1 & 63.8 & 80.8 \\
 & Axial & 74.1 & 76.3 & 67.0 & 79.4 & 76.8 & 78.3 & 64.6 & -- & 65.3 & 75.3 & 71.0 & 79.2 \\
 & Sagittal & 76.2 & 74.3 & 72.6 & 73.9 & 71.7 & 70.5 & -- & 57.9 & 57.7 & 78.5 & 60.5 & 77.0 \\
\midrule
UniBiomed & Coronal & 57.5 & 45.7 & 42.2 & 54.6 & 51.4 & 60.6 & 39.3 & 35.5 & -- & 56.7 & 41.7 & 68.0 \\
 & Axial & 57.3 & 58.5 & 46.8 & 61.3 & 60.3 & 54.6 & 48.1 & -- & 47.8 & 56.4 & 52.8 & 63.1 \\
 & Sagittal & 54.9 & 50.5 & 50.3 & 42.9 & 48.1 & 37.9 & -- & 37.7 & 37.5 & 59.8 & 37.5 & 63.3 \\
\midrule
ReLA & Coronal & 56.4 & 39.8 & 32.5 & 51.3 & 46.2 & 61.3 & 20.9 & 19.3 & -- & 52.5 & 24.1 & 70.9 \\
 & Axial & 60.0 & 57.7 & 35.7 & 56.1 & 55.3 & 59.8 & 23.6 & -- & 27.8 & 48.7 & 28.7 & 54.8 \\
 & Sagittal & 56.1 & 46.3 & 45.1 & 38.7 & 44.7 & 52.0 & -- & 23.0 & 26.6 & 58.3 & 22.2 & 66.5 \\
\midrule
DeRIS & Coronal & 72.3 & 59.4 & 57.4 & 66.0 & 63.6 & 68.3 & 49.2 & 48.4 & -- & 68.6 & 51.2 & 74.3 \\
 & Axial & 71.5 & 72.9 & 62.2 & 73.8 & 72.7 & 69.2 & 58.6 & -- & 60.7 & 70.5 & 65.1 & 73.5 \\
 & Sagittal & 71.0 & 66.2 & 64.2 & 57.9 & 64.6 & 57.3 & -- & 52.1 & 54.8 & 73.9 & 51.6 & 71.4 \\
\midrule
SAM3 & Coronal & 72.3 & 56.0 & 53.2 & 64.8 & 62.7 & 67.5 & 42.8 & 41.0 & -- & 62.7 & 49.0 & 76.4 \\
 & Axial & 58.3 & 64.0 & 55.4 & 62.3 & 63.9 & 65.7 & 47.5 & -- & 45.6 & 65.0 & 58.3 & 75.2 \\
 & Sagittal & 74.4 & 70.0 & 66.6 & 70.5 & 68.3 & 62.4 & -- & 48.5 & 52.2 & 76.0 & 53.8 & 74.3 \\
\bottomrule
\end{tabular}

    }
\end{table*}

\begin{table}[p]
    \centering
    \footnotesize
    \captionsetup{skip=3pt}
\renewcommand{\arraystretch}{0.9}

    \setlength{\tabcolsep}{2pt}
    \caption{\textbf{Values of Fig.~\ref{fig:scaling} of the main paper: test gIoU and cIoU (\%, CT+MRI) of each model} at the checkpoints saved every 10\% of the single adaptation epoch, \ie, after training on $10\%, 20\%, \dots, 100\%$ of the gRefMED training set.}
    \label{tab:supp_scaling}
    \adjustbox{max width=\linewidth, max totalheight=0.30\textheight}{\begin{tabular}{@{}l *{10}{c}@{}}
\toprule
& \multicolumn{10}{c}{\textbf{Fraction of the adaptation epoch (\%)}} \\
\cmidrule(l){2-11}
\textbf{Model} & 10 & 20 & 30 & 40 & 50 & 60 & 70 & 80 & 90 & 100 \\
\midrule
\rowcolor{fullft}
\multicolumn{11}{@{}l}{\textit{gIoU (\%)}} \\
BiomedParse & 64.6 & 69.8 & 71.6 & 72.4 & 73.3 & 73.5 & 74.0 & 74.7 & 74.8 & 75.2 \\
Medical SAM3 & 63.9 & 62.3 & 62.8 & 69.9 & 70.2 & 71.0 & 71.5 & 72.0 & 72.6 & 72.4 \\
UniBiomed & 36.6 & 43.5 & 47.2 & 48.8 & 50.6 & 51.0 & 52.8 & 53.4 & 54.4 & 54.6 \\
ReLA & 24.4 & 30.5 & 34.1 & 38.2 & 38.3 & 41.1 & 46.1 & 47.9 & 49.3 & 48.3 \\
DeRIS & 45.1 & 56.2 & 59.6 & 61.6 & 62.8 & 63.3 & 65.2 & 64.9 & 66.0 & 66.2 \\
SAM3 & 43.3 & 50.9 & 54.6 & 57.8 & 57.9 & 58.9 & 60.4 & 61.3 & 62.3 & 62.5 \\
\midrule
\rowcolor{fullft}
\multicolumn{11}{@{}l}{\textit{cIoU (\%)}} \\
BiomedParse & 64.9 & 71.3 & 73.3 & 74.4 & 75.3 & 75.5 & 75.4 & 76.6 & 76.5 & 77.1 \\
Medical SAM3 & 66.7 & 63.9 & 64.0 & 72.3 & 72.3 & 73.6 & 74.0 & 74.1 & 74.9 & 74.9 \\
UniBiomed & 44.1 & 50.0 & 53.8 & 55.5 & 57.3 & 58.0 & 59.6 & 59.7 & 60.8 & 61.4 \\
ReLA & 35.2 & 42.7 & 47.6 & 51.8 & 53.5 & 55.8 & 59.8 & 61.6 & 62.9 & 63.3 \\
DeRIS & 50.9 & 62.6 & 65.7 & 67.0 & 68.1 & 69.1 & 69.5 & 69.5 & 71.1 & 71.4 \\
SAM3 & 35.6 & 44.6 & 47.1 & 48.4 & 48.1 & 49.4 & 50.9 & 50.7 & 52.0 & 52.1 \\
\bottomrule
\end{tabular}
}

    \vspace{0.3em}

    \begin{minipage}[t]{0.48\textwidth}
        \centering
        \setlength{\tabcolsep}{4pt}
        \caption{\textbf{Rotation consistency after in-domain adaptation}: share (\%) of the \cat{SAR} and \cat{SIA} query pairs repeated on two rotations of a slice that the model answers correctly on both rotations or on neither (IoU $\geq 0.5$), and the share expected by chance, $p^2+(1-p)^2$ with $p$ the accuracy of the model on these queries.}
        \label{tab:supp_rotation_consistency}
        \adjustbox{max width=\linewidth}{\begin{tabular}{@{}l cc cc@{}}
\toprule
& \multicolumn{2}{c}{\cat{SAR} (1{,}402 pairs)} & \multicolumn{2}{c}{\cat{SIA} (1{,}622 pairs)} \\
\cmidrule(lr){2-3}\cmidrule(l){4-5}
\textbf{Model} & Consistent & Chance & Consistent & Chance \\
\midrule
BiomedParse & 95.9 & 68.4 & 94.3 & 69.4 \\
Medical SAM3 & 88.4 & 64.9 & 90.7 & 71.6 \\
UniBiomed & 86.8 & 51.1 & 83.4 & 51.2 \\
ReLA & 91.9 & 51.4 & 90.4 & 50.5 \\
DeRIS & 90.9 & 61.2 & 90.4 & 64.7 \\
SAM3 & 87.0 & 51.4 & 90.0 & 56.0 \\
\bottomrule
\end{tabular}
}
    \end{minipage}%
    \hfill
    \begin{minipage}[t]{0.48\textwidth}
        \centering
        \setlength{\tabcolsep}{5pt}
        \caption{\textbf{gIoU (\%) per test image rotation} (CT+MRI, all categories) after adaptation on all four rotations (reference) or on the 0\textdegree{} images only, with the same number of training steps (20\% of the adaptation epoch). Both models are tested on all four rotations.}
        \label{tab:supp_rotation_ablation}
        \adjustbox{max width=\linewidth}{\begin{tabular}{@{}ll *{4}{c}@{}}
\toprule
& & \multicolumn{4}{c}{\textbf{Test image rotation}} \\
\cmidrule(l){3-6}
\textbf{Model} & \textbf{Adaptation} & 0\textdegree & 90\textdegree & 180\textdegree & 270\textdegree \\
\midrule
BiomedParse & All rotations & 69.9 & 69.6 & 70.0 & 69.9 \\
 & 0\textdegree{} only & 71.3 & 59.1 & 52.3 & 59.0 \\
\midrule
ReLA & All rotations & 30.1 & 30.5 & 30.9 & 30.3 \\
 & 0\textdegree{} only & 40.7 & 24.5 & 24.7 & 24.0 \\
\bottomrule
\end{tabular}
}
    \end{minipage}

    \vspace{0.3em}

    \setlength{\tabcolsep}{4pt}
    \caption{\textbf{Source-domain retention on the Medical Segmentation Decathlon~\cite{antonelli2022msd}}: mean 2D Dice (\%) of the three medical-domain models on every task and label, zero-shot (ZS) and after in-domain adaptation (IDA) to gRefMED; $\Delta=\mathrm{IDA}-\mathrm{ZS}$, negative when adaptation lowers the score. Each target is queried by name on the slices that contain it. Lesions and some of the anatomical targets (\eg, the hepatic vessels) are not annotated in gRefMED.}
    \label{tab:supp_msd}
    \adjustbox{max width=\linewidth, max totalheight=0.30\textheight}{
\begin{tabular}{@{}l l l *{9}{c}@{}}
\toprule
& & & \multicolumn{3}{c}{\textbf{BiomedParse}} & \multicolumn{3}{c}{\textbf{Medical SAM3}} & \multicolumn{3}{c}{\textbf{UniBiomed}} \\
\cmidrule(lr){4-6}\cmidrule(lr){7-9}\cmidrule(lr){10-12}
\textbf{Task} & \textbf{Mod.} & \textbf{Target} & ZS & IDA & $\Delta$ & ZS & IDA & $\Delta$ & ZS & IDA & $\Delta$ \\
\midrule
\rowcolor{fullft}
\multicolumn{12}{l}{\textit{Anatomical structures}} \\
Heart & MRI & Left atrium & 47.0 & 7.8 & $-39.2$ & 7.8 & 20.8 & $+13.0$ & 30.0 & 9.1 & $-20.9$ \\
Liver & CT & Liver & 89.9 & 85.6 & $-4.3$ & 22.8 & 82.0 & $+59.2$ & 68.9 & 45.7 & $-23.2$ \\
Hippocampus & MRI & Anterior hippocampus & 3.9 & 8.8 & $+4.9$ & 7.6 & 1.9 & $-5.7$ & 2.9 & 0.0 & $-2.9$ \\
 &  & Posterior hippocampus & 17.3 & 14.4 & $-2.9$ & 11.9 & 0.0 & $-11.9$ & 8.8 & 0.0 & $-8.8$ \\
Prostate & MRI & Peripheral zone & 14.2 & 11.6 & $-2.6$ & 1.5 & 3.5 & $+2.0$ & 12.1 & 0.2 & $-11.9$ \\
 &  & Transition zone & 32.7 & 26.7 & $-6.0$ & 10.9 & 39.2 & $+28.3$ & 33.1 & 8.3 & $-24.8$ \\
 &  & Prostate (PZ+TZ) & 29.8 & 31.2 & $+1.4$ & 48.0 & 50.1 & $+2.1$ & 40.2 & 27.2 & $-13.0$ \\
Pancreas & CT & Pancreas & 61.8 & 65.4 & $+3.6$ & 13.1 & 66.6 & $+53.5$ & 33.8 & 43.8 & $+10.0$ \\
Hepatic Vessel & CT & Hepatic vessels & 4.0 & 9.8 & $+5.8$ & 0.0 & 5.6 & $+5.6$ & 12.4 & 1.8 & $-10.6$ \\
Spleen & CT & Spleen & 81.7 & 63.2 & $-18.5$ & 42.3 & 63.5 & $+21.2$ & 10.5 & 13.8 & $+3.3$ \\
\midrule
\rowcolor{fullft}
\multicolumn{12}{l}{\textit{Lesions}} \\
Brain Tumour & MRI & Edema & 45.6 & 27.1 & $-18.5$ & 53.7 & 26.2 & $-27.5$ & 49.3 & 16.1 & $-33.2$ \\
 &  & Non-enhancing tumour & 10.5 & 30.0 & $+19.5$ & 38.2 & 16.8 & $-21.4$ & 28.2 & 1.7 & $-26.5$ \\
 &  & Enhancing tumour & 1.2 & 23.8 & $+22.6$ & 63.6 & 29.6 & $-34.0$ & 48.9 & 14.7 & $-34.2$ \\
 &  & Tumour core & 4.3 & 23.9 & $+19.6$ & 47.3 & 19.2 & $-28.1$ & 49.6 & 32.0 & $-17.6$ \\
 &  & Whole tumour & 5.0 & 45.6 & $+40.6$ & 47.1 & 27.0 & $-20.1$ & 68.4 & 43.0 & $-25.4$ \\
Liver & CT & Tumour & 51.2 & 10.8 & $-40.4$ & 11.4 & 0.1 & $-11.3$ & 6.6 & 7.2 & $+0.6$ \\
Lung & CT & Tumour & 0.0 & 0.8 & $+0.8$ & 10.4 & 0.0 & $-10.4$ & 6.0 & 0.1 & $-5.9$ \\
Pancreas & CT & Tumour & 38.1 & 38.6 & $+0.5$ & 1.9 & 0.0 & $-1.9$ & 2.3 & 2.4 & $+0.1$ \\
Hepatic Vessel & CT & Tumour & 41.8 & 6.1 & $-35.7$ & 21.5 & 0.2 & $-21.3$ & 13.3 & 10.8 & $-2.5$ \\
Colon & CT & Tumour & 0.5 & 18.5 & $+18.0$ & 7.3 & 0.1 & $-7.2$ & 7.1 & 2.9 & $-4.2$ \\
\bottomrule
\end{tabular}

}
\end{table}

\begin{table*}
    \centering
    \footnotesize
    \fontsize{5.8}{6.8}\selectfont %
    \setlength{\tabcolsep}{4pt}
    \caption{\textbf{CT: gIoU (\%) of the single-target queries per target structure, grouped by anatomical district, zero-shot (ZS) and after in-domain adaptation (IDA)}. Single-target queries: \cat{DN}, \cat{KP}, \cat{SP}, \cat{SAR}, and \cat{SIA} queries with one ground-truth structure; Queries: their number in the test set. Ribs are pooled per side and vertebrae per spine region. Best ZS and best IDA value per row in bold.}
    \label{tab:supp_class_ct}
    \begin{tabular}{@{}l r *{12}{c}@{}}
\toprule
\textbf{Target} & \textbf{Queries} & \multicolumn{2}{c}{\textbf{BiomedParse}} & \multicolumn{2}{c}{\textbf{Medical SAM3}} & \multicolumn{2}{c}{\textbf{UniBiomed}} & \multicolumn{2}{c}{\textbf{ReLA}} & \multicolumn{2}{c}{\textbf{DeRIS}} & \multicolumn{2}{c}{\textbf{SAM3}} \\
\cmidrule(lr){3-4}\cmidrule(lr){5-6}\cmidrule(lr){7-8}\cmidrule(lr){9-10}\cmidrule(lr){11-12}\cmidrule(lr){13-14}
 & & ZS & IDA & ZS & IDA & ZS & IDA & ZS & IDA & ZS & IDA & ZS & IDA \\
\midrule
\rowcolor{fullft}
\multicolumn{14}{l}{\textit{Head and neck}} \\
Brain & 4,246 & 10.1 & \textbf{88.6} & 11.7 & 88.0 & 0.8 & 81.0 & 16.5 & 83.5 & \textbf{22.9} & 84.7 & 0.8 & 86.4 \\
Common carotid artery, left & 1,180 & \textbf{13.7} & \textbf{60.9} & 0.0 & 56.3 & 0.5 & 24.8 & 0.2 & 2.1 & 0.2 & 35.2 & 0.0 & 52.5 \\
Common carotid artery, right & 812 & \textbf{8.9} & \textbf{55.3} & 0.0 & 48.9 & 0.2 & 17.2 & 0.2 & 0.8 & 0.2 & 25.7 & 0.0 & 41.7 \\
Skull & 4,972 & 7.1 & \textbf{73.6} & 2.1 & 70.0 & 0.9 & 55.8 & 8.4 & 61.7 & \textbf{10.1} & 67.4 & 0.0 & 69.3 \\
Thyroid gland & 1,257 & \textbf{27.5} & \textbf{68.3} & 0.0 & 62.3 & 0.5 & 36.6 & 0.4 & 8.8 & 0.5 & 47.8 & 0.0 & 57.9 \\
\rowcolor{fullft}
\multicolumn{14}{l}{\textit{Thorax}} \\
Aorta & 3,363 & \textbf{13.1} & \textbf{80.6} & 1.0 & 77.1 & 8.5 & 52.0 & 1.0 & 32.0 & 1.3 & 67.3 & 0.9 & 74.4 \\
Atrial appendage, left & 1,133 & \textbf{16.3} & \textbf{66.8} & 0.0 & 57.3 & 1.7 & 28.9 & 0.3 & 0.9 & 0.4 & 43.9 & 0.0 & 50.7 \\
Brachiocephalic trunk & 1,211 & \textbf{17.5} & \textbf{72.5} & 0.0 & 64.5 & 2.7 & 38.1 & 0.3 & 5.3 & 0.2 & 50.7 & 0.0 & 55.9 \\
Brachiocephalic vein, left & 1,590 & \textbf{11.1} & \textbf{71.3} & 0.0 & 63.8 & 1.1 & 34.5 & 0.2 & 4.1 & 0.2 & 49.6 & 0.0 & 59.7 \\
Brachiocephalic vein, right & 1,123 & \textbf{15.4} & \textbf{74.0} & 0.0 & 63.9 & 1.1 & 38.1 & 0.2 & 7.9 & 0.2 & 53.5 & 0.0 & 57.2 \\
Costal cartilages & 3,203 & 0.0 & \textbf{67.8} & 0.0 & 66.1 & 0.1 & 38.9 & \textbf{0.7} & 28.8 & \textbf{0.7} & 51.9 & 0.0 & 62.4 \\
Esophagus & 3,216 & \textbf{7.1} & \textbf{65.0} & 0.0 & 56.6 & 5.0 & 26.8 & 0.3 & 3.7 & 0.3 & 42.7 & 0.1 & 54.8 \\
Heart & 2,637 & \textbf{15.8} & \textbf{77.7} & 2.3 & 73.0 & 9.8 & 60.0 & 5.0 & 51.3 & 5.0 & 71.6 & 0.0 & 69.9 \\
Lung lower lobe, left & 5,283 & \textbf{11.1} & \textbf{76.8} & 5.6 & 71.8 & 6.6 & 60.0 & 6.7 & 64.3 & 6.3 & 73.0 & 0.1 & 72.4 \\
Lung lower lobe, right & 5,417 & \textbf{9.1} & \textbf{77.9} & 6.2 & 75.0 & 6.9 & 62.3 & 8.3 & 66.6 & 6.4 & 75.8 & 0.0 & 76.5 \\
Lung middle lobe, right & 3,113 & \textbf{18.1} & \textbf{68.4} & 3.8 & 65.9 & 5.5 & 48.5 & 2.5 & 45.9 & 3.4 & 66.7 & 0.1 & 66.3 \\
Lung upper lobe, left & 5,222 & \textbf{16.5} & 79.8 & 7.8 & 76.9 & 8.0 & 63.0 & 6.4 & 66.9 & 7.2 & 77.6 & 0.1 & \textbf{79.9} \\
Lung upper lobe, right & 4,034 & \textbf{20.6} & \textbf{79.4} & 9.1 & 76.2 & 9.6 & 64.0 & 7.7 & 63.0 & 9.2 & 74.9 & 0.0 & 78.5 \\
Lung, left & 571 & \textbf{48.3} & \textbf{88.8} & 11.7 & 87.9 & 13.6 & 78.3 & 5.2 & 81.2 & 5.3 & 84.6 & 0.1 & 85.7 \\
Lung, right & 507 & \textbf{50.3} & \textbf{88.0} & 11.9 & 87.1 & 7.2 & 76.8 & 4.1 & 79.1 & 5.0 & 83.1 & 1.0 & 87.2 \\
Pulmonary vein & 1,571 & \textbf{27.7} & \textbf{64.4} & 0.0 & 57.0 & 1.9 & 25.2 & 0.3 & 2.4 & 0.5 & 40.2 & 0.1 & 52.7 \\
Ribs, left & 9,178 & 0.0 & \textbf{66.0} & 0.0 & 61.2 & \textbf{0.1} & 31.8 & \textbf{0.1} & 6.7 & \textbf{0.1} & 45.6 & 0.0 & 48.0 \\
Ribs, right & 9,206 & 0.0 & \textbf{65.8} & \textbf{0.1} & 60.0 & \textbf{0.1} & 30.8 & \textbf{0.1} & 7.1 & \textbf{0.1} & 43.8 & 0.0 & 47.0 \\
Sternum & 1,746 & 0.0 & 73.1 & 0.3 & \textbf{73.3} & 0.3 & 50.2 & 0.5 & 43.1 & \textbf{0.7} & 63.7 & 0.0 & 72.0 \\
Subclavian artery, left & 1,486 & \textbf{26.5} & \textbf{68.6} & 0.0 & 65.4 & 1.3 & 27.4 & 0.1 & 2.1 & 0.2 & 45.4 & 0.0 & 58.4 \\
Subclavian artery, right & 1,473 & \textbf{22.8} & \textbf{67.9} & 0.0 & 63.3 & 0.6 & 26.4 & 0.1 & 6.5 & 0.2 & 42.6 & 0.0 & 59.0 \\
Superior vena cava & 1,479 & \textbf{15.2} & \textbf{71.8} & 0.1 & 67.3 & 2.3 & 41.9 & 0.4 & 7.1 & 0.3 & 55.0 & 0.0 & 58.8 \\
Trachea & 2,461 & \textbf{15.4} & \textbf{77.2} & 3.1 & 75.4 & 3.8 & 53.3 & 0.5 & 55.5 & 0.5 & 67.4 & 0.2 & 73.9 \\
\rowcolor{fullft}
\multicolumn{14}{l}{\textit{Abdomen}} \\
Adrenal gland, left & 1,425 & \textbf{22.7} & \textbf{63.5} & 0.0 & 59.9 & 2.4 & 29.4 & 0.1 & 0.0 & 0.1 & 36.7 & 0.0 & 54.8 \\
Adrenal gland, right & 1,386 & \textbf{19.3} & \textbf{65.8} & 0.1 & 61.3 & 3.4 & 29.1 & 0.1 & 0.3 & 0.1 & 41.6 & 0.1 & 55.6 \\
Colon & 6,234 & \textbf{4.0} & \textbf{68.6} & 2.6 & 63.9 & 3.1 & 42.8 & 2.3 & 33.6 & 2.8 & 58.8 & 0.1 & 58.6 \\
Duodenum & 2,706 & \textbf{10.8} & \textbf{51.7} & 0.1 & 44.8 & 4.2 & 21.3 & 0.4 & 2.1 & 0.5 & 35.6 & 0.8 & 40.2 \\
Gallbladder & 1,843 & \textbf{14.0} & \textbf{70.1} & 2.0 & 64.6 & 7.4 & 47.5 & 0.4 & 23.3 & 0.5 & 52.1 & 1.5 & 63.5 \\
Inferior vena cava & 1,979 & \textbf{21.0} & \textbf{70.6} & 0.8 & 63.0 & 5.9 & 38.6 & 0.5 & 7.5 & 0.5 & 51.1 & 1.3 & 55.9 \\
Kidney cyst, left & 773 & \textbf{18.5} & \textbf{66.4} & 4.9 & 61.9 & 7.4 & 43.1 & 2.1 & 22.7 & 1.8 & 50.0 & 0.1 & 58.7 \\
Kidney cyst, right & 684 & \textbf{17.0} & \textbf{68.4} & 9.9 & 59.4 & 16.1 & 40.4 & 2.2 & 24.5 & 3.3 & 50.2 & 0.3 & 65.7 \\
Kidney, left & 2,677 & \textbf{15.6} & \textbf{81.0} & 4.2 & 80.7 & 11.6 & 65.6 & 1.6 & 64.0 & 1.7 & 75.7 & 1.0 & 78.4 \\
Kidney, right & 2,534 & \textbf{16.0} & \textbf{81.0} & 4.5 & 80.1 & 13.5 & 65.6 & 1.9 & 64.5 & 1.7 & 74.2 & 0.9 & 79.7 \\
Liver & 8,607 & 6.0 & \textbf{87.4} & 1.0 & 86.2 & \textbf{10.1} & 76.9 & 7.5 & 74.3 & 9.0 & 81.6 & 0.3 & 86.1 \\
Pancreas & 2,393 & \textbf{14.9} & \textbf{62.5} & 0.0 & 58.5 & 4.7 & 29.0 & 0.6 & 3.8 & 0.6 & 43.2 & 1.5 & 51.9 \\
Portal vein and splenic vein & 1,364 & \textbf{22.7} & \textbf{63.7} & 0.0 & 57.1 & 0.5 & 27.1 & 0.2 & 6.2 & 0.2 & 38.4 & 0.8 & 50.8 \\
Small bowel & 5,237 & \textbf{4.8} & \textbf{61.0} & 0.6 & 58.0 & 2.2 & 36.4 & 3.0 & 29.0 & 4.2 & 50.4 & 0.2 & 58.3 \\
Spleen & 2,910 & \textbf{15.0} & \textbf{84.6} & 1.4 & 83.3 & 8.5 & 69.5 & 2.7 & 67.5 & 3.1 & 75.3 & 0.6 & 80.5 \\
Stomach & 3,894 & \textbf{31.7} & \textbf{75.6} & 1.6 & 70.2 & 5.4 & 47.9 & 2.0 & 35.4 & 2.7 & 62.1 & 0.2 & 63.1 \\
\rowcolor{fullft}
\multicolumn{14}{l}{\textit{Pelvis}} \\
Gluteus maximus, left & 3,497 & \textbf{11.8} & \textbf{82.7} & 0.1 & 82.0 & 0.3 & 64.6 & 2.2 & 65.9 & 2.5 & 77.6 & 0.2 & 73.9 \\
Gluteus maximus, right & 3,416 & \textbf{12.6} & \textbf{83.1} & 0.3 & 81.6 & 0.2 & 66.3 & 3.2 & 67.5 & 2.7 & 77.2 & 0.2 & 75.7 \\
Gluteus medius, left & 2,155 & \textbf{15.9} & \textbf{77.0} & 0.1 & 71.8 & 0.2 & 49.9 & 0.9 & 43.0 & 1.5 & 66.5 & 0.3 & 67.9 \\
Gluteus medius, right & 2,285 & \textbf{15.3} & \textbf{77.5} & 0.1 & 72.4 & 0.2 & 50.3 & 0.9 & 40.8 & 1.4 & 66.1 & 0.2 & 69.5 \\
Gluteus minimus, left & 968 & \textbf{35.0} & \textbf{63.1} & 0.0 & 55.2 & 0.1 & 29.3 & 0.3 & 18.0 & 0.7 & 49.2 & 0.4 & 50.5 \\
Gluteus minimus, right & 970 & \textbf{38.0} & \textbf{66.0} & 0.0 & 59.1 & 0.2 & 31.1 & 0.3 & 21.5 & 0.6 & 49.8 & 0.1 & 53.7 \\
Hip, left & 2,636 & \textbf{18.0} & \textbf{84.5} & 10.4 & 84.1 & 2.2 & 62.9 & 2.5 & 57.3 & 2.9 & 78.3 & 0.1 & 79.5 \\
Hip, right & 2,634 & \textbf{16.0} & \textbf{83.6} & 9.0 & 83.0 & 2.1 & 62.3 & 2.3 & 56.3 & 2.8 & 77.2 & 0.0 & 78.7 \\
Iliac artery, left & 2,232 & \textbf{16.7} & \textbf{67.3} & 0.0 & 63.9 & 0.7 & 30.3 & 0.1 & 6.8 & 0.1 & 45.8 & 0.1 & 57.5 \\
Iliac artery, right & 2,241 & \textbf{18.0} & \textbf{67.4} & 0.0 & 62.9 & 1.1 & 29.8 & 0.1 & 6.1 & 0.2 & 44.0 & 0.0 & 60.4 \\
Iliac vena, left & 2,105 & \textbf{15.3} & \textbf{71.3} & 0.0 & 65.1 & 0.7 & 31.9 & 0.1 & 1.8 & 0.2 & 46.9 & 0.0 & 54.6 \\
Iliac vena, right & 1,942 & \textbf{16.8} & \textbf{69.6} & 0.0 & 62.7 & 0.8 & 32.2 & 0.1 & 2.3 & 0.2 & 46.0 & 0.0 & 57.0 \\
Iliopsoas, left & 2,943 & \textbf{14.1} & \textbf{79.6} & 0.3 & 75.2 & 1.1 & 55.7 & 1.1 & 44.4 & 1.1 & 69.2 & 0.3 & 69.9 \\
Iliopsoas, right & 2,865 & \textbf{15.3} & \textbf{76.7} & 0.1 & 75.0 & 1.2 & 53.8 & 0.7 & 44.4 & 1.0 & 68.2 & 0.4 & 71.4 \\
Prostate & 1,342 & \textbf{17.0} & \textbf{62.9} & 0.1 & 48.3 & 3.0 & 34.9 & 0.8 & 8.7 & 0.6 & 49.7 & 0.1 & 48.1 \\
Sacrum & 2,781 & 0.5 & \textbf{81.0} & \textbf{6.0} & 80.3 & 3.3 & 53.1 & 2.2 & 41.4 & 1.5 & 72.4 & 0.5 & 76.0 \\
Urinary bladder & 3,031 & \textbf{24.3} & \textbf{75.3} & 2.6 & 72.4 & 8.0 & 57.3 & 2.6 & 45.4 & 2.7 & 68.6 & 0.8 & 70.2 \\
\rowcolor{fullft}
\multicolumn{14}{l}{\textit{Spine and back}} \\
Autochthon, left & 3,056 & 0.0 & \textbf{75.8} & 0.0 & 72.3 & 0.3 & 51.7 & \textbf{1.7} & 40.8 & 1.6 & 64.9 & 0.0 & 62.1 \\
Autochthon, right & 3,213 & 0.0 & \textbf{76.6} & 0.1 & 71.9 & 0.2 & 51.1 & \textbf{1.4} & 40.8 & \textbf{1.4} & 65.7 & 0.0 & 66.3 \\
Cervical vertebrae & 2,226 & 0.1 & \textbf{59.3} & 1.8 & 50.4 & 0.8 & 29.0 & \textbf{2.0} & 14.7 & 1.0 & 45.0 & 0.1 & 49.4 \\
Lumbar vertebrae & 4,413 & 0.0 & \textbf{70.4} & \textbf{4.2} & 65.0 & 0.7 & 35.5 & 2.3 & 15.2 & 0.7 & 49.1 & 0.8 & 59.0 \\
Spinal cord & 2,748 & \textbf{19.0} & \textbf{78.8} & 0.9 & 74.0 & 0.2 & 48.8 & 0.8 & 52.8 & 0.7 & 66.9 & 0.0 & 71.2 \\
Thoracic vertebrae & 6,847 & 0.0 & \textbf{59.4} & \textbf{1.3} & 49.2 & 0.7 & 26.8 & 0.9 & 10.2 & 0.4 & 33.4 & 0.2 & 42.9 \\
\rowcolor{fullft}
\multicolumn{14}{l}{\textit{Upper limb and shoulder}} \\
Clavicula, left & 2,005 & \textbf{13.6} & \textbf{76.6} & 0.3 & 74.9 & 0.5 & 49.8 & 0.3 & 38.5 & 0.3 & 67.3 & 0.0 & 73.0 \\
Clavicula, right & 1,993 & \textbf{13.2} & \textbf{77.2} & 0.1 & 74.3 & 0.3 & 51.5 & 0.3 & 40.3 & 0.3 & 67.0 & 0.0 & 72.7 \\
Humerus, left & 2,501 & \textbf{12.6} & \textbf{85.9} & 4.9 & 80.8 & 0.3 & 65.6 & 1.1 & 60.4 & 0.8 & 75.3 & 0.1 & 82.3 \\
Humerus, right & 2,360 & \textbf{12.2} & \textbf{83.2} & 2.7 & 76.0 & 0.2 & 61.6 & 0.9 & 56.9 & 0.7 & 72.9 & 0.1 & 77.6 \\
Scapula, left & 3,137 & \textbf{31.2} & \textbf{77.7} & 0.7 & 77.0 & 0.4 & 52.1 & 0.5 & 54.3 & 0.5 & 66.7 & 0.7 & 74.4 \\
Scapula, right & 3,080 & \textbf{29.0} & \textbf{75.8} & 1.0 & 75.3 & 0.1 & 51.0 & 0.5 & 52.5 & 0.6 & 65.6 & 0.4 & 74.7 \\
\rowcolor{fullft}
\multicolumn{14}{l}{\textit{Lower limb}} \\
Femur, left & 2,518 & \textbf{13.9} & \textbf{87.1} & 10.2 & 84.9 & 3.8 & 69.5 & 4.2 & 71.3 & 3.4 & 82.4 & 0.2 & 81.5 \\
Femur, right & 2,475 & \textbf{14.1} & \textbf{84.6} & 7.6 & 84.0 & 4.0 & 69.9 & 3.3 & 69.4 & 3.3 & 79.6 & 0.2 & 81.3 \\
\bottomrule
\end{tabular}

\end{table*}

\begin{table*}
    \centering
    \footnotesize
    \caption{\textbf{MRI: gIoU (\%) of the single-target queries per target structure, grouped by anatomical district, zero-shot (ZS) and after in-domain adaptation (IDA)}. Single-target queries and Queries as in Tab.~\ref{tab:supp_class_ct}. Best ZS and best IDA value per row in bold.}
    \label{tab:supp_class_mri}
    \adjustbox{max width=\textwidth}{
    \begin{tabular}{@{}l r *{12}{c}@{}}
\toprule
\textbf{Target} & \textbf{Queries} & \multicolumn{2}{c}{\textbf{BiomedParse}} & \multicolumn{2}{c}{\textbf{Medical SAM3}} & \multicolumn{2}{c}{\textbf{UniBiomed}} & \multicolumn{2}{c}{\textbf{ReLA}} & \multicolumn{2}{c}{\textbf{DeRIS}} & \multicolumn{2}{c}{\textbf{SAM3}} \\
\cmidrule(lr){3-4}\cmidrule(lr){5-6}\cmidrule(lr){7-8}\cmidrule(lr){9-10}\cmidrule(lr){11-12}\cmidrule(lr){13-14}
 & & ZS & IDA & ZS & IDA & ZS & IDA & ZS & IDA & ZS & IDA & ZS & IDA \\
\midrule
\rowcolor{fullft}
\multicolumn{14}{l}{\textit{Head and neck}} \\
Brain & 1,634 & 4.4 & 80.9 & 1.7 & \textbf{81.2} & 2.4 & 72.5 & 12.8 & 68.1 & \textbf{15.9} & 73.7 & 0.6 & 7.3 \\
\rowcolor{fullft}
\multicolumn{14}{l}{\textit{Thorax}} \\
Aorta & 2,295 & \textbf{12.8} & \textbf{68.4} & 3.1 & 63.1 & 7.4 & 46.1 & 0.8 & 17.5 & 0.7 & 55.2 & 1.9 & 39.4 \\
Esophagus & 1,476 & \textbf{3.3} & \textbf{49.0} & 0.2 & 37.7 & 2.7 & 18.6 & 0.2 & 0.6 & 0.2 & 33.1 & 0.0 & 18.7 \\
Heart & 1,164 & \textbf{9.1} & \textbf{61.1} & 3.4 & 53.8 & 8.9 & 41.3 & 5.5 & 30.9 & 7.6 & 53.2 & 0.1 & 26.4 \\
Lung, left & 2,448 & \textbf{8.7} & \textbf{76.2} & 7.7 & 72.3 & 2.9 & 60.4 & 5.0 & 58.8 & 3.9 & 66.7 & 0.0 & 25.6 \\
Lung, right & 2,527 & \textbf{9.4} & \textbf{77.3} & 7.6 & 73.2 & 3.4 & 60.2 & 6.0 & 56.4 & 5.3 & 68.4 & 0.1 & 27.3 \\
\rowcolor{fullft}
\multicolumn{14}{l}{\textit{Abdomen}} \\
Adrenal gland, left & 642 & \textbf{7.8} & \textbf{45.1} & 0.0 & 33.6 & 2.5 & 21.0 & 0.1 & 0.0 & 0.1 & 28.5 & 0.0 & 23.8 \\
Adrenal gland, right & 467 & \textbf{9.7} & \textbf{42.0} & 0.1 & 34.6 & 2.4 & 19.5 & 0.1 & 0.0 & 0.2 & 27.6 & 0.0 & 24.1 \\
Colon & 3,317 & \textbf{3.7} & \textbf{47.6} & 2.9 & 45.6 & 2.3 & 27.4 & 2.3 & 15.3 & 2.5 & 39.8 & 0.0 & 19.9 \\
Duodenum & 1,291 & \textbf{6.0} & \textbf{38.8} & 0.2 & 26.9 & 2.5 & 15.3 & 0.8 & 0.6 & 0.5 & 29.1 & 0.3 & 14.9 \\
Gallbladder & 893 & \textbf{8.0} & \textbf{61.6} & 2.5 & 56.1 & 4.4 & 43.7 & 0.7 & 27.5 & 0.6 & 52.2 & 0.9 & 30.8 \\
Inferior vena cava & 1,436 & \textbf{12.9} & \textbf{60.0} & 1.3 & 55.6 & 3.0 & 34.8 & 0.4 & 3.0 & 0.3 & 47.0 & 0.7 & 32.4 \\
Kidney, left & 1,623 & 10.9 & \textbf{72.5} & 5.7 & 69.2 & \textbf{12.3} & 54.1 & 3.9 & 45.5 & 5.2 & 63.8 & 0.4 & 50.2 \\
Kidney, right & 1,621 & 10.6 & \textbf{71.8} & 4.4 & 69.0 & \textbf{13.7} & 57.0 & 5.8 & 50.3 & 6.3 & 63.9 & 0.2 & 52.2 \\
Liver & 3,647 & 8.5 & \textbf{74.2} & 0.6 & 72.3 & 10.3 & 62.2 & 8.5 & 56.5 & \textbf{10.6} & 69.2 & 0.3 & 52.8 \\
Pancreas & 1,271 & \textbf{6.2} & \textbf{44.4} & 0.2 & 36.4 & 4.3 & 20.0 & 1.0 & 1.4 & 0.9 & 30.7 & 0.3 & 25.2 \\
Portal vein and splenic vein & 639 & \textbf{6.9} & \textbf{40.1} & 0.2 & 27.0 & 0.5 & 13.7 & 0.4 & 1.0 & 0.3 & 21.4 & 0.2 & 14.9 \\
Small bowel & 2,160 & \textbf{4.8} & \textbf{37.9} & 1.2 & 35.3 & 2.8 & 19.0 & 3.3 & 9.8 & 2.9 & 33.7 & 0.0 & 18.2 \\
Spleen & 1,725 & \textbf{10.7} & \textbf{74.4} & 1.9 & 73.1 & 6.4 & 60.3 & 2.9 & 50.0 & 3.3 & 67.0 & 0.4 & 51.0 \\
Stomach & 2,147 & \textbf{14.6} & \textbf{62.7} & 2.6 & 54.1 & 4.1 & 34.5 & 2.9 & 14.7 & 2.7 & 48.1 & 0.2 & 25.9 \\
\rowcolor{fullft}
\multicolumn{14}{l}{\textit{Pelvis}} \\
Gluteus maximus, left & 1,211 & \textbf{6.7} & \textbf{61.1} & 1.5 & 58.6 & 1.2 & 46.0 & 2.4 & 42.6 & 2.0 & 59.0 & 0.0 & 8.4 \\
Gluteus maximus, right & 1,308 & \textbf{5.7} & \textbf{60.4} & 1.3 & 58.8 & 0.7 & 44.9 & 2.7 & 42.8 & 2.8 & 58.5 & 0.0 & 7.6 \\
Gluteus medius, left & 931 & \textbf{6.4} & \textbf{57.2} & 0.1 & 53.1 & 0.1 & 36.0 & 1.3 & 26.7 & 1.1 & 47.1 & 0.0 & 7.7 \\
Gluteus medius, right & 946 & \textbf{6.9} & \textbf{60.9} & 0.3 & 55.7 & 0.2 & 37.4 & 1.3 & 26.5 & 1.1 & 47.6 & 0.0 & 5.4 \\
Gluteus minimus, left & 377 & \textbf{12.1} & 41.7 & 0.0 & \textbf{42.2} & 0.1 & 15.8 & 0.2 & 5.1 & 0.4 & 28.3 & 0.0 & 0.5 \\
Gluteus minimus, right & 409 & \textbf{10.1} & \textbf{41.3} & 0.0 & 36.2 & 0.1 & 13.5 & 0.3 & 7.3 & 0.4 & 23.3 & 0.0 & 0.3 \\
Hip, left & 1,208 & \textbf{4.9} & \textbf{59.9} & 0.3 & 59.8 & 1.0 & 34.4 & 1.3 & 26.1 & 1.0 & 48.0 & 0.0 & 3.2 \\
Hip, right & 1,214 & \textbf{5.6} & \textbf{59.7} & 0.4 & 57.9 & 0.7 & 33.3 & 1.1 & 25.1 & 1.2 & 47.1 & 0.0 & 2.7 \\
Iliac artery, left & 764 & \textbf{11.1} & \textbf{41.5} & 0.0 & 37.5 & 0.2 & 17.1 & 0.1 & 0.7 & 0.1 & 28.9 & 0.0 & 5.9 \\
Iliac artery, right & 800 & \textbf{10.6} & \textbf{45.4} & 0.1 & 37.7 & 0.2 & 12.9 & 0.1 & 0.5 & 0.1 & 25.6 & 0.0 & 4.7 \\
Iliac vena, left & 864 & \textbf{6.1} & \textbf{44.2} & 0.1 & 38.0 & 0.2 & 17.4 & 0.1 & 0.3 & 0.1 & 26.9 & 0.0 & 4.9 \\
Iliac vena, right & 791 & \textbf{6.9} & \textbf{46.6} & 0.0 & 38.2 & 0.2 & 16.8 & 0.1 & 0.1 & 0.1 & 24.2 & 0.0 & 5.6 \\
Iliopsoas, left & 1,760 & \textbf{8.0} & \textbf{64.2} & 0.8 & 61.8 & 0.8 & 41.9 & 1.0 & 21.4 & 0.8 & 55.3 & 0.0 & 21.2 \\
Iliopsoas, right & 1,793 & \textbf{8.5} & \textbf{62.4} & 0.6 & 58.8 & 0.9 & 40.5 & 1.1 & 20.8 & 0.8 & 54.7 & 0.0 & 19.4 \\
Prostate & 335 & \textbf{7.8} & \textbf{49.5} & 1.2 & 43.2 & 2.7 & 28.0 & 1.6 & 9.1 & 1.0 & 48.2 & 1.4 & 19.9 \\
Sacrum & 1,458 & \textbf{2.9} & \textbf{52.5} & 0.4 & 47.5 & 1.2 & 26.3 & 1.7 & 10.8 & 1.7 & 45.0 & 0.0 & 5.0 \\
Urinary bladder & 973 & \textbf{7.3} & \textbf{60.9} & 3.9 & 57.9 & 6.4 & 49.7 & 3.7 & 40.0 & 3.1 & 52.2 & 0.0 & 39.3 \\
\rowcolor{fullft}
\multicolumn{14}{l}{\textit{Spine and back}} \\
Autochthon, left & 2,022 & 0.1 & \textbf{69.3} & 0.4 & 65.3 & 0.5 & 47.2 & \textbf{1.3} & 39.9 & \textbf{1.3} & 61.0 & 0.0 & 33.2 \\
Autochthon, right & 1,973 & 0.0 & \textbf{68.9} & 0.4 & 64.1 & 0.3 & 47.1 & \textbf{1.3} & 39.3 & 1.2 & 60.1 & 0.0 & 34.6 \\
Intervertebral discs & 1,499 & \textbf{13.5} & \textbf{55.6} & 1.7 & 48.6 & 1.0 & 38.7 & 1.7 & 16.7 & 1.3 & 47.1 & 0.0 & 4.6 \\
Spinal cord & 2,822 & \textbf{17.3} & \textbf{70.9} & 0.4 & 66.4 & 0.6 & 40.0 & 0.7 & 13.7 & 0.7 & 54.7 & 0.0 & 16.9 \\
Vertebrae & 2,223 & \textbf{14.4} & \textbf{59.1} & 0.2 & 53.9 & 1.4 & 46.2 & 2.9 & 32.0 & 2.1 & 54.7 & 0.1 & 9.0 \\
\rowcolor{fullft}
\multicolumn{14}{l}{\textit{Upper limb and shoulder}} \\
Clavicula, left & 803 & 0.0 & \textbf{53.5} & \textbf{0.8} & 49.1 & 0.1 & 22.1 & 0.2 & 4.2 & 0.3 & 32.5 & 0.0 & 6.1 \\
Clavicula, right & 776 & \textbf{0.3} & \textbf{46.9} & 0.1 & 43.1 & 0.1 & 16.0 & 0.2 & 2.2 & \textbf{0.3} & 24.9 & 0.0 & 5.5 \\
Humerus, left & 1,167 & \textbf{3.8} & \textbf{67.5} & 2.2 & 63.4 & 0.5 & 46.6 & 1.8 & 35.2 & 1.5 & 54.5 & 0.0 & 25.3 \\
Humerus, right & 1,173 & \textbf{3.8} & \textbf{67.9} & 2.3 & 66.8 & 0.9 & 51.6 & 2.7 & 38.1 & 2.3 & 53.6 & 0.0 & 25.5 \\
Scapula, left & 976 & 0.2 & \textbf{45.3} & \textbf{0.8} & 41.6 & 0.4 & 18.4 & 0.3 & 7.3 & 0.5 & 31.2 & 0.0 & 3.9 \\
Scapula, right & 929 & 0.3 & \textbf{51.6} & \textbf{2.2} & 44.6 & 0.2 & 21.7 & 0.6 & 10.1 & 0.7 & 34.6 & 0.0 & 4.1 \\
\rowcolor{fullft}
\multicolumn{14}{l}{\textit{Lower limb}} \\
Femur, left & 1,146 & 5.4 & \textbf{69.0} & \textbf{5.6} & 63.0 & 3.2 & 51.9 & 2.2 & 40.6 & 1.7 & 64.0 & 0.0 & 16.6 \\
Femur, right & 1,192 & \textbf{5.4} & \textbf{70.3} & 4.0 & 66.7 & 2.6 & 54.3 & 2.6 & 44.2 & 2.4 & 64.1 & 0.0 & 14.4 \\
\bottomrule
\end{tabular}

    }
\end{table*}

\FloatBarrier

\end{document}